\documentclass[prb,showpacs,twocolumn,amsmath,amssymb,floatfix,superscriptaddress]{revtex4-2}
\usepackage{graphicx} 
\usepackage{bm}
\usepackage{bbm}
\usepackage{color}
\usepackage{amsmath}
\usepackage{amssymb}
\usepackage{footnote}
\usepackage{comment}
\usepackage{hyperref}
\usepackage{subfigure}
\usepackage{appendix}
\usepackage[applemac]{inputenc}

\begin{document}
\title{Intrinsic two-dimensional  Zak topological phases in $p$-wave magnets}

\author{Pei-Hao Fu}
\email{phy.phfu@gmail.com}
\affiliation{Department of Physics and Astronomy, University of Florence, I-50019 Sesto Fiorentino, Italy}

\author{Jorge Cayao}
\email{jorge.cayao@physics.uu.se}
\affiliation{Department of Physics and Astronomy, Uppsala University, Box 516, S-751 20 Uppsala, Sweden}
 
\date{\today} 

\begin{abstract}
Odd-parity $p$-wave magnets combine noncollinear magnetic order with a spin splitting reminiscent of the pairing in $p$-wave superconductors, raising the question of whether they, too, can be intrinsically topological. 
We demonstrate that $p$-wave magnets constitute a semi-Dirac metallic state   characterized by a quantized  Zak phase and the emergence of anti-helical edge states. In particular, we find that bulk $p$-wave magnets possess a highly  anisotropic dispersion with semi-Dirac points, and   the very symmetry that defines $p$-wave magnetism, a spin rotation combined with a half-unit-cell translation, gives rise to an anisotropic topological Zak phase in momentum space.  This bulk Zak topology enables the formation of pairs of co-propagating edge states related by the  $p$-wave magnet preserving symmetry, hence we term them anti-helical edge states.  Because the half-unit-cell translation exchanges the sublattices, the spin polarization of these states is bound to the terminating sublattice, which unveils  a characteristic edge-spin-sublattice binding effect that is protected by the  $p$-wave magnet preserving symmetry. A direct consequence of this binding effect is  an inverse magnetoresistive response, which not only provides a robust detection scheme for the  topological phase but also offers an alternative mechanism for spintronics beyond the Datta-Das spin transistor paradigm. Finally,  when coupled  to a conventional superconductor, this topological phase hosts  Majorana Kramers flat bands whose coplanar, noncollinear spin polarization is inherited from the $p$-wave magnet.  Our results thus establish $p$-wave magnets as intrinsically topological unconventional magnets, pave the way for field-free topological superconductivity  without requiring Rashba spin-orbit coupling or unconventional pairing and offer a promising platform for topological superconducting spintronics.
\end{abstract}
\maketitle

\section{introduction} 
The classification of quantum states of matter has undergone a profound paradigm shift over the past few decades, driven by the extension of Landau's symmetry-breaking framework \cite{landau1937theory,Landau1965Theory} to incorporate global band topology \cite{PhysRevLett.49.405,PhysRevLett.95.146802,Chiu2016Classification,Bansil2016Colloquium}. 
Central to this development is the realization that electronic wavefunctions can harbor non-local topological invariants \cite{PhysRevLett.49.405,wen1990topological,Wen1995Topological}, giving rise to robust gapless edge modes via the bulk-boundary correspondence \cite{Hasan2010Colloquium,Qi2011Topological,Bansil2016Colloquium}. 
Notably, rather than replacing symmetry, topology has since become intertwined with it:    symmetries can protect and enrich topological phases \cite{Chen2012Symmetry,Senthil2015Symmetry,Fu2011Topological,Chiu2016Classification}, and the symmetry content of electronic bands now underpins systematic classifications of topological materials \cite{Bradlyn2017Topological,Po2017Symmetry,Watanabe2018Structure,Elcoro2021Magnetic}.
A comparable refinement of symmetry has recently reshaped magnetism, expanding its classification beyond standard ferromagnets \cite{Brando2016Metallic, Huang2020Recent} and antiferromagnets \cite{Hirohata2023Antiferromagnetic}, and leading to a new class of unconventional magnets \cite{LiborSAv, Smejkal2022,Smejkal2022a, Bai2024, Song2025, liu2025review, Yuri2025Superconducting} that fundamentally redefine the intersection of magnetism and electronic structures \cite{zy7s-j86r,luo2026unconventionalmagnetismsymmetryclassification,dnr2-gv31}. 
With the most notable examples being $d$-wave altermagnets \cite{Hayami2019Momentum,Yuan2020Giant,Smejkal2022,Smejkal2022a} and $p$-wave magnets \cite{Hellenes2023,Johannes2026Microscopic,PhysRevLett.133.236703}, these systems feature vanishing net magnetization despite harboring non-relativistic spin-split electronic bands, offering a rich playground for spintronics \cite{Bai2024, Song2025, Gonzalez2021Efficient, Karube2022Observation, Bai2022Observation, Chen2025Spin, bf1n-sxdl,Yang2026Altermagnetic,Fu2025All, fu2026universaltransversediodeeffects, fu2026perfectspinnonreciprocitygated,l42w-8qrz,fu2025floquet,fu2025light,Kokkeler2025Quantum,Ma2021Multifunctional} and topological quantum phenomena \cite{Mukherjee2026TypeII,Antonenko2025Mirror,chen2026altermagnetsenablegateswitchablehelical,hadjipaschalis2026collinearaltermagnetism3dchiral,Ezawa2024Detecting,Zhu2024Field,Chatterjee2025Interplay,Hadjipaschalis2025Majoranas,Subhadarshini2026Current,Li2025Altermagnetism,Li2024Creation,Li2023Majorana,Ghorashi2024Altermagnetic,Huo2026Altermagnetism,Subhadarshini2025Engineering,Chatterjee2025Interplay,Li2024Realizing,Mondal2025Distinguishing} without the strict requirement of strong relativistic spin-orbit coupling.

Despite their shared lack of net magnetization, $d$-wave altermagnets break time-reversal symmetry ($\mathcal{T}$) globally and thereby allow macroscopic transport signatures such as the anomalous Hall effect \cite{Smejkal2020Crystal,Feng2022Anomalous,Sato2024Altermagnetic}, whereas $p$-wave magnets exhibit an even more elusive landscape.  
Characterized by odd-parity spin-split bands, coplanar $p$-wave magnets typically preserve a composite $\mathcal{T}$ symmetry combined with a half-unit-cell lattice  translation  \cite{Hellenes2023,Johannes2026Microscopic,PhysRevLett.133.236703}. 
This unique combined symmetry structure, together with the coplanar spin order, enforces an odd-in-momentum spin splitting, which offers a versatile platform for manipulating electronic degrees of freedom \cite{hdrv-l7kl,PhysRevB.110.205114,Yuan2026Time,bai2026timereversaloddtransportoddparitymagnets,liu2026nonrelativisticspinorbitcouplingeffectsoddparity,Gobel2026Exact,Chakraborty2025Highly,Sivianes2025Optical}. 
Interestingly, $p$-wave magnetism has already been  reported in several material candidates, such as BiFeO$_3$ 
\cite{Shen2026Room},
NiI$_2$ \cite{Song2025Electrical},
Gd$_3$(Ru$_{1-x}$Rh$_x$)$_4$Al$_{12}$ \cite{Yamada2025Metallic,luo2026symmetryconditionmechanismanomalous}, GdMn$_2$O$_5$ \cite{priessnitz2026ferroelectricpwavemagnets}, CeNiAsO
\cite{Zhang2026Odd,Wang2026Tilted}, and EuSi \cite{Cheng2026Evidence}.
However, how this unconventional odd-parity  spin splitting realizes novel topological phases remains an open question. 
Although recent efforts have hinted at boundary states \cite{Kim2026Topological,Ezawa2024Topological,Das2026Hierarchy,Luo2026Hidden,Nagae2025Flat} or proximity-induced superconducting properties \cite{Fukaya2025Tunneling,Salehi2025Transverse,Maeda2024Theory,PhysRevB.111.064502,PhysRevB.111.144508,Sun2025Pseudo,Yang2026Perfect,Khodas2026Nonrelativistic,Pal2026Emergent,Soori2025Crossed,Sukhachov2025Coexistence,Fukaya2026Pwave,vsqp-719z,twhh-gfyc}, the \textit{intrinsic} topological phases native to $p$-wave magnetic configurations and their underlying symmetries remain largely unexplored.

In this work, we demonstrate that the unconventional momentum-dependent exchange fields of $p$-wave magnets can natively drive the electronic bulk into an uncharted topological phase.
By analyzing the core symmetries of the system, we show that the bulk dispersion hosts semi-Dirac band-touching points \cite{Shao2024SemiDirac} characterized by a relativistic linear dispersion along one momentum direction and a nonrelativistic quadratic dispersion along the orthogonal axis. 
The emergence of these highly anisotropic band-touching points provides the vital link between unconventional magnetism and band topology: a nonzero momentum-resolved winding number emerges in the momentum region connecting these semi-Dirac points, defining an anisotropic two-dimensional topological Zak phase \cite{PhysRevLett.118.076803,PhysRevB.106.245109}.
This nontrivial bulk Zak topology gives rise to pairs of  co-propagating  edge states that are related by the discrete $p$-wave magnet preserving symmetry, hence coined anti-helical edge states.
Notably, these edge states exhibit a characteristic edge-spin-sublattice binding effect, where their spin polarizations are strictly bound to the terminating sublattice and preserved by the $p$-wave magnet preserving symmetry.  
Consequently, the edge-spin-sublattice binding enables a spin-sublattice-selective transport, which we find to feature an inverse magnetoresistive response \cite{PhysRevLett.82.4288}.
This therefore  provides a direct signature of the topological Zak $p$-wave phase and offers a distinct mechanism for spintronics that goes beyond the conventional Datta-Das spin transistor paradigm \cite{Zutic2004Spintronics}.

We further show that the found anisotropic topological Zak phase persists when conventional superconductivity is induced and gives rise to a topological superconducting phase without any external magnetism and relativistic spin-orbit coupling. In particular, we find that   the resulting superconducting $p$-wave magnet is a nodal superconductor \cite{Schnyder2015Topological} characterized by momentum-resolved winding numbers that support Majorana flat bands connecting the projected bulk nodal points.  
Crucially, each edge harbors two Majorana flat-band components related by the combined half-unit-cell translation and spin-flip operation, which is the exact defining symmetry of the $p$-wave magnet. 
These emergent boundary modes can therefore be identified as Majorana Kramers flat bands, protected by the discrete $p$-wave symmetry, which is an analogy of Majorana Kramers pairs in time-reversal symmetric topological superconductors \cite{Zhang2013Time}. Inheriting the sublattice-bound spin structure of the Zak phase in the normal state, the existence of these Majorana Kramers pairs manifests directly in the spin-selective conductance of $p$-wave magnetic hybrid superconducting junctions, which then provides a solid way for their detection.  
Altogether, our results establish unconventional $p$-wave magnets as a  fertile platform for unusual   topological phases, which expand  the landscape of topological states   beyond traditional paradigms and clear  a path for   topological quantum spintronics. 

The remainder of this paper is structured as follows. 
In Sec.\,\ref{Sec2}, beginning from the defining $p$-wave magnet preserving symmetry, we demonstrate the anisotropic two-dimensional topological Zak phase in the $p$-wave magnet associated with the anti-helical edge state charaterized by the spin-sublattice-edge binding effect.
In Sec.\,\ref{Sec3}, we explore the consequence of the intrinsic two-dimensional topological Zak phase in a $p$-wave magnet with a conventional spin-singlet $s$ superconductor and find the emergence of the Majorana Kramers flat bands featured by the Cooper pair spin polarization protected by the $p$-wave magnet preserving symmetry. 
We conclude in Sec.\,\ref{Sec4}, where we also discuss natural extensions and future directions.

\begin{figure*}[!t]
\centering \includegraphics[width=0.99\textwidth]{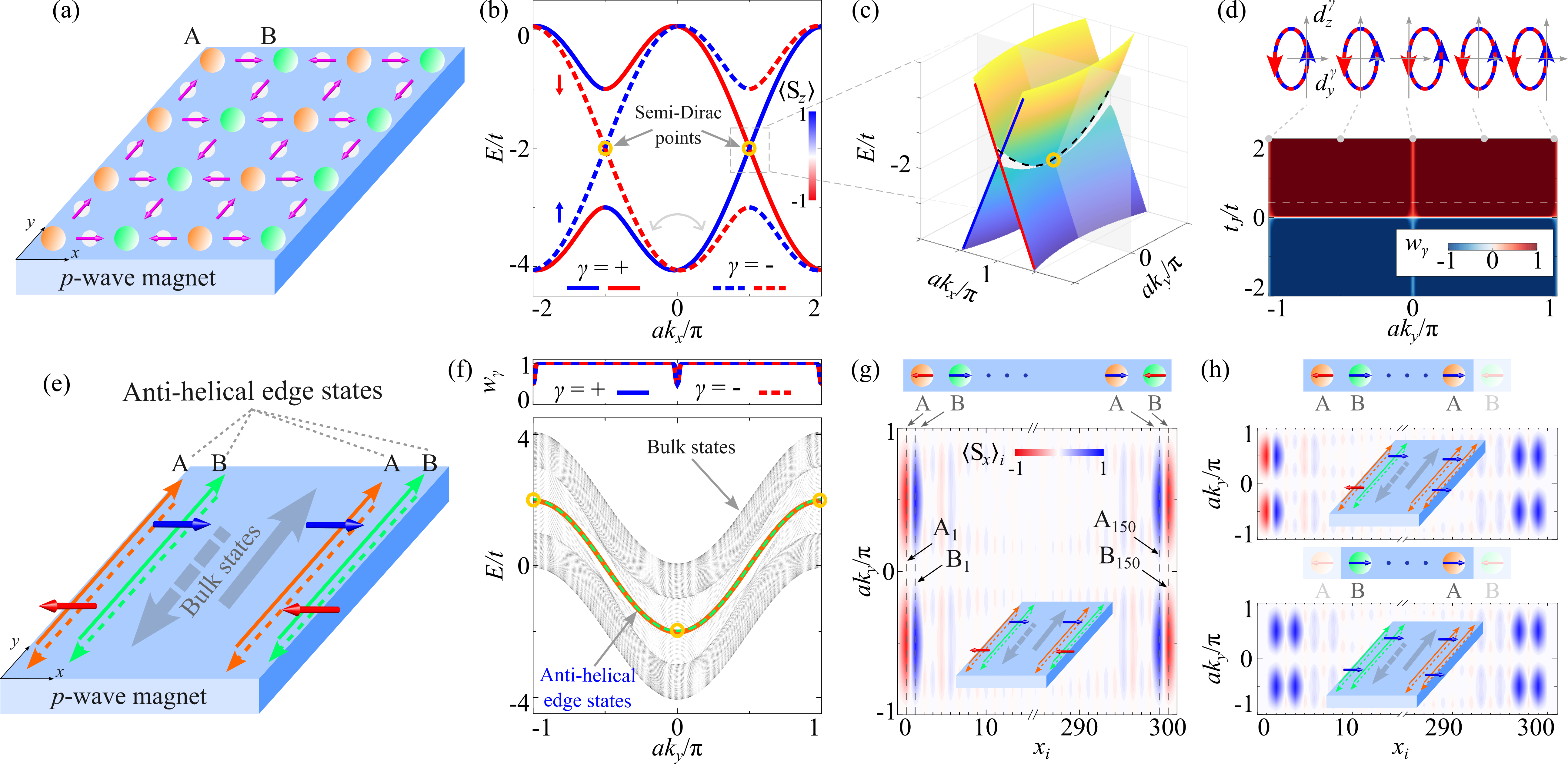} 
\caption{
(a) Schematic of the unconventional $p$-wave magnet [Eq.\,(\ref{H1k})], with sublattices $A$ (orange) and $B$ (green) coupled through magnetic atoms (white) whose coplanar noncollinear magnetic moments are indicated by magenta arrows.
(b) Dispersion of the $p$-wave magnet for the two $\gamma$ sectors [Eq.\,(\ref{Egamma})] along $k_x$ at $k_y=0$, together with the corresponding out-of-plane spin expectation value [Eq.\,(\ref{spinexptgamma})].
The solid (dashed) lines denote the $\gamma=+$ ($-$) sector, while the blue (red) lines represent spin-up (spin-down) states with $\langle S_z \rangle=+1$ ($-1$).
The yellow circles indicate the locations of the semi-Dirac points.
The gray double-head arrow indicates that opposite spin polarizations belong to different $\gamma$ sectors.
(c) Enlarged dispersion in the vicinity of the semi-Dirac point in (b), characterized by a quadratic  dispersion along $k_y$, indicated by the black dashed lines, and a linear dispersion along $k_x$ with relativistic-like spin-momentum locking [Eq.\,(\ref{spinexpsemiDirac})].
The blue and red lines denote opposite out-of-plane spin expectation values corresponding to those in (b).
(d) Upper: $\gamma$-resolved trajectories traced by $\left(d_z^\gamma,d_y^\gamma\right)$ in Eq.\,(\ref{hgamma}) for different $k_y$ values marked by gray circles in the lower panel.
The winding directions for the $\gamma=+$ ($-$) sectors are indicated by blue (red) arrows.
Lower: $k_y$- and $t_J$-resolved winding number [Eq.\,(\ref{windingnumber})] for the $\gamma=+$ sector and $w_+=w_-$.
(e) Schematic of the anti-helical edge states in the $p$-wave magnet, where the orange/green solid (dashed) arrows denote edge states localized on sublattice $A$/$B$ and propagating along the $+k_y$ ($-k_y$) direction. The blue and red arrows indicate the in-plane spin orientations of the edge states along the $+x$ and $-x$ directions, respectively. Bulk states  propagating along the $+k_y$ ($-k_y$) direction are denoted by solid (dashed) gray arrows. 
(f) Winding number and dispersion of a $p$-wave magnet nanoribbon with finite length along $x$ ($L_x=150a$) and periodic boundary conditions along   $y$.
The yellow circles indicate the semi-Dirac points in the bulk spectrum denoted by thin gray dashed lines, while the orange solid (green dashed) line denotes the   anti-helical edge states localized on sublattice $A$ ($B$). 
(g) Spatial distribution of the $k_y$-resolved in-plane spin expectation value $\langle S_x\rangle$ along the $x$ direction. (h) same as (g) but with (upper) $A$-$A$ and (lower) $B$-$A$ terminations. 
Parameters are $t=1$, $a=1$, and $t_J=0.5$; $L_x=150a$ for (f)-(h).
}
\label{figure1}
\end{figure*}


\section{Intrinsic 2D topological Zak phase}\label{Sec2}
We begin by demonstrating how $p$-wave magnets [Fig.\,\ref{figure1}(a)] naturally realize a topological state characterized by  a quantized Zak phase.

 
\subsection{Spin-space symmetry of $p$-wave magnets}
The starting point to unveil the topology of $p$-wave magnets is to first discuss the symmetry that preserves its magnetic structure. We consider $p$-wave magnets schematically depicted in Fig.\,\ref{figure1}(a) and modelled by a tight-binding Hamiltonian on a lattice hosting a non-collinear magnetic texture
\cite{Hellenes2023,Johannes2026Microscopic},
\begin{equation}
\begin{split}
H( \bm{k}) &=2t\left[ \cos \left( \frac{ak_{x}}{2}\right)
\sigma _{0}\tau _{x}+\cos \left( ak_{y}\right) \sigma _{0}\tau _{0}\right]
\label{H1k} \\
&+2t_{J}\left[ \sin \left( \frac{ak_{x}}{2}\right) \sigma _{x}\tau
_{y}+\cos \left( ak_{y}\right) \sigma _{y}\tau _{z}\right] \text{,} 
\end{split}
\end{equation}%
written in the basis $\Psi _{\bm{k}} = \{c_{A,\bm{k},\uparrow },c_{B,\bm{k},\uparrow },c_{A,\bm{k},\downarrow },c_{B,\bm{k},\downarrow }\}^{\text{T}}$, where $c_{\alpha,\bm{k},\sigma}$ is the annihilation operator for an electron on sublattice $\alpha=A,B$ with momentum $\bm{k}=\left( k_{x},k_{y}\right)$ and spin $\sigma=\uparrow,\downarrow$.  Moreover, $\sigma_{j}$ and $\tau_{j}$ represent the $j$-th Pauli matrix acting on the spin and sublattice subspaces, respectively; $\sigma_{0}$ and $\tau_{0}$ are the identities in the corresponding subspaces. In Eq.\,(\ref{H1k}), $t$ represents spin-independent hopping, while $t_{\rm J}$  is the spin-flip hopping due to the local in-plane coplanar non-collinear magnetic moments, see the white filled circles with magenta arrows in Fig.\,\ref{figure1}(a).  
Hereafter, we set the lattice constant $a$ as the unit length ($a=1$) and $t=1$ as the energy unit. 
While the detailed magnetic configuration might depend on the specific material realization, Eq.\,(\ref{H1k}) effectively describes   $p$-wave magnetism associated with the coplanar noncolinear moments in CeNiAsO \cite{Hellenes2023,Johannes2026Microscopic,Zhang2026Odd,Wang2026Tilted,Cheng2026Evidence} and EuSi \cite{Cheng2026Evidence}.

Crucially, the   $p$-wave magnetic order of  Eq.\,(\ref{H1k}) is invariant under a joint spin-space operation  consisting of a lattice translation by half a unit cell along $x$ direction ($\bm{t}_{1/2}$) followed by a $\pi$ spin rotation around the axis perpendicular to the in-plane magnetic moments ($R_{z}^{\pi}=-i\sigma _{z}\tau _{0}$). The invariance of this combined operation is embodied in the following commutation relation 
\begin{equation}
\label{psym}
\left[ H\left( \bm{k}\right) ,\mathrm{\Sigma }\right] =0\,,
\end{equation}%
where $\mathrm{\Sigma }=R_{z}^{\pi }\bm{t}_{1/2}$ represents the discrete spin-space symmetry that preserves the underlying  $p$-wave-magnetic order.  This   commutation relation    allows Eq.\,(\ref{H1k}) to be block diagonalized in the eigenspace of $\mathrm{\Sigma}$, yielding 
\begin{equation}
H\left( \bm{k}\right) \rightarrow H^{\prime }\left( \bm{k}\right)
=\left( 
\begin{array}{cc}
H_{+}\left( \bm{k}\right) & 0 \\ 
0 & H_{-}\left( \bm{k}\right)%
\end{array}%
\right) \text{,}
\label{eqh44}
\end{equation}%
where $\gamma=\pm$ labels the two sectors corresponding to the eigenvalues $\pm i$ of $\mathrm{\Sigma}$, and 
\begin{equation}
H_{\gamma }\left( \bm{k}\right) =d_{0}\tau _{0}^{\prime }+\bm{d}%
^{\gamma }\left( \bm{k}\right) \cdot \bm{\tau }^{\prime }\,.
\label{hgamma}
\end{equation}
in the basis $\Psi_{\bm{k}}^{\gamma} = \left\{ \gamma c_{A,\bm{k},\uparrow }+c_{B,\bm{k},\uparrow },-\gamma c_{A,\bm{k},\downarrow }+c_{B,\bm{k},\downarrow }\right\}^{\text{T}}$ that hybridizes sublattices but not spin, while ${\bm \tau}'$ is the vector of Pauli matrices in this basis;
also,
$d_{0}=2t\cos k_{y}$,  and $\bm{d}^{\gamma }( \bm{k})
=\left( 0,d_{y}^{\gamma },d_{z}^{\gamma }\right)$, where 
$d_{y}^{\gamma
}=2t_{J}\left( \gamma \sin k_{x}/2-\cos k_{y}\right)$, and 
$d_{z}^{\gamma
}=2t\gamma \cos k_{x}/2$. The $\bm{d}^{\gamma }( \bm{k})$ vector satisfies
\begin{equation}\bm{d}^{+}( k_{x},k_{y})
=\bm{d}^{-}( k_{x}+\pi ,k_{y}),
\label{dkgamma}
\end{equation}
which relates different $\gamma$ sectors by a shift of half of the Brillouin zone along the $k_x$ direction. As discuss below, the symmetry Eq.\,(\ref{psym}) and the relation Eq.\,\ref{dkgamma} are  essential for understanding the topological properties of  $p$-wave magnets, including the bulk dispersion, spin configurations, band topology and   emergent edge states.

\subsection{Bulk dispersion and spin projections}
We now inspect the consequences of the $p$-wave magnet preserving symmetry $\mathrm{\Sigma}$ in bulk  $p$-wave magnets. 
The dispersion obtained from Eq.\,(\ref{hgamma}) is given by
\begin{equation}
E_{\gamma }^{\pm }\left( \bm{k}\right)
=d_{0}\pm \left\vert \bm{d}^{\gamma }\left( \bm{k}\right) \right\vert.
\label{Egamma}
\end{equation}
where $d_{0}$ and $\bm{d}^{\gamma }( \bm{k})$ are given below Eq.\,(\ref{hgamma}). By direct inspection, the bulk energy dispersion   $E_{\gamma }^{\pm }\left( \bm{k}\right)$ satisfies $E_{+}^{\pm }\left( k_{x},k_{y}\right)=E_{-}^{\pm }\left( k_{x}+\pi ,k_{y}\right)$, which is a manifestation of the relation in Eq.\,(\ref{dkgamma}) inherited from the symmetry $\mathrm{\Sigma}$, see also Fig.\,\ref{figure1}(b) for $k_y=0$. Moreover, Eq.\,(\ref{dkgamma}) is also reflected in the eigenfunctions of $H_\gamma(\bm k)$, an effect that can be revealed e. g., in the spin expectation value. In the original basis of Eq.\,(\ref{H1k}), the spin operators are defined as $S_{i}=\sigma _{i}\tau _{0}$ with $i=x,y,z$.  Thus, the in-plane components break the symmetry $\mathrm{\Sigma}$, i.e., $\left[ S_{x/y},\mathrm{\Sigma }\right] \neq 0$, while the out-of-plane component $S_{z}$ preserves, i.e., $\left[ S_{z},\mathrm{\Sigma }\right] =0$.  

Then, after transforming to the eigenspace of $\mathrm{\Sigma}$, 
where spin operators are denoted as $\bm{S}^{\prime }$, the in-plane components are off-diagonal mixing the two $\gamma=\pm$ sectors of Eq.\,(\ref{eqh44}), while $S_{z}$ remains block diagonal; hence, $S_{z} \rightarrow S_{z}^{\prime }=\tau _{3}^{\prime }\oplus\tau _{3}^{\prime }$ and is therefore well defined within each block $H_{\gamma }( \bm{k})$ [Eq.\,(\ref{hgamma})]. 
As a result, although the system is featured by the in-plane coplanar non-colinear magnet moments, the in-plane spin expectation vanishes 
$\langle S^{\prime}_{x/y}\rangle=0$ due to the compensation between the bonding and anti-bonding state of A and B sublattices. 
Notably, the out-of-plane spin expectation value is finite and reads 
\begin{equation}
\left\langle S_{z}^{\prime, \gamma ,\pm }\left( \bm{k}\right) \right\rangle 
=\pm 
\frac{d_{z}^{\gamma }\left( \bm{k}\right) }{\left\vert \bm{d}%
^{\gamma }\left( \bm{k}\right) \right\vert }=\pm \gamma \frac{2t}{%
\left\vert \bm{d}^{\gamma }\left( \bm{k}\right) \right\vert }\cos
\frac{k_{x}}{2}\text{.}
\label{spinexptgamma}
\end{equation}%
where $\gamma=\pm$ labels the two eigenvalue sectors of $\Sigma$. Thus, the out-of-plane spin expectation inherits the $\mathrm{\Sigma}$ symmetry through
$\left\langle S_{z}^{\prime, +,\pm }\left( k_{x},k_{y}\right) \right\rangle
=\left\langle S_{z}^{\prime, -,\pm }\left( k_{x}+\pi ,k_{y}\right) \right\rangle$,
consistent with the bulk dispersions [Eq.\,(\ref{Egamma})] and depicted in Fig.\,\ref{figure1}(b). 
Importantly, the bulk dispersion given by Eq.\,(\ref{Egamma}) and the spin expectation value  in Eq.\,(\ref{spinexptgamma}) demonstrate that the unconventional $p$-wave magnet is \textit{not} simply characterized by a $\bm{k}$-odd spin polarization, as might be naively expected.
Although the relation $E_{\uparrow}(\bm{k})=E_{\downarrow}(-\bm{k})$ is commonly and correctly used to characterize the momentum-dependent spin-split Fermi surface in a simplified $p$-wave two-band model \cite{Yuri2025Superconducting}, such a relation is time-reversal symmetric and therefore is not compatible with a proper magnetic system.
This apparent mismatch is now resolved by Eqs.\,(\ref{Egamma}) and (\ref{spinexptgamma}): states with opposite spin polarizations belong to different $\gamma$ sectors related by the $\mathrm{\Sigma}$ symmetry, leading to a complete relation $E^{\gamma}_{\uparrow}(\bm{k})=E^{-\gamma}_{\downarrow}(-\bm{k})$ and 
$\left\langle S_{z}^{\prime, \gamma ,\pm }\left( \bm{k}\right) \right\rangle  = -\left\langle S_{z}^{\prime, -\gamma ,\pm }\left( \bm{-k}\right) \right\rangle $, as indicated by the gray double-head arrow in Fig.\,\ref{figure1}(b).
While Eq.\,(\ref{spinexptgamma}) shows that such $\left\langle S_{z}^{\prime, \gamma ,\pm }\left( \bm{k}\right) \right\rangle$ is even in momentum, the $p$-wave parity of the magnet becomes evident when comparing different $\gamma$ sectors.
Thus, starting from the fundamentally defining symmetry of the $p$-wave magnet [Eq.\,(\ref{psym})], the above analysis helps understand the vanishing in-plane spin expectation values and the emergence of  an out-of-plane spin expectation component along with its   $p$-wave nature.

\subsection{Semi-Dirac points and relativistic-like spin-momentum locking}
To deepen our understanding of the $p$-wave magnetic symmetry [Eq.\,(\ref{psym})] on the bulk state, we now analyze the reduced block-diagonal Hamiltonian $H_{\gamma }\left( \bm{k}\right)$ in Eq.\,(\ref{hgamma}) and its dispersion $E_{\gamma }^{\pm }\left( \bm{k}\right)$. 
For each $\gamma$ sector, the band structure [Eq.\,(\ref{Egamma})] contains two band touching points at $\bm{K}_{\zeta }^{\gamma }=\left( \zeta \gamma \pi/a , \left( 1-\zeta \right) \pi /2a\right)$, with $\zeta=\pm1$. 
The yellow circles in Fig.\,\ref{figure1}(b) indicates $\bm{K}_{+1}^{\gamma }$ belonging to different $\gamma$ sectors.
Around these points, Eq.\,(\ref{hgamma}) reduces to
\begin{equation}
H_{\zeta }^{\gamma }\left( \bm{q}\right) =\zeta 2t\tau _{0}^{\prime
}-\zeta t_{J}q_{y}^{2}\tau _{2}^{\prime }+\gamma tq_{x}\tau _{3}^{\prime }%
\text{,}
\label{hgammaSemiDirac}
\end{equation}%
where $\bm{q}=\bm{k}-\bm{K}_{\zeta }^{\gamma }$ is the momentum measured from the band-touching point. 
The reduced Hamiltonian in Eq.\,(\ref{hgammaSemiDirac}) takes the form of a semi-Dirac Hamiltonian \cite{Shao2024SemiDirac}, characterized by a linear and relativistic-like dispersion along $q_x$, while a quadratic and nonrelativistic one along $q_y$, as shown in Fig.\,\ref{figure1}(c).
Also, around each semi-Dirac point, the spin expectation value given by Eq.\,(\ref{spinexptgamma}) takes the form of 
\begin{equation}
\left\langle S_{z}^{\zeta ,\gamma ,\pm }\left( \bm{k}\right)
\right\rangle \propto \pm \zeta \gamma tq_{x}\text{.}
\label{spinexpsemiDirac}
\end{equation}
which linearly depends on the momentum $q_x$.
Therefore, although the spin splitting of the $p$-wave magnet is nonrelativistic and does not originate from conventional spin-orbit coupling, its quasiparticle states exhibit semi-Dirac behavior with a relativistic-like spin-momentum locking due to the linear momentum dispersion. 
This linear dispersion and the emergent band crossing are preserved by the $p$-wave symmetry, similar to the the edge states in two-dimensional topological insulators protected by the time-reversal symmetry \cite{Qi2011Topological,Hasan2010Colloquium}.
It is also worth noting that Eq.\,(\ref{spinexpsemiDirac}) also reveals the odd-momentum parity of the spin polarization at the semi-Dirac points, unveiling the parity of  $p$-wave magnetic phase.

\subsection{Two-dimensional Zak phase}
The emergence of the semi-Dirac points, largely overlooked in the literature, suggests that $p$-wave magnet can be seen as materials with an intrinsic Dirac-like physics, a broadly used property to characterize topological materials \cite{Shao2024SemiDirac,Qi2011Topological,Hasan2010Colloquium,Armitage2018Weyl,Lv2021Experimental}. 
For this reason, in this part we examine the intrinsic band topology of   $p$-wave magnets.
We start by focusing on the block-diagonal Hamiltonian $H_{\gamma }\left( \bm{k}\right)$ in Eq.\,(\ref{hgamma}), which exhibits the chiral symmetry
\begin{equation}
\left\{ H_{\gamma }\left( \bm{k}\right) ,\tau _{x}^{\prime }\right\} =0
\label{hchiral}
\end{equation}%
for $d_{0}=0$ \footnote{Restoring the $d_{0}$ term in Eq.\,(\ref{hgamma}) breaks the chiral symmetry. 
However, because this term is proportional to $\tau _{0}^{\prime }$ and commutes with the remaining part of the Hamiltonian, it does not modify the corresponding topological properties. We have confimed this point.} and where   $\{\cdots\}$ is the anti commutator. 
In this limit, $H_{\gamma }\left( \bm{k}\right)$ can be viewed as an extended Su-Schrieffer-Heeger (SSH) chain along the $x$ direction stacked along the $y$ direction \cite{PhysRevB.106.245109,PhysRevB.100.075437}. 
In the SSH chain, the band topology can be visualized by following the endpoint of the vector $\left( d_{z}^{\gamma },d_{y}^{\gamma }\right)$ as $k_{x}$ runs over the Brillouin zone, and determining whether the resulting loop encloses the origin \cite{Asboth2016Short}.
This can be visualized in  Fig.\,\ref{figure1}(d), which shows the trajectories traced by $\left( d_{z}^{\gamma },d_{y}^{\gamma }\right)$ for different $k_{y}$ and $\gamma$, with the winding directions indicated by arrows.
Each trajectory forms a closed ellipse with semi-major axis $2t$ along the $d^{\gamma}_{z}$ direction and semi-minor axis $2t_{J}$ ($t_{J}<t$) along the $d^{\gamma}_{y}$ direction, centred at $\left( 0,-2t_{J}\cos k_{y}\right)$.
Therefore, in the absence of $p$-wave magnetism ($t_J=0$), the elliptical trajectory collapses into a line, and the corresponding winding structure is no longer well defined.
By contrast, for $t_J\neq0$, as $k_{y}$ varies from $-\pi$ to $0$, the elliptical trajectories evolve from the left half-plane (with its right boundary tangent to the $d_{z}^{\gamma }$) to the right half-plane (with its left boundary tangent to the same axis). 
This evolution is reversed when $k_{y}$ varies from $0$ to $\pi$.  The trajectory evolutions are therefore symmetric with respect to $k_{y}=0$, consistent with the $k_{y}$-evenness of $\bm{d}^{\gamma }$ in Eq.\,(\ref{hgamma}).  
This property of whether the loop encloses the origin is quantified by the winding number \cite{Asboth2016Short}
\begin{equation}
w^{\gamma }\left( k_{y}\right) =\frac{1}{2\pi i}\int_{-2\pi }^{2\pi }dk_{x}%
\frac{d}{dk_{x}}\ln \left( -d_{z}^{\gamma }+id_{y}^{\gamma }\right).
\label{windingnumber}
\end{equation}%
Since the trajectories of the two $\gamma=\pm$ sectors are identical, they carry the same winding number, i.e., $w^{+}=w^{-}$. 
The winding numbers are shown in Fig.\,\ref{figure1}(d) as a function of $t_{J}$ and $k_{y}$: in a non-magnetic system ($t_{J}=0$), the winding numbers are ill-defined because the system is completely gapless.
while $w^{+}=w^{-}=\text{sign}(t_{J})$ for a $p$-wave magnet with $t_{J}\neq0$ at $k_{y}\neq0$; at   the semi-Dirac points   $k_{y}=0,\pi$, the winding numbers read $w^{+}=w^{-}=\text{sign}(t_{J})/2$. 
Therefore, a nonzero winding number persists throughout the full $k_{y}$ space depending on the sign of $t_{J}$, indicating that the band topology is induced by the spin-flip hopping associated with the magnetic atoms carrying coplanar noncollinear magnetic moments in $p$-wave magnets.

At this point, we note that the winding number in  gapped systems can be directly related to the Zak phase and the corresponding fractional polarization \cite{PhysRevLett.118.076803}.
Thus,  the Zak phase for each $\gamma$ sector along the $x$ direction is
\begin{equation}
\begin{split}
Z_{x}^{\gamma}( k_{y})&=\pi w^{\gamma}( k_{y}),\\
P_{x}^{\gamma}\left( k_{y}\right)
&=eZ_{x}^{\gamma}\left( k_{y}\right)/2\pi
\end{split}
\end{equation}
where $e$ is the elementary charge. 
Thus, a nontrivial winding number $w^{\gamma}=\pm1$, emergent in the momentum region between the gapless semi-Dirac points, corresponds to a quantized Zak phase $Z_{x}^{\gamma}=\pm\pi$ and a fractional polarization $P_{x}^{\gamma}=\pm e/2$ in each $\gamma$ sector. 
In contrast, applying the same analysis along the $k_y$ direction
yields a vanishing winding number and hence $Z_{y}^{\gamma}=0$. 
The bulk topology of the $p$-wave magnet can therefore be characterized by the $\mathrm{\Sigma}$-resolved two-dimensional Zak phase
$\left( Z_{x}^{\gamma},Z_{y}^{\gamma}\right)=\left( \pi,0\right)$,
or, equivalently, by the corresponding fractional polarization
$\left( P_{x}^{\gamma},P_{y}^{\gamma}\right)
=\left( e/2,0\right)$.
Since the full Hamiltonian consists of the two $\gamma=\pm$ sectors, the total Zak phase of the system is obtained by summing the contributions from the two sectors as $Z_{i}=Z_{i}^{+}+Z_{i}^{-}$,
with $i=x,y$, hence giving
\begin{equation}
[ Z_{x},Z_{y}]=\left[ 2\pi\,\text{sign}(t_{J}),0\right],
\label{Zakphase}
\end{equation}
for all $k_y$ between the between the semi-Dirac points.
In this regard, the anisotropic semi-Dirac band touching in the bulk energy dispersion Eq.\,(\ref{hgammaSemiDirac}) renders the unconventional $p$-wave magnet an intrinsically topological system, characterized by a nontrivial anisotropic two-dimensional Zak phase with fractional polarization.

\subsection{Anti-helical edge states}
Having established the topological nature of bulk $p$-wave magnets, we now exploit the bulk-boundary correspondence \cite{Qi2011Topological,Hasan2010Colloquium} and investigate what type of boundary modes arise in the unconventional $p$-wave magnet due to the anisotropic two-dimensional Zak phase $Z_{x}$ [Eq.\,(\ref{Zakphase})]. 
To reveal the consequence of the nontrivial phase $Z_{x}$, we construct a $p$-wave magnet nanoribbon by Fourier transforming Eq.\,(\ref{H1k}) into real space along $x$, while retaining $k_{y}$ as a good quantum number. 
The length of the nanoribbon is denoted by $L_{x}=N_{x}a$  with $N_{x}$ corresponding to the number of sites and $a$ is the lattice spacing along $x$.
With this, we first  analyze the    energy spectrum which is presented in Fig.\,\ref{figure1}(f) as a function of $k_{y}$.  The first observation is that the system exhibits a globally gapless bulk spectrum.  However, for values of $k_y$ with a nontrivial winding number $w^\gamma=1$ (upper plot in Fig.\,\ref{figure1}(f)), the bulk spectrum is locally gapped, and, interestingly, in-gap states emerge (orange solid and green dashed curves).  
We have verified that there are four in-gap states in total, two of which are  localized near the left boundary of the nanoribbon, while the remaining two are localized near the right boundary.
These four in-gap states can therefore be identified as edge states (see more below).
At each edge, the two edge states are predominantly localized on sublattices $A$ and $B$, as indicated by the orange solid and green dashed curves in Fig.\,\ref{figure1}(f), respectively.
Furthermore, despite being localized on different sublattices and at opposite edges, all four edge states share the same $\cos k_y$-type dispersion, resulting in a fourfold degeneracy of the edge-state spectrum.
For completeness, we have also inspected a $p$-wave nanoribbon with finite length along $y$  and periodic along $k_x$;  we obtained a spectrum that is metallic and that no edge states appear, which is consistent with the trivial Zak phase along the $y$ direction [Eq.\,(\ref{Zakphase})].

To further establish the localized nature of the in-gap states shown in Fig.\,\ref{figure1}(f) and characterize their spin texture, Fig.\,\ref{figure1}(g) presents the spatial distribution of the in-plane spin expectation value $\langle S_x\rangle$ as a function of $x$ and $k_y$ for a $p$-wave magnetic nanoribbon with sublattices $A$ and $B$ terminating the left and right boundaries, respectively.
This spin expectation value vanishes at the semi-Dirac points, at $k_y=0$ and $\pm\pi/a$, where the edge states merge into the bulk [see yellow circles in Fig.\,\ref{figure1}(f)]. 
For $k_y$ away from these semi-Dirac points, $\langle S_x\rangle$ is finite.  
Particularly, at the left edge ($x=0$), the edge state localized on sublattice $A$ has $\langle S_x\rangle=-1$, whereas the edge state localized on sublattice $B$ has $\langle S_x\rangle=+1$.
At the right edge, the relation is reversed: the edge state localized on sublattice $A$ has $\langle S_x\rangle=+1$, whereas that localized on sublattice $B$ has $\langle S_x\rangle=-1$. 
This behavior binds to the edge position, in-plane spin polarization, and sublattice degree of freedom, giving rise to an \emph{edge-spin-sublattice binding effect} as   illustrated in the inset of Fig.\,\ref{figure1}(g). Furthermore, we have confirmed that the other two spin components of the edge states, $\langle S_{y,z}\rangle$, vanish.
Interestingly, although only the out-of-plane spin expectation value is allowed in the bulk states of the unconventional $p$-wave magnet [see Eq.\,(\ref{spinexptgamma}) and Fig.\ref{figure1}(b)], the edge states exhibit \textit{only} an in-plane spin polarization that is intrinsically tied to both the edge and sublattice degrees of freedom.

The microscopic origin of the edge states  discussed above and their edge-spin-sublattice binding effect [Fig.\,\ref{figure1}(f,g)] can be efficiently understood by looking at the edge states wavefunctions. 
For this purpose, we now analyze them in Eq.\,(\ref{H1k})  keeping $k_{y}$ as a good quantum number and expanding the Hamiltonian around $k_{x}=0$  for simplification but with loss of generality. 
In the considered geometry, translational symmetry along $x$   is broken, resulting in $k_{x}\rightarrow-i\partial _{x}$. 
Following the standard procedure for edge states \cite{shen2012topological}, we solve the boundary problem and the states at the $l$-edge ($l\in\{L,R\}$) can be written as 
\begin{equation}
\psi _{l}( x) =\chi _{l} f_{l}( x),
\label{psiedge}
\end{equation}%
which separates into a spin-sublattice four-spinor part $\chi _{l}$ and a spatial part $f_{l}( x)$. 
On one hand, the spatial profiles are given by
$f_{L}( x)=e^{-x / \xi _{0}}\sin \kappa x$,
and 
$f_{R}( x)=f_{L}( L_{x}-x)$,
where $\kappa =a^{-1}\sqrt{8-a^{2}\xi _{0}^{2}}$ determines the spatial oscillation arising from the confinement, while $\xi_{0}=  |a t / (2t_J)|$ characterizes the spatial decay of the edge states towards the bulk. 
As evident, $\xi _{0}$ defines the localization length of the edge states, and, notably, is finite only when the key ingredient for realizing $p$-wave magnet is nonzero, namely,  $t_{\rm J} \neq 0$.
Thus,  the emergence  of   edge states in  the   $p$-wave magnet described by Eq.\,(\ref{H1k})  is a natural consequence of the spin-flip hopping $t_J$ due to the in-plane coplanar non-collinear magnetic moments  defining   $p$-wave magnetism.

On the other hand, the spinor components in Eq.\,(\ref{psiedge}) read
\begin{equation}
\label{edgechi}
\chi _{L} =A_{\leftarrow }+B_{\rightarrow }, \qquad
\chi _{R} =A_{\rightarrow }+B_{\leftarrow }\,,
\end{equation}%
where $A_{\leftarrow }$ denotes an edge-state component localized on sublattice $A$ with spin polarization along the negative $x$ direction ($\langle S_x \rangle = -1$), which can be written explicitly as
\begin{equation}
A_{\leftarrow }=\chi _{\sigma _{x}}^{-}\otimes \chi _{\tau _{z}}^{+}\,.
\end{equation}
Here, $\chi _{\sigma _{x}}^{\sigma }$ and $\chi _{\tau _{z}}^{\tau }$ are eigenstates of $\sigma _{x}$ and $\tau _{z}$ with eigenvalues $\sigma=\pm1$ and $\tau=\pm1$, respectively. 
The remaining components $B_{\rightarrow }$, $A_{\rightarrow }$, and $B_{\leftarrow }$ are defined analogously.
This notation is adopted to clarify the edge-spin-sublattice binding: 
At the left edge, the component localized on sublattice $A$ ($B$) is spin-$\leftarrow$ ($\rightarrow$) polarized, while it is reversed at the right edge.
Therefore, the superposition and spinor structure in Eqs.\,(\ref{edgechi})  reflect that the two edge states are localized on different sublattices at each of the left and right boundaries of the $p$-wave magnet nanoribbon, confirming the   numerical results shown in Fig.\,\ref{figure1}(f). 
Moreover, Eqs.\,(\ref{edgechi}) also show that, at a given edge, the states localized on different sublattices carry opposite in-plane spin polarizations.
More importantly, the existence of  $\mathrm{\Sigma}$ [Eq.\,(\ref{psym})] relates the two components at each edge [Eq.\,(\ref{edgechi})] via
\begin{equation}
\mathrm{\Sigma }A_{\leftarrow }=B_{\rightarrow },
\qquad
\mathrm{\Sigma }A_{\rightarrow }=B_{\leftarrow }.
\label{edgeRelation}
\end{equation}
This is consistent with the defining symmetry of the $p$-wave magnet, under which the system remains invariant upon a half-unit-cell translation along the $x$ direction accompanied by a spin flip.
Therefore, the symmetry $\mathrm{\Sigma}$  [Eq.\,(\ref{psym})] is encoded not only in the out-of-plane spin expectation value of the bulk states [Eq.\,(\ref{spinexptgamma})], but also in the in-plane spin polarization of the boundary states through the edge-spin-sublattice binding effect [Eq.\,(\ref{edgeRelation})].

Another characteristic   of the edge states that we have already numerically anticipated in   Fig.\,\ref{figure1}(e) is their degenerate $\cos k_y$-type dispersion. To understand its origin, we project the bulk Hamiltonian [Eq.\,(\ref{H1k})] onto the subspace of the  edge states located on the left and right sides, namely,  onto $\left\{ \psi _{L},\psi _{R}\right\}^{\text{T}} \equiv \left\{ A_{\leftarrow }, B_{\rightarrow}, A_{\rightarrow }, B_{\leftarrow }
\right\}^{\text{T}}$ using Eqs.\,(\ref{psiedge}, \ref{edgechi}). 
With this, we  obtain an effective edge Hamiltonian given by 
\begin{equation}
H_{\rm edge} (k_y)=2t\cos a_y k_{y}\left( 
\begin{array}{cccc}
g & 0 & \delta  & 0\\ 
0 & g & 0 & \delta  \\
\delta^{*}  & 0 & g & 0 \\
0 & \delta^{*}  & 0 &  g 
\end{array}%
\right),
\label{Hedge}
\end{equation}%
where the diagonal element $g=2\int_0^{L_x} dxf_{L}^{2}\left( x\right)$ determines the energy of each edge, while the off-diagonal term $\delta =-i4t_{J}/t \int_0^{L_x} dxf_{L}( x) f_{R}( x)$ describes the coupling between states localized at opposite edges induced by the the spin-flip hopping $t_{ J}$ due to the local in-plane coplanar non-collinear magnetic moments.
In the limit $L_{x}\gg \xi_0$, $|\delta|$ vanishes.
Eq.\,(\ref{Hedge}) then demonstrates that the four edge states of the unconventional $p$-wave magnetic nanoribbon [Eqs.\,(\ref{psiedge})--(\ref{edgechi})] become degenerate with the dispersion $2tg\cos a k_y$, consistent with the numerical spectrum shown in Fig.\,\ref{figure1}(f) where $L_{x}\gg \xi_0$. 
This degeneracy is also revealed in the propagation of the edge states, characterized by the velocity expectation value
$v^{\tau,\sigma}_y = 1/\hbar \langle \tau_\sigma |\partial_{k_y} H_{\rm edge} (k_y) | \tau_\sigma \rangle = 2tga \sin a k_y$,
with $\tau \in \{ \rm A, \rm B \}$ and $\sigma \in \{ \leftarrow, \rightarrow \}$ denoting the sublattice and spin, respectively.
Therefore, despite possessing distinct spin-sublattice binding configurations, the four edge states of the unconventional $p$-wave magnetic nanoribbon are degenerate and co-propagate with identical velocities: modes with $k_y > 0$ ($k_y < 0$) propagate along positive (negative) $y$ direction with $v^{\tau,\sigma}_y>0$ ($v^{\tau,\sigma}_y<0$) as indicated by the solid (dashed) arrows in Fig.\,\ref{figure1}(e).

Thus, by analyzing  the symmetries that preserve $p$-wave magnetism, we identify that $p$-wave magnets are intrinsically topological and belong to a two-dimensional anisotropic Zak phase [Eq.\,(\ref{Zakphase})]. 
The topology of $p$-wave magnetism is characterized by a nontrivial Zak phase $Z_{x}$, which enables topologically protected spin-sublattice-bound edge states related by discrete $p$-wave-magnet-preserving symmetry $\mathrm{\Sigma}$ [Eq.\,(\ref{edgeRelation})] and co-propagating along $y$ direction with the same dispersion [Eq.\,(\ref{Hedge})] and velocities, see Fig.\,\ref{figure1}(e). 
The one-dimensional winding number  giving  these   edge states is thus embedded in the two-dimensional bulk, analogous to the anti-chiral edge states proposed in modified Haldane models \cite{PhysRevLett.120.086603}. 
Moreover, the two sets of edge states are related by the discrete $p$-wave-magnet-preserving symmetry $\mathrm{\Sigma}$ [Eq.\,(\ref{edgeRelation})], which simultaneously exchanges the sublattice and flips the spin. Eq.\,(\ref{edgeRelation}) is reminiscent of the helical edge states in quantum spin Hall insulators \cite{Hasan2010Colloquium,Qi2011Topological}, where the two counter-propagating helical partners are related by time-reversal symmetry.
In this regard, we can identify the resulting boundary modes of the   $p$-wave magnet as \emph{anti-helical edge states} [Fig.\,\ref{figure1}(e)], where two co-propagating anti-helical partners are related by the discrete $p$-wave-magnet preserving symmetry $\mathrm{\Sigma}$ rather than by time-reversal symmetry.

\subsection{Effect of terminating sublattices}

We have shown that $p$-wave magnets host anti-helical edge states exhibiting an edge-spin-sublattice binding effect, both numerically [Fig.\,\ref{figure1}(f,g)] and analytically [Eqs.\,(\ref{psiedge})--(\ref{edgeRelation})].
For an $A$-$B$-terminated nanoribbon, where sublattices $A$ and $B$ terminate the left and right boundaries, respectively, the edge state localized on sublattice $A$ ($B$) is spin-$\leftarrow$ (spin-$\rightarrow$) polarized at one edge, while the corresponding spin polarization is reversed at the opposite edge.
Because the spin polarization of the edge states is bound to the sublattice degree of freedom, their spin structure can be reconstructed at the atomic scale by changing the terminating sublattice at the boundary.
It is therefore instructive to explore nanoribbons with distinct sublattice terminations.

We first assess an $A$-$A$-terminated nanoribbon, obtained by removing the rightmost $B$ sublattice from the original $A$-$B$-terminated nanoribbon with confinement along the $x$ direction; see the first panel of Fig.\,\ref{figure1}(h).
We then obtain the   spatial distribution of the in-plane spin expectation value $\langle S_x\rangle$ and present it in the middle panel of Fig.\,\ref{figure1}(h) as a function of $x$ and $k_{y}$. 
The spatial distribution of $\langle S_x\rangle$ shows that the edge-spin-sublattice binding remains unchanged at the left edge, where the opposite spin polarizations associated with sublattices $A$ and $B$ compensate each other and hence yield a vanishing net spin polarization.  In contrast,   the right edge is completely reconstructed: the edge state is localized only on sublattice $A$ and carries $\langle S_x\rangle=+1$, see  second from top in Fig.\,\ref{figure1}(h). 
Therefore, the $A$-$A$ termination  realizes a nanoribbon with edge states where the spin polarization is compensated
at the left boundary but a spin-polarized edge state at the right boundary. 
By further removing the leftmost $A$ sublattice, a termination with $B$-$A$ sublattices is realized, as illustrated in the third panel of Fig.\,\ref{figure1}(h). 
In this case, the  spatial distribution of the in-plane spin expectation value is shown in the fourth panel of Fig.\,\ref{figure1}(h), which demonstrates that the left edge  is then reconstructed having  the edge state  localized only on sublattice $B$ with $\langle S_x\rangle=+1$, while the right-edge state remains localized on sublattice $A$ with $\langle S_x\rangle=+1$. Consequently, the $B$-$A$ termination yields spin-polarized edge states with the same in-plane spin polarization at both boundaries, as shown in Fig.\,\ref{figure1}(h). 
Thus, by engineering the sublattice termination of $p$-wave magnet nanoribbons, it is possible to design spin-polarized edge states.

The origin of this termination-controlled spin reconstruction can be understood from the discrete $p$-wave-magnet-preserving symmetry [Eq.\,(\ref{psym})].
In unconventional $p$-wave magnets, the compensated magnetization originates from the fact that opposite-spin states belonging to different sublattices are related by a half-unit-cell translation and spin rotation \cite{Hellenes2023,Johannes2026Microscopic}. 
Thus, net magnetization vanishes in each unit cell.
For the full $A$-$B$ termination shown in Fig.\,\ref{figure1}(g), both members of each $\mathrm{\Sigma}$-related pair are present [see Eq.\,(\ref{edgeRelation})], and their opposite spin polarizations compensate, thereby rendering the spin-degenerate edge-state spectrum [Fig.\,\ref{figure1}(f)]. 
By removing one member of this pair at the boundary, the remaining spin polarization can no longer be compensated, giving rise to a finite spin polarization at the edge, as shown in Fig.\,\ref{figure1}(h).
Given that the compensated magnetization originates from the two anti-helical partners elated by the discrete $p$-wave-magnet preserving symmetry $\mathrm{\Sigma}$, breaking  such edge spin compensation is destroyed by engineering the terminating sublattices where $\mathrm{\Sigma}$ is broken \textit{locally}. 
This is different from what occurs in spin Hall insulators \cite{Hasan2010Colloquium,Qi2011Topological}, where helical edge states are globally protected by time reversal symmetry, and a net edge-state spin polarization generally requires time-reversal-symmetry breaking by means of external magnetic fields or ferromagnetic proximity effect. 
In the considered $p$-wave magnet, different sublattice termination  enables switching between spin-compensated and spin-polarized   anti-helical edge states without  invoking external magnetism, which can be of  potential use for  magnetic-field-free spintronic devices with atomic-scale control.

\subsection{Conductance signals of   anti-helical edge states}

\begin{figure}[t!]
    \centering
    \includegraphics[width=0.99\linewidth]{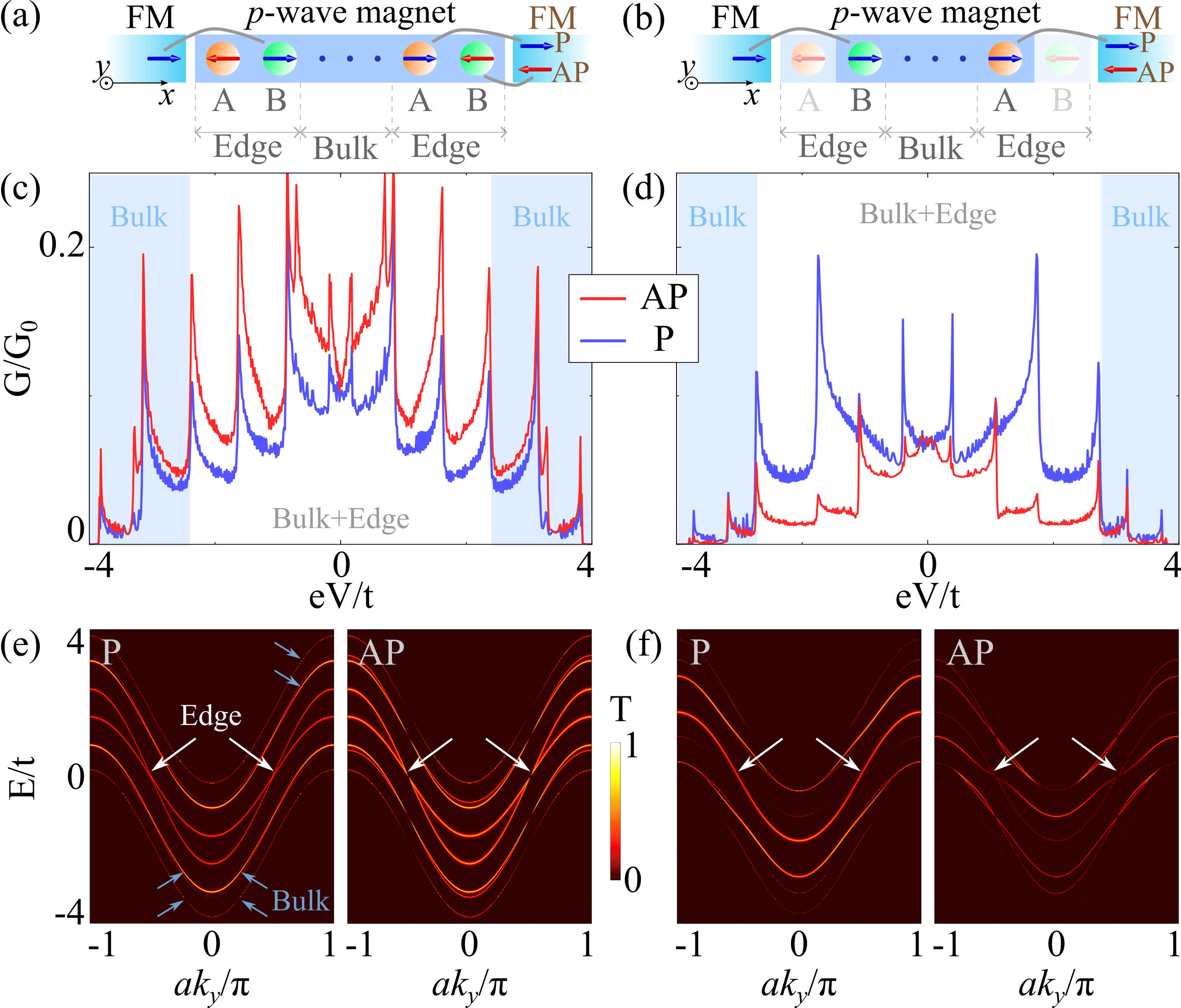}
    \caption{ 
  (a) Sketch of a junction formed by a $p$-wave magnet coupled to two ferromagnets (FMs) leads.
  The magnetizations of the FMs are oriented along the $x$ direction and can form parallel (P) and antiparallel (AP) configurations, in which the magnetizations of the two FMs are aligned in the same and opposite directions, respectively.
  (b) Same as (a) but for a junction with $B$-$A$ termination.
  (c) Conductance of the junction as a function of energy $E$ in the P and AP configurations in the unit of $G_0 = We^2/(2\pi h)$ with the $W$ denoting the sample width.
  The energy windows in which the conductance and transmission are dominated by the bulk states are shaded in light blue.
  (d) Same as (c) but for a junction with $B$-$A$ termination.
  (e) shows the transmission probability as a function of $E$ and $k_{y}$ in both P and AP configurations.
  The white (light blue) arrows indicates  the transmission contributed by the edge (bulk) states.
  (f) Same as (e) but for a junction with $B$-$A$ termination.
  Parameters: in the FMs, $t=1$, $U_{l}=0$, and $m_x=4t$; length of the $p$-wave magnet $d=5a$; interfacial coupling $t_c=0.25$; all other parameters are the same as in Fig.\,\ref{figure1}. 
    }
    \label{figure2}
\end{figure}

After establishing the topological origin of anti-helical edge states  in $p$-wave magnets, we now turn our attention to identifying transport signals for their detection, with emphasis on how their characteristic edge-spin-sublattice binding effect can be detected. 
To assess a useful transport, it is worth noting that, while the edge states are spin polarized,  their opposite spin polarizations associated with the two sublattices compensate each other [Fig.\,\ref{figure1}(g)] and can therefore obscure a spin-selective transport signal. 
To tackle this unavoidable issue, we attach two ferromagnetic (FM) metallic electrodes, whose magnetizations are collinear with the spin polarization of the edge states in the $p$-wave magnet, as sketched in Fig.\,\ref{figure2}(a). 
This configuration activates a spin-selective transport response and can directly probe the edge-spin-sublattice binding effect. 
Moreover, we note that this binding effect also manifests in the reversal of the edge-state spin polarization between the two opposite boundaries for the same sublattice [Fig.\,\ref{figure1}(g)], and is thus essential to examine how these edge states respond when the magnetizations of the two FM electrodes are arranged in the parallel (P) and antiparallel (AP) configurations [Fig.\,\ref{figure2}(a)]. 
With this, we proceed to describe the junction and conductance.
 
The junction Hamiltonian is 
$H_{\text{junc}}(k_{y}) = H_{\text{p}}^{\text{tb}} + H_{\text{lFM}} + H_{\text{rFM}} + H_{\text{C}}$, 
where $H_{\text{p}}^{\text{tb}}$ is the tight-binding version of Eq.\,(\ref{H1k}) for the $p$-wave magnet of length $d$ obtained after Fourier transformation to real space along $x$, while $H_{\text{lFM}}$ and $H_{\text{rFM}}$ are the tight-binding Hamiltonians of the left and right FM electrodes, respectively. 
The hopping amplitude in the FM leads is $t=1$, identical to that in the $p$-wave magnet; the chemical potential in the FM leads is $U_l=0$, while the magnetization of the left FM is $\bm{m}=(m_x,0,0)$. 
For the right FM, the magnetization is $\bm{m}$ and $-\bm{m}$ for the P and AP configurations, respectively.
Moreover, $H_{\text{C}}$ describes the coupling between the FM leads and the central $p$-wave magnet, with $t_c$ characterizing the interface transparency at $x=0$ and $x=d$. 
At zero temperature, the conductance is given by \cite{Datta1997Electronic,Fu2025All}
\begin{equation}
G(E) = \frac{e^{2}}{h} \sum_{k_{y}} 
T(k_{y},E), 
\label{conductance}
\end{equation}
where $T(k_{y},E)$ is the transmission probability for incident electrons with energy $E$ and transverse momentum $k_y$, obtained via  
\begin{equation} 
T(k_{y},E) = 
\mathrm{Tr}\left[ \Gamma_{L} G_{LR}^{r} 
\Gamma_{R} G_{LR}^{a}\right].
\label{transmission}
\end{equation}
Here, $\Gamma_{L/R}=i(\Sigma_{L/R}^{r}-\Sigma_{L/R}^{a})$ denoting the linewidth function, $\Sigma_{L/R}^{r}$ the self-energies induced by the FM leads, and $G_{LR}^{r}=(E-H_{\text{p}}^{\text{tb}}-\Sigma_{L}^{r}-\Sigma_{R}^{r})^{-1}$ the retarded Green's function, obtained within a recursive lattice Green's function framework \cite{Datta1997Electronic,Fu2025All,PhysRevB.55.5266,Anantram2008Modeling,LopezSancho1985Highly}. 
Note that, to obtain strong signals of the edge states, it is convenient to inspect regimes where the $p$-wave magnet length ($d$) is shorter than the edge state localization length [see $\xi_0$ in Eq.\,(\ref{psiedge})], namely, $d\ll2\xi_0$.

We first examine the junction consisting of a $p$-wave magnet with the $A$-$B$ termination sandwiched between two FM leads, as shown in Fig.\,\ref{figure2}(a).
For the P (AP) configuration, the corresponding tunneling conductance is denoted by $G_{\rm P}$ ($G_{\rm AP}$), which is shown as a function of applied bias in Fig.\,\ref{figure2}(c). 
For small $|eV|$, surprisingly, the conductance in the AP configuration exceeds that in the P configuration, i.e., $G_{\rm AP}>G_{\rm P}$; this is distinct to what conventionally occurs in ferromagnet junctions with suppressed AP conductance \cite{Hirohata2020Review,DalDin2024Antiferromagnetic}.  
We attribute this higher $G_{\rm AP}$ to the edge-spin-sublattice binding of the   anti-helical edge states, as   illustrated in Fig.\,\ref{figure2}(a):
an incident electron from the left FM electrode with spin-$\rightarrow$ polarization selectively couples to the $B$ sublattice at the left boundary of the $p$-wave magnet because of the spin alignment imposed by the edge-spin-sublattice binding.
At the right boundary, the preferred coupling depends on the magnetic configuration of the right FM electrode:
In the P configuration, the right FM electrode is spin-$\rightarrow$ polarized and therefore couples preferentially to the $A$ sublattice, whereas in the AP configuration, the spin-$\leftarrow$-polarized right FM electrode couples exclusively to the $B$ sublattice, as illustrated in Fig.\,\ref{figure2}(a).
Consequently, in the AP (P) configuration, the two FM electrodes couple to identical (different) terminating sublattices of the $p$-wave magnet.
The edge-spin-sublattice binding therefore suppresses the transmission in the P configuration while favoring that in the AP configuration, leading to the anomalous conductance relation $G_{\rm AP}>G_{\rm P}$ shown in Fig.\,\ref{figure2}(c) when the bias lies within the energy window dominated by the edge-state contribution.

Further evidence of the edge-state-assisted transport can be seen in Fig.\,\ref{figure2}(e), where we plot the transmission probability $T(k_{y},E)$ [Eq.\,\ref{transmission}] as a function of $E$ and $k_{y}$ for our $p$-wave magnet junction with the right FM in the P and AP configurations.
While at first sight both configurations show a similar behavior in Fig.\,\ref{figure2}(e) due to strong bulk-state contribution, the transmission probability in the AP configuration ($T\sim 0.8$) is stronger than in the P configuration ($T\sim 0.5$) for the the energies within $|E|/t< 3$ where the edge-state contribution is included, resulting in $G_{\rm AP}>G_{\rm P}$ in Fig.\ref{figure2}(b). 
However, at high energies ($|E|/t\geq3$), transport becomes dominated by bulk states and the difference between the P and AP configurations is substantially reduced such that $G_{\rm AP}\simeq G_{\rm P}$ in the bulk-dominated energy regime [Fig.\,\ref{figure2}(c)]. 
This behavior is consistent with the fact that the bulk carries out-of-plane spin polarization [Fig.\,\ref{figure1}(b)], which is perpendicular to the magnetization of the FM leads.
Therefore, having $G_{\rm AP}>G_{\rm P}$  serves as a direct transport signature of the edge-spin-sublattice binding of the  anti-helical edge states in $p$-wave magnets. 
This anomalous behavior corresponds to an inverse magnetoresistance \cite{PhysRevLett.82.4288}, which has been experimentally observed in magnetic tunnel junctions due to spin-dependent tunneling \cite{PhysRevLett.90.186602,PhysRevLett.82.616,PhysRevLett.82.4288}, interfacial contact \cite{PhysRevLett.96.026601}, and spin-orbit coupling \cite{PhysRevLett.115.016803}. 
Hence, the edge-spin-sublattice binding of the anti-helical edge states in $p$-wave magnets offer an alternative topological route toward inverse magnetoresistance.
 
The tunneling conductance can also serve to identify the edge-state spin polarization, which becomes not compensated by removing the terminating sublattices of the $p$-wave magnet [Fig.\,\ref{figure1}(h)]. 
To assess this property in  conductance, we consider a junction where two FM electrodes are connected to a $p$-wave magnet with  the leftmost $A$ and   rightmost $B$ sublattices removed [Fig.\,\ref{figure2}(b)]; the right FM can be in the P or AP configurations.
The conductance in this device is presented in Fig.\,\ref{figure2}(d) as a function of $eV$, where the conventional relation between the P and AP configurations is restored: $G_{\rm AP}<G_{\rm P}$;  this corresponds to the conventional positive magnetoresistance in regular FM junctions \cite{Zutic2004Spintronics,Moodera1999SpinTunneling}.
The underlying mechanism of the higher $G_{\rm P}$ in our $p$-wave magnetic junction, however, is different from that of conventional FM junctions, which should be understood via the coupling between the FM leads and the edge states: 
by removing the leftmost $A$ sublattice, the left FM couples only to the $B$ sublattice due to the spin alignment [Fig.\,\ref{figure2}(b)].
In contrast, removing the rightmost $B$ sublattice affects the P and AP configurations differently: 
For the P configuration, the right FM couples to the remaining $A$ sublattice, so that edge-state-assisted transmission remains possible, as shown in Fig.\,\ref{figure2}(f). 
For the AP configuration, however, the right FM couples selectively to the $B$ sublattice, which is absent at the right interface, leading to a suppression of the edge-state contribution to the  transmission, while  leaving a dominant bulk contribution [Fig.\,\ref{figure2}(f)]. 
Therefore, by controlling the sublattice termination, the $G_{\rm AP}$ is strongly reduced, whereas $G_{\rm P}$ remains finite owing to the coupling between the edge states.
The restoration of the conventional P--AP relation, $G_{\rm AP}<G_{\rm P}$, together with the anomalously enhanced conductance in the AP configuration shown in Fig.\,\ref{figure2}, enables a complementary switching functionality between conventional and inverse magnetoresistance, which are of potential applications in magnetoresistive random-access memory, magnetic sensors, and programmable logic devices \cite{Ney2003Programmable,Wolf2001Spintronics,Moodera2003Quantum}.

The distinct transport response between the P and AP configurations, controlled by the sublattice termination, provides a characteristic transport signature of the   anti-helical edge states in unconventional $p$-wave magnets.
While recent experiments on $p$-wave magnets have primarily focused on their bulk states \cite{Song2025Electrical,Yamada2025Metallic,Zhang2026Odd,Wang2026Tilted,Cheng2026Evidence,Cheng2026Evidence}, whose interpretation remains under discussion \cite{Zhang2026Suppression},
detecting the edge states of the sample may provide complementary information for identifying the $p$-wave magnetic state.
Moreover, controlling the relative conductance between the P and AP configurations, $G_{\rm AP}/G_{\rm P}$, is crucial in spintronics and can be achieved, for example, in the Datta-Das spin transistor \cite{Datta1990Electronic} through gate-controlled spin precession induced by spin-orbit coupling.
In the $p$-wave magnetic junction, by contrast, the modulation of $G_{\rm AP}/G_{\rm P}$ is achieved by manipulating the terminating sublattice, relying on the spin-sublattice-bound edge states of the $p$-wave magnet.
This mechanism therefore provides an alternative route to control the P-AP conductance contrast at  atomic scale.

\begin{figure*}
    \centering
    \includegraphics[width=1\linewidth]{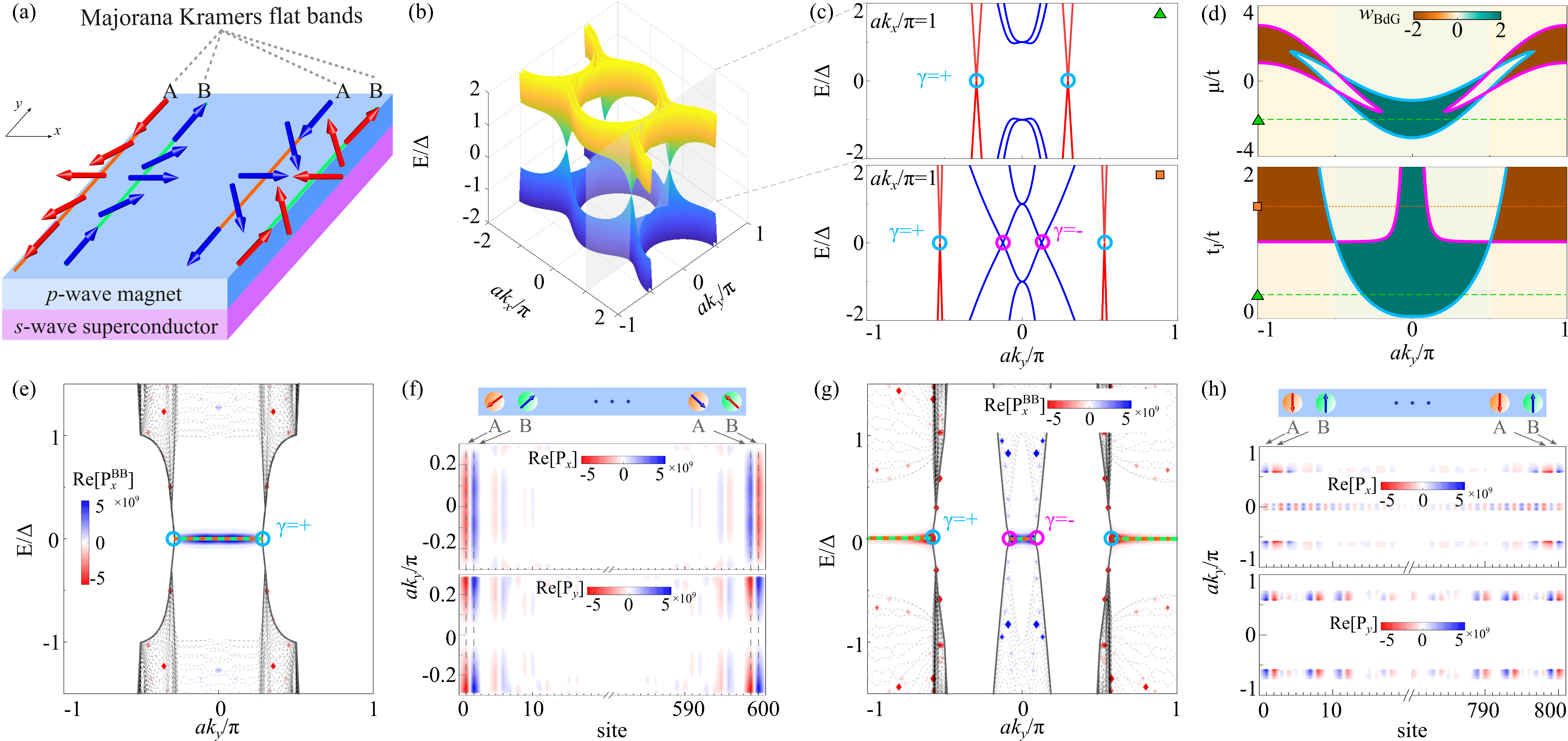}
    \caption{
   (a) Sketch of  a $p$-wave magnet proximitized to a conventional $s$-wave spin-singlet superconductor, where Majorana Kramers flat bands appear localized on sublattice $A$ ($B$) and depicted by orange (green) color. 
   The blue and red arrows indicate the Cooper pair spin polarization.  
   (b) Bulk nodal energy bands of the $p$-wave magnet with $s$-wave superconductivity [Eq.\,(\ref{ESgamma})]. 
   (c) Slices of (b) at $ak_x/\pi=1$ for $t_J/t=0.25$ (upper panel) and $t_J/t=1.5$ (lower panel), where the blue and red lines indicate the bands in the $\gamma=+$ and $-$ sectors, respectively, with magenta and light blue circles indicating the nodal points in the corresponding sectors. 
   (d) Winding number [Eq.\,(\ref{windingStotal})] as a function of $\mu$, $t_J$ and $k_{y}$.
   The magenta and cyan lines mark the positions of the nodal points, corresponding to the critical boundaries where the winding number changes, while the green and orange horizontal dashed lines indicate the values of $\mu$ and $t_J$ chosen for (c).
   (e) Energy spectrum as a function of $k_{y}$ of the superconducting $p$-wave magnet nanoribbon  having finite length ($L_x=300a$) along $x$ at $t_J/t=0.25$. 
   Here, the bulk bands are indicated by light-gray dashed lines, while the edge states (appearing at zero energy) localized on sublattice $A$ ($B$) are depicted by solid orange (green dashed) lines; the bulk nodal points are marked by cyan circles.  
   The shaded blue region at zero energy corresponds to the $x$ component of Cooper-pair spin polarization $\mathrm{Re}[P^{\rm BB}_x]$ versus $E$ and $k_{y}$ on sublattice $B$ at the left edge.
   (f) Spatial distribution of the $k_y$-resolved in-plane Cooper-pair spin polarization $\mathrm{Re}[P_x]$ and $\mathrm{Re}[P_y]$ along the $x$ direction with $\mathrm{Re}[P_{x(y)}] = \mathrm{Re}[P^{\rm AA}_{x(y)}] + \mathrm{Re}[P^{\rm BB}_{x(y)}]$. 
   (g,h) Same as (e,f) but for $t_J/t=1.5$.
   Parameters are the same as in Fig.\,\ref{figure1} unless otherwise specified, with $\Delta/t=0.1$.   
    }
    \label{figure3}
\end{figure*}

\section{Two-dimensional Zak phase in the superconducting state}\label{Sec3}

The formation of anti-helical edge states in the intrinsic  in the two-dimensional topological Zak state of a $p$-wave magnet is expected to have broad consequences, specially when combining them with other phases of matter. 
A prominent example is the proximitization of a $p$-wave magnet with a conventional spin-singlet superconductor [Fig.\,\ref{figure3}(a)], which, by means of the superconducting proximity effect, is expected to give rise to a superconducting phase with properties of $p$-wave magnetism.
This hybrid system can be modeled by a Bogoliubov-de Gennes (BdG) Hamiltonian, which in Nambu space 
$\{\Psi_{\bm{k}},\Psi_{-\bm{k}}^{\dagger}\}^{\text{T}}$ is given by 
\begin{equation}
H_{\text{S}}\left(\bm{k}\right)
=
\left(
\begin{array}{cc}
H\left(\bm{k}\right)-\mu\sigma_{0}\tau_{0}
&
-i\Delta\sigma_{y}\tau_{0}
\\
i\Delta\sigma_{y}\tau_{0}
&
\mu\sigma_{0}\tau_{0}-H^{\ast}\left(-\bm{k}\right)
\end{array}
\right),
\label{HbdG}
\end{equation}
where $H(\bm{k})$ and $\Psi_{\bm{k}}$ is given by Eq.\,(\ref{H1k}), and $\Delta$ denotes the proximity-induced conventional $s$-wave spin-singlet pair potential, which acts identically on the two sublattices. 
The first observation we note is that the discrete $p$-wave-magnet preserving symmetry remains in the superconducting phase,
\begin{equation}
\left[
\mathrm{\Sigma}_{\text{S}},
H_{\text{S}}\left(\bm{k}\right)
\right]
=0,
\label{pSsym}
\end{equation}
where $\mathrm{\Sigma}_{\text{S}}=\xi_z\mathrm{\Sigma}$ is the extension of $\mathrm{\Sigma}$ to particle-hole space.
Consequently, as in the normal state, Eq.\,(\ref{HbdG}) can be block diagonalized in the eigenspace of $\mathrm{\Sigma}_{\text{S}}$ as 
\begin{equation}
H_{\text{S}}(\bm{k})
\rightarrow
H_{\text{S}}^{\prime}(\bm{k})
=
\left(
\begin{array}{cc}
H_{\text{S}}^{+}(\bm{k}) & 0
\\
0 & H_{\text{S}}^{-}(\bm{k})
\end{array}
\right),
\end{equation}
where
\begin{equation}
H_{\text{S}}^{\gamma}(\bm{k})
=
\left(
\begin{array}{cc}
H_{\gamma}(\bm{k})-\mu
&
\hat{\Delta}
\\
\hat{\Delta}
&
\mu-H_{-\gamma}^{\ast}(-\bm{k})
\end{array}
\right),
\label{hSgamma}
\end{equation}
is written in the basis
$\{\Psi_{\bm{k}}^{\gamma},\Psi_{-\bm{k}}^{-\gamma,\dagger}\}^{\text{T}}$
with $\gamma=\pm$, while $H_{\gamma}(\bm{k})$ and $\Psi_{\bm{k}}^{\gamma}$ are given by Eq.\,(\ref{hgamma})
 and $\hat{\Delta}=-i\Delta\tau_{2}^{\prime}$. Note that the effective pairing occurs between opposite $\gamma$ sectors in the electrons and holes blocks. It is worth highlighting that  the two $\gamma_{\text{S}}$ sectors are related as
\begin{equation}
H_{\text{S}}^{+}\left(k_x,k_y\right)
=
H_{\text{S}}^{-}\left(k_x+\pi,k_y\right).
\end{equation}
which follows from Eq.\,(\ref{dkgamma}) and hence inherited from the normal-state $p$-wave magnet. 
At this point, an immediate question is about the effect of the intrinsic Zak topology of  $p$-wave magnetism on the superconducting pairing  and how this is reflected in the BdG spectrum and topology.

\subsection{Effective superconductivity}

We first inspect the effective pairing channel in the $p$-wave magnet with conventional spin singlet $s$-wave superconductivity. 
Inherited from the normal-state Hamiltonian [Eq.\,(\ref{hgamma})], both the electron and hole blocks in Eq.\,(\ref{hSgamma}) contain two bands:
The electron bands are given by the eigenvalue of the $H_{\gamma}(\bm{k})-\mu$ in Eq.\,(\ref{hSgamma}), 
$E_{\gamma}^{\pm}(\bm{k}) - \mu$ [see Eq.\,(\ref{Egamma})] with creation operator $\Phi^{\gamma}_{\pm, \bm{k}}$.
Analogously, the hole bands are the eigenvalues of $\mu-H_{-\gamma}^{\ast}(-\bm{k})$ in Eq.\,(\ref{hSgamma}), which are $-E_{-\gamma}^{\pm}(\bm{k}) + \mu$ with creation operator $\Phi^{-\gamma,\dagger}_{\pm, -\bm{k}}$.
After transforming the superconducting pairing $\hat{\Delta}$ in Eq.\,(\ref{hSgamma}) into band basis of $\{ 
\Phi^{\gamma}_{+, \bm{k}}, \Phi^{\gamma}_{-, \bm{k}},\Phi^{-\gamma,\dagger}_{+, -\bm{k}},\Phi^{-\gamma,\dagger}_{-, -\bm{k}}\}^{T}$,  the pairing between electron in $\gamma$ sector and hole in $-\gamma$ sector
can be written as 
\begin{equation}
\hat{\Delta}^{\gamma}(\bm{k})
=
\left(
\begin{array}{cc}
\Delta_{\text{intra}}^{\gamma}(\bm{k})
&
\Delta_{\text{inter}}^{\gamma}(\bm{k})
\\
-\Delta_{\text{inter}}^{\gamma}(\bm{k})
&
\Delta_{\text{intra}}^{\gamma}(\bm{k})
\end{array}
\right),
\end{equation}
where
\begin{eqnarray}
\Delta_{\text{inter}}^{\gamma}(\bm{k})
&=&
i\Delta
\frac{d_{y}^{\gamma}(\bm{k})}
{\left|\bm{d}^{\gamma}(\bm{k})\right|},
\label{Dinter}
\end{eqnarray}
describes the interband pairing between electron and hole bands with opposite band indices, i.e, $\Phi^{\gamma}_{\pm, \bm{k}}$ and $\Phi^{-\gamma,\dagger}_{\mp, -\bm{k}}$, whereas
\begin{eqnarray}
\Delta_{\text{intra}}^{\gamma}(\bm{k})
&=&
i\Delta
\frac{d_{z}^{\gamma}(\bm{k})}
{\left|\bm{d}^{\gamma}(\bm{k})\right|}
\label{Dintra}
\end{eqnarray}
describes the intraband pairing between electron and hole bands with the same band index, i.e, $\Phi^{\gamma}_{\pm, \bm{k}}$ and $\Phi^{-\gamma,\dagger}_{\pm, -\bm{k}}$; here, $d_{y,z}^{\gamma}$ and ${\bm d}^{\gamma}$ is given in Eq.\,(\ref{hgamma}). 
Using  Eq.\,(\ref{spinexptgamma}), we can further show that $\Delta_{\text{intra}}^{\gamma}(\bm{k})=i\Delta \left\langle S_{z}^{\gamma,+}(\bm{k}) \right\rangle$,  where $\left\langle S_{z}^{\gamma,+}(\bm{k}) \right\rangle$ is the  out-of-plane spin expectation value of the normal $p$-wave magnet [Eq.\,(\ref{spinexptgamma})].
Hence, the effective intraband pairing is directly related to the  $p$-wave magnetism.
Specifically, since $\left\langle S_{z}^{\gamma,+}(\bm{k}) \right\rangle\propto \gamma \cos(ak_{x}/2)$, the intraband pairing is also momentum dependent and near the semi-Dirac points becomes linear in momentum as $\left\langle S_{z}^{\gamma,+}(\bm{k}) \right\rangle\propto q_{x}$ [Eq.\,(\ref{spinexpsemiDirac})], with $q_{x}$ being the momentum along $x$ measured from the semi-Dirac point. 
Also, since $\left\langle S_{z}^{\gamma,+}(\bm{k}) \right\rangle = - \left\langle S_{z}^{-\gamma,+}(-\bm{k}) \right\rangle $, the intraband pair potential exhibits an odd-momentum dependence, namely: $\Delta_{\rm{intra}}^{\gamma}(\bm{k}) = - \Delta_{\rm{intra}}^{-\gamma}(-\bm{k})$, inhering the $p$-wave magnetic symmetry.
Thus, the characteristic spin polarization of the $p$-wave magnet directly generates an effective intraband $p$-wave pairing channel from the proximity-induced conventional spin-singlet $s$-wave pairing. 
This mechanism closely resembles the realization of the Kitaev chain in spin-orbit coupled wires with Zeeman splitting \cite{sato2017topological,Aguadoreview17,tanaka2024theory}, where the interplay between Rashba spin-orbit coupling and Zeeman field transforms the conventional $s$-wave pairing into a system with  $p$-wave superconductivity that effectively behaves as  the Kitaev chain \cite{Kitaev2001Unpaired}.

In the present $p$-wave magnet, a similar intraband pairing [Eq.\,(\ref{Dintra})] occurs due to the characteristic out-of-plane $p$-wave spin splitting, without requiring Rashba spin-orbit coupling and Zeeman splitting.
 Another property due to $p$-wave magnetism in the superconducting state, is that the intraband pairing [Eq.\,(\ref{Dintra})] inherits the characteristic discrete $p$-wave-magnet preserving symmetry encoded in Eq.\,(\ref{pSsym}), which manifests as
\begin{equation}
\Delta_{\text{intra}}^{\gamma}(k_x,k_y)
=
\Delta_{\text{intra}}^{-\gamma}(k_x+\pi,k_y).
\end{equation}
Therefore, when proximitizing a $p$-wave magnet with a conventional spin-singlet $s$-wave superconductor, the discrete $p$-wave-magnet-preserving symmetry enables an effective spin-triplet-like intraband pairing channel  directly associated with its $p$-wave spin splitting. 
The resulting superconducting pairing resembles that of the Kitaev chain and offers an alternative route toward topological superconductivity without relying on Rashba spin-orbit coupling or external magnetism.

\subsection{Nodal superconductor}

The momentum dependence of the effective pair potential [Eq.\,(\ref{Dintra})] suggests that the resulting superconducting state in the $p$-wave magnet is nodal and might be prone to realize topological superconductivity. 
To inspect this possibility,  we first examine the resulting BdG spectrum of Eq.\,(\ref{hSgamma}), which reads
\begin{equation}
E_{\pm,\pm}^{\gamma}\left(\bm{k}\right)
=
\pm
\sqrt{
d_{0}^{2}
+
\left(d^{\gamma}\right)^{2}
+
\Delta^{2}
\pm
\Omega
},
\label{ESgamma}
\end{equation}
with
$\Omega
=
2\sqrt{
d_{0}^{2}\left(d^{\gamma}\right)^{2}
+
\left(d_y^{\gamma}\Delta\right)^{2}
}$.
We now visualize the bulk bands $E_{\pm,\pm}^{\gamma_{\text{S}}}\left(\bm{k}\right)$ in Fig.\,\ref{figure3}(b) as a function of momenta.
The bandstructure is gapless, with band-touching points located at $\left(\pm\pi,\pm k_{n}^{\gamma}\right)$, where $k_{n}^{\gamma}$ denotes the $n$th real positive solution satisfying
\begin{equation}
E_{+,-}^{\gamma}
\left(
\pm\pi,
k_{n}^{\gamma}
\right)
=
E_{-,+}^{\gamma}
\left(
\pm\pi,
k_{n}^{\gamma}
\right).
\label{Enodel}
\end{equation}
The number and values of $k_{n}^{\gamma}$ depend on $t_J$ and $\mu$.
For the parameters shown in Fig.\,\ref{figure3}(b), at $ak_x/\pi=1$, $k_{1}^{-}$ is real, whereas the solutions $k_{n}^{+}$ are imaginary. Thus,  a pair of nodal points occurs in the $\gamma=-$ sector, while the $\gamma=+$ sector remains nodeless, as indicated by the light blue circles in the upper panel of Fig.\,\ref{figure3}(c).
For larger $t_J$, real solutions appear in both $\gamma$ sectors, resulting in four nodal points in the BdG spectrum, as indicated by the light blue and magenta circles in the lower panel of Fig.\,\ref{figure3}(c) for $\gamma=+$ and $\gamma=-$ sectors, respectively.

Notably the nodal points are created in pairs, and annihilation occurs when two nodes belonging to the same $\gamma$ sector merge.
This behavior is reminiscent of the pair creation and annihilation of Weyl nodes in three-dimensional Weyl semimetals and superconductors \cite{Armitage2018Weyl,PhysRevLett.113.046401,PhysRevB.92.035153}.
We attribute the emergence of these Weyl-like nodal points to superconducting pairing, which couples the electron and hole sectors originating from opposite $\gamma$ sectors near the semi-Dirac touching points of the normal $p$-wave magnetic state [Eq.\,(\ref{hSgamma})].
As a consequence, each semi-Dirac point is split into a pair of Weyl-like nodal points in the BdG bandstructure, signalling that the emergent superconducting state is indeed nodal.

\subsection{Symmetries, classification and superconducting Zak phase}

Given that the emergent superconducting state in proximitized $p$-wave magnets is nodal, which already indicates potential nontrivial topological   features \cite{PhysRevLett.113.046401,PhysRevB.92.035153}, we now ask whether it belongs to a particular class within the tenfold-way classification \cite{Chiu2016Classification}. 
First, the BdG Hamiltonian [Eq.\,(\ref{HbdG})] possesses the intrinsic particle-hole symmetry,
\begin{equation}
\mathcal{P}
H_{\rm S}(\bm{k})
\mathcal{P}^{-1}
=
-H_{\rm S}(-\bm{k}),
\label{PHS}
\end{equation}
where
$\mathcal{P}=\xi_{x}\sigma_{0}\tau_{0}\mathcal{K}$, $\mathcal{P}^{2}=+1$, while
$\xi_{j}$ denotes the $j$-th Pauli matrix in particle-hole space and $\mathcal{K}$ is the complex-conjugation operator.
Second, the coplanar non-collinear magnetic structure of the $p$-wave magnet [Fig.\,\ref{figure1}(a)] breaks the time-reversal symmetry,
\begin{equation}
\mathcal{T}
H_{\rm S}(\bm{k})
\mathcal{T}^{-1}
\neq
H_{\rm S}(-\bm{k}),
\label{TRS}
\end{equation}
where $\mathcal{T}=i\xi_{0}\sigma_{y}\tau_{0}\mathcal{K}$
and $\mathcal{T}^{2}=-1$.
Therefore, within the tenfold-way classification, Eq.\,(\ref{HbdG}) belongs to symmetry  class D potentially supporting an integer $\mathbb{Z}$ topological invariant \cite{Chiu2016Classification}.

Third, although particle-hole symmetry is preserved by the full BdG Hamiltonian [Eq.\,(\ref{PHS})], it is broken within an individual $\gamma$ sector of the $\mathrm{\Sigma}_{\text{S}}$-resolved BdG Hamiltonian in Eq.\,(\ref{hSgamma}). Hence,
\begin{equation}
\mathcal{P}^{\prime}
H_{\text{S}}^{\gamma}\left(\bm{k}\right)
\left(\mathcal{P}^{\prime}\right)^{-1}
\neq
-H_{\text{S}}^{\gamma}\left(-\bm{k}\right),
\label{PHSgamma}
\end{equation}
where
$\mathcal{P}^{\prime}
=
\xi_{x}^{\prime}\tau_{0}^{\prime}\mathcal{K}$,
with $\xi_{j}^{\prime}$ denoting the $j$-th Pauli matrix in the particle-hole space of Eq.\,(\ref{hSgamma}).
Likewise, time-reversal symmetry is broken within an individual $\gamma$ sector,
\begin{equation}
\mathcal{T}^{\prime}
H_{\rm S}^{\gamma}(\bm{k})
\left(\mathcal{T}^{\prime}\right)^{-1}
\neq
H_{\rm S}^{\gamma}(-\bm{k}),
\label{TRSgamma}
\end{equation}
where
$\mathcal{T}^{\prime}
=
\xi_{z}^{\prime}\tau_{x}^{\prime}\mathcal{K}$.
Fourth, although neither particle-hole nor time-reversal symmetry are preserved within individual $\gamma$ sectors, both operations relate the two opposite $\gamma$ sectors as,
\begin{equation}
\begin{split}
\mathcal{P}^{\prime}
H_{\text{S}}^{\gamma}(\bm{k})
\left(\mathcal{P}^{\prime}\right)^{-1}
&=
-H_{\text{S}}^{-\gamma}(-\bm{k}),\\
\mathcal{T}^{\prime}
H_{\text{S}}^{\gamma}(\bm{k})
\left(\mathcal{T}^{\prime}\right)^{-1}
&=
H_{\text{S}}^{-\gamma}(-\bm{k}).
\end{split}
\end{equation}
Consequently, their combined operation leaves each $\gamma$ sector invariant and results in a chiral symmetry,
\begin{equation}
\mathcal{C}^{\prime}
H_{\rm S}^{\gamma}(\bm{k})
\left(\mathcal{C}^{\prime}\right)^{-1}
=
-H_{\rm S}^{\gamma}(\bm{k}),
\label{Chiralgamma}
\end{equation}
where
$\mathcal{C}^{\prime}
=
i\mathcal{P}^{\prime}\mathcal{T}^{\prime}
=
\xi_{y}^{\prime}\tau_{x}^{\prime}$.
Therefore, each $\mathrm{\Sigma}_{\text{S}}$-resolved Hamiltonian
$H_{\text{S}}^{\gamma}$ [Eq.\,(\ref{hSgamma})] belongs to symmetry class AIII \cite{Chiu2016Classification}.

At first sight, the symmetry classification of the full BdG Hamiltonian [Eq.\,(\ref{HbdG})] and that of the $\mathrm{\Sigma}_{\text{S}}$-resolved sectors [Eq.\,(\ref{hSgamma})] appears to lead to different two-dimensional topological characterizations.
For the full two-dimensional BdG Hamiltonian, class D admits an integer $\mathbb{Z}$ topological invariant, whereas each $\gamma_{\text{S}}$-resolved sector belongs to class AIII, for which the stable strong topological classification in two dimensions is trivial \cite{Chiu2016Classification}.
However, this classification applies to fully gapped two-dimensional systems, whereas the superconducting phase here is nodal [Fig.\,\ref{figure3}(b,c)].
Therefore, the global topological invariants defined for fully gapped two-dimensional phases do not directly characterize the present nodal superconducting state.
Instead, the band topology can be characterized by treating one of the two-dimensional momenta, $k_x$ or $k_y$, as a parameter, such that the remaining momentum defines an effective one-dimensional Hamiltonian.
Thus, we first take $k_y$ as a parameter and regard
$H_{\text{S}}^{\gamma}(k_x,k_y)$
as a one-dimensional class-AIII Hamiltonian along the $x$ direction.
For each fixed $k_y$ away from the nodal points, the spectrum is gapped along $k_x$, and class AIII admits a $\mathbb{Z}$ classification \cite{Chiu2016Classification}, characterized by the BdG winding number
\begin{equation}
w_{\text{S}}^{\gamma}\left(k_y\right)
=
\frac{i}{4\pi}
\int dk_x\,
\mathrm{Tr}
\left[
\mathcal{C}^{\prime}
\left(
H_{\text{S}}^{\gamma}
\right)^{-1}
\partial_{k_x}
H_{\text{S}}^{\gamma}
\right].
\end{equation}
and 
$w_{\text{S}}^{+}\left(k_y\right)
=
w_{\text{S}}^{-}\left(k_y\right)$.
Thus, the total winding number of the BdG Hamiltonian [Eq.\,(\ref{HbdG})] is
\begin{equation} 
w_{\text{BdG}}\left(k_y\right)
=
w_{\text{S}}^{+}\left(k_y\right)
+
w_{\text{S}}^{-}\left(k_y\right)
=
2w_{\text{S}}^{+}\left(k_y\right).
\label{windingStotal}
\end{equation}
To visualize this winding number, in Fig.\,\ref{figure3}(d) we present it  as a function of $k_y$ and $\mu$ in the upper panel, while as a function of  $k_y$ and $t_J$ in the lower panel. The first observation is that the winding number strongly depends on $\mu$, $t_{J}$ and $k_{y}$, with a particular effect of $t_{J}$ that indicates that  its value is required to be nonzero.
The different regions are characterized by distinct integer winding numbers, with $w_{\text{S}}^{+}(k_y)=\pm1$,  while their boundaries indicated by the light blue and magenta curves coincide with the nodal points trajectory at $ak_x/\pi=1$ along the $k_y$ direction given by Eq.\,(\ref{Enodel}). 
At these boundaries, the gap of the corresponding one-dimensional $k_y$-resolved Hamiltonian closes [see the light blue and magenta circles in Fig.\,\ref{figure3}(c)]; upon crossing a nodal point, the one-dimensional gap reopens and the winding number changes, demonstrating that the nodal points serve as critical points for the $k_y$-resolved topological phase transition characterized by distinct one-dimensional class-AIII winding numbers.
A complementary analysis can be performed by taking $k_x$ as the parameter in an effective one-dimensional Hamiltonian along the $y$ direction: in this case, we have verified  that the corresponding winding number vanishes, indicating that the one-dimensional AIII topology is trivial along the $y$ direction. Therefore, similar to the normal $p$-wave magnetic state, the emerging superconducting state exhibits strongly anisotropic band topology.

To identify this anisotropic topology, we exploit the relation between the winding number and the Zak phase.
Following the same procedure as in the normal state [Eqs.\,(\ref{windingnumber})--(\ref{Zakphase})], we find that the $k_y$-resolved Zak phase along the $x$ direction for each $\gamma_{\text{S}}$ sector is
\begin{equation}
Z_{\text{S},x}^{\gamma}(k_y)
=
\pi
w_{\text{S}}^{\gamma}(k_y),
\end{equation}
for each $k_y$ at which the corresponding one-dimensional spectrum is gapped; in contrast, the Zak phase along the $y$ direction is trivial, $Z_{\text{S},y}^{\gamma}(k_x)=0$.
Thus the momentum-resolved Zak phase of the nodal superconducting state can be represented as
\begin{equation}
\left[
Z_{\text{S},x}(k_y),
0
\right]\,,
\label{ZakSCphase}
\end{equation}
where 
$Z_{\text{S},x}(k_y)
=
Z_{\text{S},x}^{+}(k_y)
+
Z_{\text{S},x}^{-}(k_y)$,
and
$Z_{\text{S},y}(k_x)=
0$.
Therefore, inherited from the normal $p$-wave magnet, the superconducting phase retains a strongly anisotropic two-dimensional Zak phase, which is nontrivial along the $x$ direction and trivial along the $y$ direction.
In this sense, without invoking Rashba spin-orbit coupling and Zeeman fields, the   $p$-wave magnet provides a platform for realizing two-dimensional topological superconductivity characterized by an anisotropic Zak phase [Eq.\,(\ref{ZakSCphase})], thereby opening an alternative  arena for realizing Majorana modes and their applications.

\subsection{Majorana Kramers flat bands}
The nontrivial  two-dimensional  topological Zak phase in  $p$-wave magnets with conventional superconductivity we found in the previous subsection naturally suggests the emergence of Majorana edge states. 
To unveil their existence, we now Fourier transform Eq.\,(\ref{HbdG}) along the $x$ direction while retaining $k_y$ as a good quantum number and obtain the corresponding tight-binding Hamiltonian for a nanoribbon with length $L_{x}=N_{x}a$ confined along the $x$ direction; here, $N_{x}$ corresponds to the number of sites and $a$ is the lattice spacing along $x$. 
With this, the resulting BdG spectra are presented in Fig.\,\ref{figure3}(e,g) as a function of $k_{y}$ for two distinct values of  $t_{J}$ and $L_{x}=300a$. 
At weak $t_{J}$, we immediately note that the energy spectrum develops bands that remain completely flat at zero energy as $k_{y}$ varies and connect the projected bulk nodal points, see orange and green dashed lines as well as cyan and magenta circles  at zero energy in Figs.\,\ref{figure3}(e). 
These flat bands persist at larger $t_J$ but in this case they appear at   momentum regions around $k_y=0$ and $ak_y=\pm\pi$ connecting the bulk nodal points, see the cyan and magenta circles in Fig.\,\ref{figure3}(g). 
As already noted, the existence of these zero-energy flat bands depends on $k_y$, which is consistent with the momentum regions where  the corresponding $k_y$-resolved winding number is nonzero, see Fig.\,\ref{figure3}(d). 
From the spatial distribution of the corresponding eigenfunctions, we have confirmed that these flat-band states are predominantly localized at the boundaries and their wavefunctions exhibit the   self-conjugation property $\psi=\psi^{\dagger}$; this self-conjugation implies that the zero-energy flat bands   correspond to Majorana states \cite{Aguadoreview17,tanaka2024theory} and we hence we call them \textit{Majorana flat bands}.

More precisely, we verified that two Majorana flat bands emerge at each edge localized on different sublattices, as predicted by the absolute value of the corresponding winding number [Fig.\,\ref{figure3}(d)]. 
The localization lengths of these edge states for the weak and strong values of $t_{J}$ analyzed here ($t_{J}/t=0.25, 1.5$) correspond to  $\xi_{\rm M}\sim 10a$ and $\sim 50a$, both of which are much smaller than the sample's width $L_x=300a$. 
As a result, the coupling between Majorana   states localized at opposite edges is   negligible, and the Majorana flat bands remain pinned at zero energy, which is exactly what we observe in Figs.\,\ref{figure3}(e,g).
For a narrower nanoribbon with a width comparable to the localization length or smaller,  we have verified that the Majorana flat bands acquire a $k_y$-dependent oscillatory energy splitting due to the finite coupling between states localized at opposite edges, demonstrating the spatial nonlocality   of   Majorana flat bands \cite{PhysRevB.86.180503,PhysRevB.86.220506,PhysRevLett.101.120403,PhysRevB.91.024514,PhysRevB.96.205425,PhysRevB.104.L020501,PhysRevB.108.205405}. 
As expected and already anticipated, the emergence  of  Majorana physics is completely absent when the nanoribbon is finite along $y$ and periodic along $x$; this is because in this case, there is a trivial $k_x$-resolved winding number along the $y$ direction.
Therefore, $p$-wave magnets with conventional superconductivity host Majorana flat bands protected by the anisotropic two-dimensional Zak phase [Eq.\,(\ref{ZakSCphase})]. 
While Majorana flat bands are typically expected in nodal unconventional superconductors \cite{PhysRevB.88.060504}, noncentrosymmetric superconductors with strong SOC \cite{PhysRevB.95.134507,PhysRevB.94.054519}, or other superconducting hybrid structures \cite{PhysRevB.83.224511,PhysRevResearch.4.L022051}, the anisotropic Zak phase found here shows that the $p$-wave magnetism represents an alternative route to realizing Majorana flat bands   without the need of SOC and external magnetism, or unconventional superconductivity.

\begin{figure}
    \centering
    \includegraphics[width=0.99\linewidth]{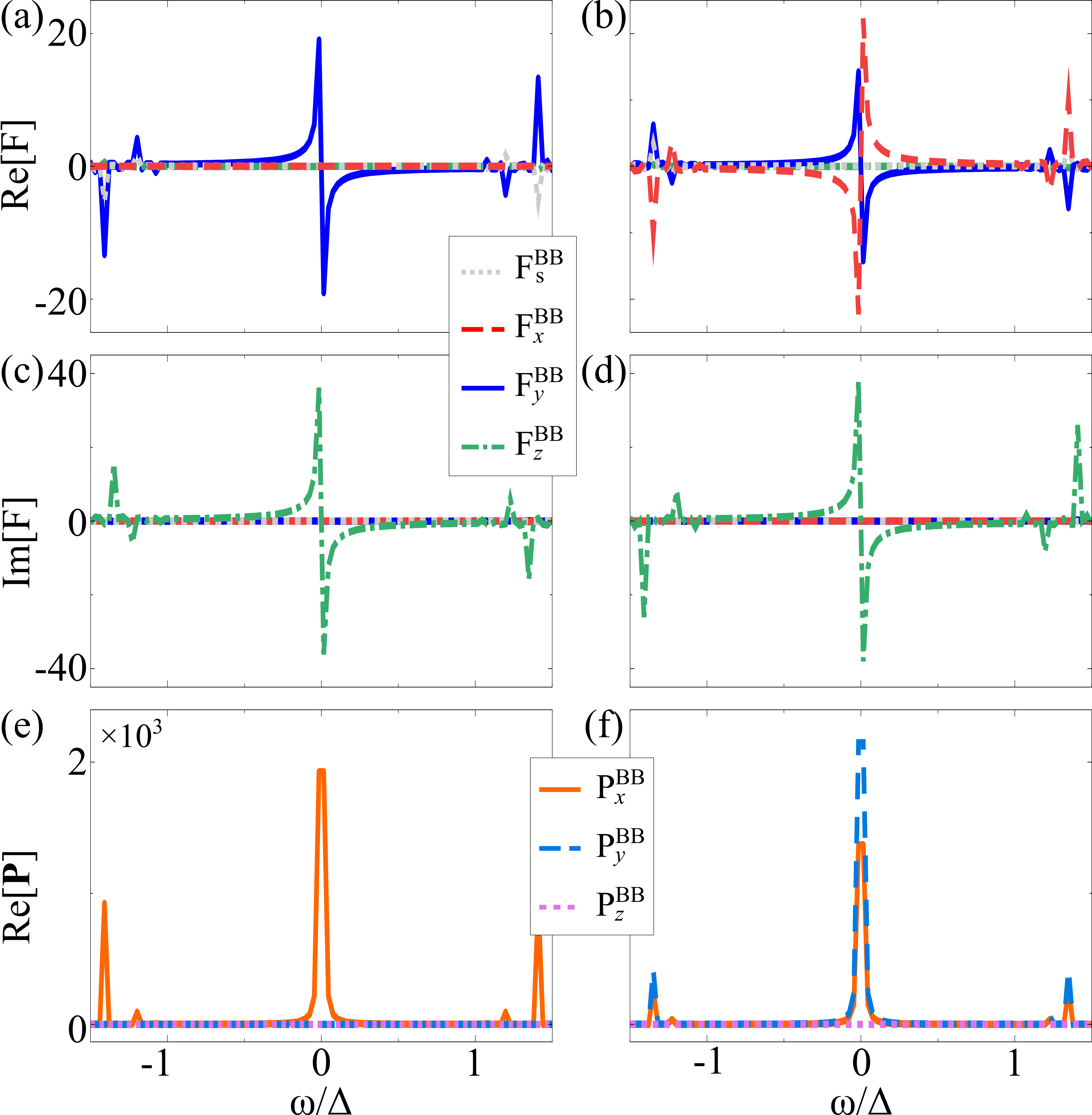}
\caption{
(a) Real part of the pair amplitudes as a function of frequency $\omega$, including the spin-singlet  $F^{\rm BB}_{s}$ and spin-triplet components $(F^{\rm BB}_x,F^{\rm BB}_z,F^{\rm BB}_z)$, evaluated at the leftmost $B$-sublattice site corresponding to Fig.\,\ref{figure3}(f) for $k_y=0$.
(b) Same as (a), but for $k_y=0.2\pi/a$.
(c) and (d) Imaginary parts of the pair amplitudes corresponding to (a) and (b), respectively.
(e) Components of the Cooper-pair spin polarization as a function of frequency $\omega$ for $k_y=0$.
(f) Same as (e), but for $k_y=0.2\pi/a$.
Parameters are the same as in Fig.\,\ref{figure3}(f).
}
    \label{figure4}
\end{figure}
  
To deepen our understanding of the spatial localization, superconducting nature, and spin structure of the found Majorana flat bands, we now  analyze  the spin polarization of the emergent superconducting correlations (also referred to  as Cooper pair amplitudes)   
\cite{Sigrist1991Phenomenological,Sigrist2005Introduction}.  In analogy with nonunitary triplet superconductivity \cite{Sigrist1991Phenomenological,Sigrist2005Introduction}, the spin structure of the triplet pair correlations can be characterized by the Cooper pair spin polarization function  
\begin{equation}
\bm{P}(z, k_y)=i\bm{F}_{t}(z, k_y)\times \bm{F}_{t}^{\ast }(z, k_y), 
\label{CooperPairSpin}
\end{equation}%
where $\bm{F}_{t}(z, k_y)=( F_{x},F_{y},F_{z})$ is the vector of  spin triplet pair amplitudes, $z = \omega + i \eta$
represents complex frequencies with $\eta$ a positive infinitesimal number. 
Associated with the Fourier transform Eq.\,(\ref{HbdG}) along the $x$ direction, $\bm{F}_{t}(z, k_y)$ is a matrix defined in the space of sublattices and position along $x$ and has the following spin components: $F_{x}(z, k_y) =\left( -F_{\uparrow \uparrow }+F_{\downarrow \downarrow }\right) /2$, $F_{y}(z, k_y) =-i\left( F_{\uparrow \uparrow }+F_{\downarrow \downarrow }\right) /2$, $F_{z}(z, k_y) =\left( F_{\uparrow \downarrow }+F_{\downarrow \uparrow }\right) /2$, where $F_{\sigma \sigma'}(z, k_y)$ correspond to the anomalous Green's functions  describing the Cooper pair amplitude between electrons with spins $\sigma$ and $\sigma'$; the singlet components is given by $F_{s}(z, k_y) =\left( F_{\uparrow \downarrow }-F_{\downarrow \uparrow }\right) /2$.
Thus, the components of the Cooper pair spin polarization    [Eq.\,(\ref{CooperPairSpin})]  are $P_{x}(z, k_y) =i\left( F_{y}F_{z}^{\ast }-F_{z}F_{y}^{\ast }\right)$,
$P_{y}(z, k_y) =i\left( F_{z}F_{x}^{\ast }-F_{x}F_{z}^{\ast }\right)$,
$P_{z}(z, k_y) =i\left( F_{x}F_{y}^{\ast }-F_{y}F_{x}^{\ast }\right)$.
In practice, the pair amplitudes are calculated from   anomalous Green's functions $F_{\sigma \sigma'}(z, k_y)$ and   directly obtained from the off-diagonal terms of the system's Nambu Green's function $\mathcal{G}_{mn^{\prime }}(z,k_{y})$ following the equation of motion  
$\sum _{m}\left[z\delta _{nm}-H_{nm}(k_{y})\right]\mathcal{G}_{mn^{\prime }}(z,k_{y})=\delta _{nn^{\prime }}$, with    ($n, n'$) denoting the site index along $x$ and $H_{nm}(k_{y})$ is a matrix element of $H_{\rm S}(x,k_{y})$, the Fourier transform Eq.\,(\ref{HbdG}) along the $x$ direction. 
With this information, using the anomalous Green's function of the superconducting $p$-wave magnetic nanoribbon, we obtain $[F^{\alpha \beta}_{\sigma \sigma^{\prime }}(z, k_y)]_{mn^{\prime }}$, with $\alpha$ and $\beta$ denoting sublattice $\{A, B \}$, and determine the Cooper-pair spin polarization of the Majorana flat bands, $[\bm{P}^{\alpha \beta}(z, k_y)]_{mn^{\prime }}$ via Eq.\,(\ref{CooperPairSpin}).

The first feature to highlight   the Cooper pair polarization is   presented in Fig.\,\ref{figure3}(e), which depicts the  real $x$ component of Cooper pair spin polarization, $\mathrm{Re}[P^{BB}_x]$, on sublattice B ($\alpha=\beta = B$) at the left edge ($n=n^\prime = 1$) as a function of $k_y$ and energy $E$; it exhibits a strong positive value at zero energy where Majorana flat bands appear. 
Interestingly, the strong Cooper-pair spin polarization originates from the divergent odd-frequency behavior acquired by the spin-triplet pair amplitudes at zero energy, see Fig.\,\ref{figure4} for both zero and finite $k_y$. 
This divergent odd-frequency dependence is not a coincidence but  rather stems from the self-conjugation of Majorana modes ($\psi=\psi^{\dagger}$): when Majorana modes are fully nonlocal and at zero energy, they  develop a pair amplitude that is purely odd frequency and proportional to $1/\omega$ \cite{JPSJ.81.011013,Cayao2020,linder_odd-frequency_2019,tanaka2024theory}, as indeed found in Fig.\,\ref{figure4}(a-d) as responsible for the large Cooper pair spin polarization Fig.\,\ref{figure4}(e,f); see also Fig.\,\ref{figure3}(e). 
Hence, the divergent odd-frequency pairing in Fig.\,\ref{figure4} confirms the Majorana nature of  the   flat bands found here.

Moreover, the spatial distribution of the Cooper pair polarization at weak $t_{J}$ is presented in  Fig.\,\ref{figure3}(f) as a function of $k_{y}$ and $x$ at the energy $E=0$ associated with the Majorana flat bands. 
The upper and lower panels of Fig.\,\ref{figure3}(f) show $\mathrm{Re}[P_x]$ and $\mathrm{Re}[P_y]$ and we have confirmed $P_{z}=0$ [see also Fig.\,\ref{figure5}(e,f)], where we have applied $\mathrm{Re}[\bm{P}] = \mathrm{Re}[\bm{P}^{\rm AA}] + \mathrm{Re}[\bm{P}^{\rm BB}]$ with $n=n^\prime$ corresponding to the site index along $x$ direction.; The finite $\mathrm{Re}[P_{x/y}]$ means that the Cooper pair spin polarization is coplanar noncolinear [Fig.\,\ref{figure3}(a)], which is related to the magnetic structure of the   $p$-wave magnet [Fig.\,\ref{figure1}(a)]. Both $\mathrm{Re}[P_x]$ and $\mathrm{Re}[P_y]$ are strongly localized near the two boundaries and appear within the $k_y$ regions where the Majorana flat bands are present [Fig.\,\ref{figure3}(b,d)], which, together with Fig.\,\ref{figure3}(e), confirms that the finite Cooper-pair spin polarization is carried predominantly by the Majorana boundary modes. Furthermore, the Majorana polarization observed in middle and bottom panels of Fig.\,\ref{figure3}(f) is sublattice dependent: At a given boundary, the $A$- and $B$-sublattice components carry opposite in-plane spin polarizations, while the corresponding polarization pattern is reversed between the two opposite boundaries; see also the schematic illustration in the top panel of  Fig.\,\ref{figure3}(f). This sublattice-selective Cooper-pair spin polarization is a direct consequence of the edge-spin-subllattice binding effect of the anti-helical edge states in parent $p$-wave magnet, which is protected by the two-dimensional anisotropic topological Zak phase [Fig.\,\ref{figure1}(e)]. 
Consequently, the two Majorana flat-band modes at each edge are related by the discrete $p$-wave-magnet preserving symmetry [Eq.\,(\ref{pSsym})], which combines a half-unit-cell translation with a spin flip. 
This situation can be seen to be similar to what occurs in time-reversal-invariant topological SC, where a Kramers pair of Majorana bound modes appear \cite{PhysRevLett.111.056402,PhysRevLett.119.046801,PhysRevLett.117.046804,PhysRevLett.115.237001}. 
In our $p$-wave magnet with conventional superconductivity, however, time-reversal symmetry is absent but  the two Majorana flat band modes at each edge are related by the discrete $p$-wave-magnet preserving symmetry $\mathrm{\Sigma}_{\text{S}}$.
We therefore refer to these symmetry-related boundary modes as \textit{Majorana Kramers flat bands}.

The presence of Majorana Kramers flat bands persist for larger values of $t_J$, with their momentum-space, real-space distribution and Cooper-pair spin polarization   substantially modified, see Fig.\,\ref{figure3}(g,h). As already noted before, Majorana flat bands appear in distinct momentum regions around $k_y=0$ and $ak_y=\pm\pi$ [Fig.\,\ref{figure3}(g)], connecting the bulk nodal points [Fig.\,\ref{figure3}(e)], while their Cooper pair polarizations exhibit opposite patterns. 
In fact, around $k_y=0$, where $w_{\text{BdG}}=+2$, the $x$ component of the Cooper-pair spin polarization satisfies $P^{\rm AA}_x>0$ on the $A$ sublattice and $P^{\rm BB}_x<0$ on the $B$ sublattice. By contrast, in the regions around $k_y=\pm\pi/a$, where $w_{\text{BdG}}=-2$, this sublattice-resolved $P_x$ polarization is reversed. 
We can therefore attribute this reversal to the opposite winding numbers shown in Fig.\,\ref{figure3}(d), which is of course tied to the presence of Majorana flat bands. 
Moreover, note that, while Majorana flat bands near $k_{y}=0$ have only $P_x$ Cooper pair polarization, those near $k_{y}=\pm\pi/a$ have contributions from $P_{x}$ and $P_{y}$.
We can therefore conclude that the boundaries of the $p$-wave magnets with conventional superconductivity host Majorana Kramers flat bands characterized by a nontrivial winding number and a characteristic   Cooper pair polarization that is tied to the  bulk winding number topology.

\subsection{Conductance signals of Majorana Kramers flat bands}

\begin{figure}
    \centering
    \includegraphics[width=0.99\linewidth]{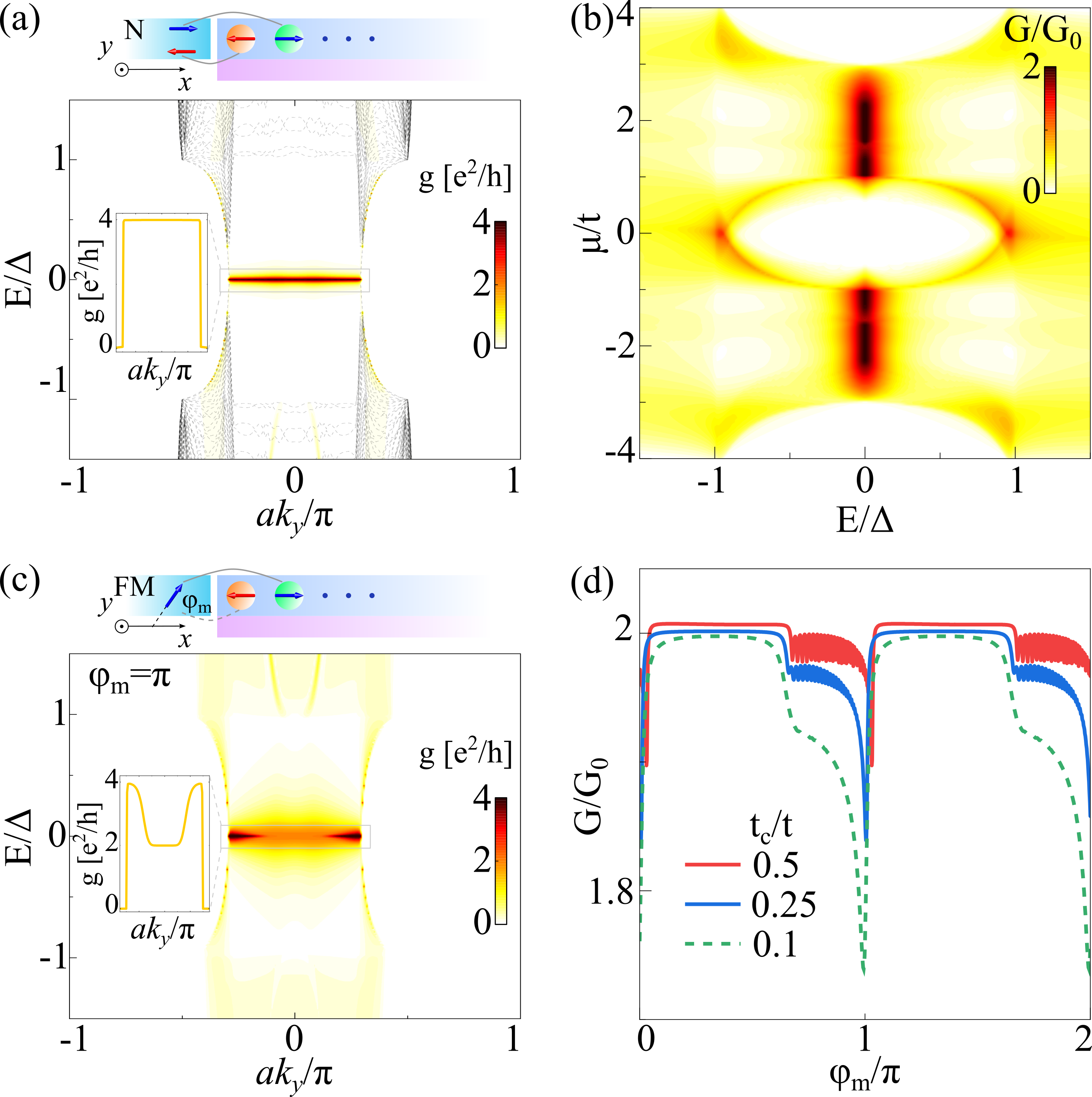}
    \caption{
    (a) Top: Sketch of a junction formed by a normal metal lead (N) attached to a $p$-wave magnet with conventional $s$-wave superconductivity. Bottom: momentum- and energy-resolved conductance [Eq.\,(\ref{g})].
    The inset shows the zero-bias conductance as a function $k_y$ around $k_{y}$ where the Majorana flat bands exist.
    (b) Total conductance [Eq.\,(\ref{Gl})] as a function of energy and   chemical potential $\mu$ of the $p$-wave magnet, in the unit of $G_0 = We^2/(2\pi h)$ with the $W$ denoting the sample width.
    (c) Same as (a), but with a fully spin-polarized ferromagnetic lead with in-plane magnetization $\bm{m}=m_0(\cos\varphi_m,\sin\varphi_m,0)$, where $m_0=2t$ and $\varphi_m=\pi$.
    The top sketch illustrates that, at $k_y=0$, only the Majorana component localized on sublattice $A$ is spin matched to the ferromagnetic lead.
    (d) Total zero-bias conductance [Eq.\,(\ref{Gl})] as a function of the in-plane magnetization direction $\varphi_m$ of the ferromagnetic lead for different interface couplings $t_c$.
    Parameters are $U_l=2t$ and $t_c=0.25t$ unless otherwise specified.
    }
    \label{figure5}
\end{figure}

To establish experimentally accessible signatures of the Majorana Kramers flat bands, we first consider a normal-metal lead attached to the superconducting $p$-wave magnet, as sketched in Fig.\,\ref{figure5}(a).
The junction is constructed within the same tight-binding framework used for the normal-state transport, following the formulation introduced in Eq.\,(\ref{conductance}); the interface between the lead and the superconducting $p$-wave magnet is characterized by the tunneling amplitude $t_c$, while the chemical potentials of the lead and the $p$-wave magnet are denoted by $U_l$ and $\mu$, respectively. 
At zero temperature, the differential conductance at energy $E$ is given by \cite{Blonder1982Transition,Anantram1996Current}
\begin{equation}
G(E) =  \sum_{k_{y}} g(E,k_y)
\label{Gl}
\end{equation}
where
\begin{equation}
g(E,k_y) = \frac{e^2}{h} [4 - R_{ee}(k_{y},E) + R_{eh}(k_{y},E)]
\label{g}
\end{equation}
is the $k_y$- and energy-resolved differential conductance, while
 $R_{ee}(k_y,E)$ and $R_{eh}(k_y,E)$ denote the normal- and Andreev-reflection probabilities, respectively, calculated using the a  lattice Green's function framework  \cite{SanJose2013Multiple,PhysRevB.54.7366,fu2026perfectspinnonreciprocitygated,fu2026universaltransversediodeeffects,PhysRevB.102.075430,PhysRevB.111.L020507}.
The constant $4$ in Eq.\,(\ref{g}) accounts for the four incoming electron channels associated with the two spin and two sublattice degrees of freedom.
We then numerically find the conductance $g(E,k_y)$ and present it in Fig.\,\ref{figure5}(a) as a function of $E$ and $k_{y}$. The most immediate feature is the appearance of a  pronounced zero-bias conductance plateau   precisely within the momentum interval where the Majorana Kramers flat bands exist. The zero-energy conductance [$g(E=0,k_{y})$] reaches the quantized value $4e^2/h$ throughout the momentum $k_{y}$ region, while it rapidly decreases outside this region, see inset in Fig.\,\ref{figure5}(a). This quantized zero-bias conductance demonstrates the existence of the two Majorana Kramers modes localized at the interface between the normal lead and the superconducting $p$-wave magnet, corresponding to winding number $w_{\text{BdG}}(k_y)=2$ [Eq.\,(\ref{windingStotal})].
Each Majorana component contributes $2e^2/h$ through resonant Andreev reflection \cite{PhysRevLett.74.3451,PhysRevLett.98.237002,PhysRevLett.103.237001,PhysRevB.82.180516}, yielding a total zero-bias conductance of $4e^2/h$ for $w_{\text{BdG}}(k_y)=2$. More generally, the magnitude of the zero-bias conductance associated with the Majorana flat bands follows $g(E=0,k_y) = 2|w_{\text{BdG}}(k_y)|e^2/h$.
The correspondence between the zero-bias conductance and the Majorana flat bands associated with the nontrivial winding number is further demonstrated in Fig.\,\ref{figure5}(b), which shows the $k_y$-integrated conductance $G(E)$ as a function of energy and chemical potential in the unit of $G_0 = We^2/(2\pi h)$ with the $W$ denoting the sample width.
Pronounced zero-bias conductance peaks emerge around $\mu/t=+2$ and $-2$, coinciding with the topological regions in Fig.\,\ref{figure3}(d), where the Majorana flat bands emerge around the center and edge of the surface Brillouin zone, respectively. Therefore, the zero-bias conductance enhancement    provides a direct transport signature of   Majorana Kramers flat bands, enabling the mapping of the  underlying momentum-resolved winding number related to the Zak phase.

Next, we inspect the spin properties of the Majorana Kramer flat bands associated with the Cooper-pair spin polarization shown in Fig.\,\ref{figure3}(e,f).
To this end, we replace the normal lead by a fully spin-polarized ferromagnetic (FM) lead, as illustrated in the top panel of Fig.\,\ref{figure5}(c).
The magnetization of the FM lead is taken within the $xy$ plane,
$\bm{m}=m(\cos\varphi_m,\sin\varphi_m,0)$ to resolve the in-plane spin structure of the Majorana modes. We start inspecting $g(E,k_{y})$ at  $\varphi_m=\pi$ when the FM magnetization points along the $-x$ direction (denoted before as $\leftarrow$-polarized), which is presented in the bottom panel of Fig.\,\ref{figure5}(c).
We observe that the zero-bias conductance around $k_y=0$ is   reduced from $4e^2/h$ to approximately $2e^2/h$, corresponding to the contribution from a single Majorana component, see  also the inset of Fig.\,\ref{figure5}(c). 
This happens because the two Majorana modes  around $k_y=0$ have $P_y=0$, while they retain $P_x<0$ on sublattice $A$ and $P_x>0$ on sublattice $B$ [Fig.\,\ref{figure3}(f)]. 
Consequently, the $\leftarrow$-polarized FM lead selectively couples to the Majorana mode in sublattice $A$ of the Majorana Kramers pair, leaving the   $B$-sublattice component decoupled; hence reducing the conductance by half. 
For larger $|k_y|$ within the Majorana-flat-band region, however, $P_y$ becomes finite [Fig.\,\ref{figure3}(f)], so that both $A$- and $B$-sublattice Majorana components acquire a finite spin projection onto the $\leftarrow$-polarized states of the FM lead restoring a conductance toward $4e^2/h$, see the inset of Fig.\,\ref{figure5}(c).

Further insight of the relation between   conductance and   spin properties of the Majorana Kramers flat bands is provided by Fig.\,\ref{figure5}(d), which shows the total zero-bias conductance [Eq.\,(\ref{Gl})] as a function of $\varphi_m$ for different interface couplings $t_c$. 
While the value of conductance remains for a wide range of $\varphi_m$ with different interface transparency denoted by $t_c/t$, a clear conductance suppression develop around $\varphi_m=0$ and $\pi$, where the FM magnetization is aligned with the $\pm x$ direction and     strongly distinguishes the oppositely $x$-polarized Majorana components around $k_y=0$, see the inset of Fig.\,\ref{figure5}(c).
However, the total conductance does not decrease to one half of the normal-lead value because the conductance contains the contribution from all $k_y$ channels. 
Therefore, the magnetization-dependent conductance of a fully spin-polarized FM lead resolves the sublattice-dependent in-plane spin structure of the Majorana Kramers flat bands.
Together with the quantized zero-bias conductance obtained with a normal lead, these two transport signatures offers a robust probe of the Majorana Kramers flat bands in the superconducting $p$-wave magnet.

\section{Conclusions and outlook}\label{Sec4}

In conclusion, we have demonstrated that unconventional $p$-wave magnets intrinsically host two-dimensional topological Zak phases in both their normal and proximity-coupled superconducting states. 
Starting solely from the defining spin-space symmetry $\mathrm{\Sigma}$, which combines a half-unit-cell translation with a $\pi$ spin rotation, we showed that a two-dimensional $p$-wave magnet realizes a semi-Dirac metal characterized by an anisotropic Zak phase.  
This bulk topology manifests at the boundary as anti-helical edge states exhibiting a previously overlooked edge-spin-sublattice binding: 
whereas bulk states carry purely out-of-plane spin polarization, the topological boundary modes acquire finite in-plane spin polarizations that are bound to the terminating sublattice and reversed across opposite edges. 
Because these sublattice-resolved boundary components are directly linked by $\mathrm{\Sigma}$, they yield a distinctive inverse magnetoresistive response, offering a boundary-sensitive electrical fingerprint of $p$-wave magnetism beyond conventional bulk probes.

Crucially, this symmetry-enforced spin-sublattice binding extends directly into the superconducting regime upon proximity coupling to a conventional spin-singlet $s$-wave superconductor. 
The resulting hybrid system realizes a nodal topological superconductor hosting Majorana Kramers flat bands that inherit the parent $p$-wave magnet edge-spin-sublattice binding, generating a sublattice-dependent, coplanar noncollinear Cooper pair spin polarization. 
These Majorana modes can be detected via zero-bias conductance peaks and their spin texture resolved using spin-polarized ferromagnetic leads. 
Unlike conventional platforms for topological superconductivity, this mechanism requires neither strong Rashba spin-orbit coupling, external magnetic fields, nor unconventional pairing, positioning $p$-wave magnets as a versatile platform for topological superconducting spintronics.

From an experimental standpoint, our predictions are directly relevant to the rapidly growing family of candidate $p$-wave magnets, including BiFeO$_3$~\cite{Shen2026Room}, NiI$_2$~\cite{Song2025Electrical}, Gd$_3$(Ru$_{1-x}$Rh$_x$)$_4$Al$_{12}$~\cite{Yamada2025Metallic}, CeNiAsO~\cite{Zhang2026Odd,Wang2026Tilted}, and EuSi~\cite{Cheng2026Evidence}, where large non-relativistic spin splittings have already been identified. 
The predicted anti-helical edge states and the corresponding characterized inverse magnetoresistive response may offer a transport measurement of $p$-wave magnetism beyond the high-resolution angle-resolved photoemission spectroscopy \cite{Zhang2026Suppression}.
In realistic materials, weak relativistic spin-orbit coupling, disorder, or asymmetric edge terminations may softly break $\mathrm{\Sigma}$, slightly gapping the semi-Dirac nodes or lifting the exact degeneracy of the Majorana flat bands; however, as long as these perturbations remain smaller than the characteristic exchange splitting, the underlying Zak topology and boundary spin-sublattice binding remain robust and accessible via spin-resolved scanning tunneling spectroscopy and mesoscopic transport.

Looking forward, because the semi-Dirac points sit at critical boundaries between distinct topological phases, controlled perturbations that preserve or selectively break $\mathrm{\Sigma}$, such as uniaxial strain, gate electric fields, or canting of the magnetic helix, offer a direct route to shift, merge, or gap these nodes and drive topological phase transitions. 
More broadly, our symmetry framework provides a blueprint for exploring boundary topology and proximity-induced superconductivity across the wider class of noncollinear and higher-order odd-parity magnets.

\section{Acknowledgements}
P. H. F. acknowledges the support from Weiping Xu and the inspiring discussion with Xiang-Long Yu on the spintronic device and Yuanjun Jin for the symmetry arguments. P. H. F. acknowledges financial support from the Fondazione Cariplo under the grant 2023-2594. J. C. acknowledges  financial support from the Swedish Research Council  (Vetenskapsr\aa det Grant No.~2021-04121) and from the Olle Engkvist Foundation (Grant No. 243-1026).  

\section*{Data availability statement}
  The data supporting the findings of this work are available from the  authors upon reasonable request.

\bibliography{biblio}

@article{Hellenes2023,
  author = {Anna Birk Hellenes and Tom\'{a}\v{s} Jungwirth and Rodrigo Jaeschke-Ubiergo and Atasi Chakraborty and Jairo Sinova and Libor \v{S}mejkal},
  title = {$p$-wave magnets},
  journal = {arXiv:2309.01607},
  year = {2023},
  url     = {https://arxiv.org/abs/2309.01607v3}
}

@article{PhysRevB.111.144508,
  title = {Classification of pair symmetries in superconductors with unconventional magnetism},
  author = {Maeda, Kazuki and Fukaya, Yuri and Yada, Keiji and Lu, Bo and Tanaka, Yukio and Cayao, Jorge},
  journal = {Phys. Rev. B},
  volume = {111},
  issue = {14},
  pages = {144508},
  numpages = {14},
  year = {2025},
  month = {Apr},
  publisher = {American Physical Society},
  doi = {10.1103/PhysRevB.111.144508},
  url = {https://link.aps.org/doi/10.1103/PhysRevB.111.144508}
}

@article{PhysRevB.111.064502,
  title = {Josephson effect and odd-frequency pairing in superconducting junctions with unconventional magnets},
  author = {Fukaya, Yuri and Maeda, Kazuki and Yada, Keiji and Cayao, Jorge and Tanaka, Yukio and Lu, Bo},
  journal = {Phys. Rev. B},
  volume = {111},
  issue = {6},
  pages = {064502},
  numpages = {15},
  year = {2025},
  month = {Feb},
  publisher = {American Physical Society},
  doi = {10.1103/PhysRevB.111.064502},
  url = {https://link.aps.org/doi/10.1103/PhysRevB.111.064502}
}

@article{tanaka2024theory,
    author = {Tanaka, Yukio and Tamura, Shun and Cayao, Jorge},
    title = {Theory of {M}ajorana Zero Modes in Unconventional Superconductors},
    journal = {Prog. Theor. Exp. Phys.},
    volume={2024},
    pages = {08C105},
    year = {2024},
    month = {05},
    doi = {10.1093/ptep/ptae065},
    url = {https://doi.org/10.1093/ptep/ptae065}
}

@article{PhysRevB.82.180516,
  title = {Tunneling characteristics of a chain of {M}ajorana bound states},
  author = {Flensberg, Karsten},
  journal = {Phys. Rev. B},
  volume = {82},
  issue = {18},
  pages = {180516(R)},
  numpages = {4},
  year = {2010},
  month = {Nov},
  publisher = {American Physical Society},
  doi = {10.1103/PhysRevB.82.180516},
  url = {https://link.aps.org/doi/10.1103/PhysRevB.82.180516}
}

@article{PhysRevLett.103.237001,
  title = {Majorana {F}ermion Induced Resonant {A}ndreev Reflection},
  author = {Law, K. T. and Lee, Patrick A. and Ng, T. K.},
  journal = {Phys. Rev. Lett.},
  volume = {103},
  issue = {23},
  pages = {237001},
  numpages = {4},
  year = {2009},
  month = {Dec},
  publisher = {American Physical Society},
  doi = {10.1103/PhysRevLett.103.237001},
  url = {https://link.aps.org/doi/10.1103/PhysRevLett.103.237001}
}

@article{PhysRevLett.98.237002,
  title = {Observing {M}ajorana bound States in $p$-Wave Superconductors Using Noise Measurements in Tunneling Experiments},
  author = {Bolech, C. J. and Demler, Eugene},
  journal = {Phys. Rev. Lett.},
  volume = {98},
  issue = {23},
  pages = {237002},
  numpages = {4},
  year = {2007},
  month = {Jun},
  publisher = {American Physical Society},
  doi = {10.1103/PhysRevLett.98.237002},
  url = {https://link.aps.org/doi/10.1103/PhysRevLett.98.237002}
}

@article{PhysRevLett.74.3451,
  title = {Theory of Tunneling Spectroscopy of $\mathit{d}$-Wave Superconductors},
  author = {Tanaka, Yukio and Kashiwaya, Satoshi},
  journal = {Phys. Rev. Lett.},
  volume = {74},
  issue = {17},
  pages = {3451--3454},
  numpages = {0},
  year = {1995},
  month = {Apr},
  publisher = {American Physical Society},
  doi = {10.1103/PhysRevLett.74.3451},
  url = {https://link.aps.org/doi/10.1103/PhysRevLett.74.3451}
}

@article{PhysRevB.108.205405,
  title = {Nonlocal transport signatures of topological superconductivity in a phase-biased planar {J}osephson junction},
  author = {Kuiri, D. and Nowak, M. P.},
  journal = {Phys. Rev. B},
  volume = {108},
  issue = {20},
  pages = {205405},
  numpages = {8},
  year = {2023},
  month = {Nov},
  publisher = {American Physical Society},
  doi = {10.1103/PhysRevB.108.205405},
  url = {https://link.aps.org/doi/10.1103/PhysRevB.108.205405}
}

@article{PhysRevB.86.180503,
  title = {{Transport spectroscopy of $NS$ nanowire junctions with Majorana fermions}},
  author = {Prada, Elsa and San-Jose, Pablo and Aguado, Ram{\'o}n},
  journal = {Phys. Rev. B},
  volume = {86},
  issue = {18},
  pages = {180503(R)},
  numpages = {5},
  year = {2012},
  month = {Nov},
  publisher = {American Physical Society},
  doi = {10.1103/PhysRevB.86.180503},
  url = {https://link.aps.org/doi/10.1103/PhysRevB.86.180503}
}

@article{PhysRevB.96.205425,
  title = {Majorana splitting from critical currents in {J}osephson junctions},
  author = {Cayao, Jorge and San-Jose, Pablo and Black-Schaffer, Annica M. and Aguado, Ram{\'o}n and Prada, Elsa},
  journal = {Phys. Rev. B},
  volume = {96},
  issue = {20},
  pages = {205425},
  numpages = {9},
  year = {2017},
  month = {Nov},
  publisher = {American Physical Society},
  doi = {10.1103/PhysRevB.96.205425},
  url = {https://link.aps.org/doi/10.1103/PhysRevB.96.205425}
}

@article{Aguadoreview17,
  title={Majorana quasiparticles in condensed matter},
  author={Aguado, Ram{\'o}n},
  journal={Riv. Nuovo Cimento},
   volume = {40},
  issue = {11},
  pages = {523},
  year={2017}
}

@article{Johannes2026Microscopic,
      title={Microscopic origin of $p$-wave magnetism}, 
      author={Johannes Mitscherling and Jan Priessnitz and Clara K. Geschner and Libor {\v{S}}mejkal},
      year={2026},
      journal={arXiv:2603.09736},
      url={https://arxiv.org/abs/2603.09736}, 
}

@article{Shao2024SemiDirac,
  title = {{Semi-Dirac Fermions in a Topological Metal}},
  author = {Shao, Yinming and Moon, Seongphill and Rudenko, A. N. and Wang, Jie and Herzog-Arbeitman, Jonah and Ozerov, Mykhaylo and Graf, David and Sun, Zhiyuan and Queiroz, Raquel and Lee, Seng Huat and Zhu, Yanglin and Mao, Zhiqiang and Katsnelson, M. I. and Bernevig, B. Andrei and Smirnov, Dmitry and Millis, Andrew J. and Basov, D. N.},
  journal = {Phys. Rev. X},
  volume = {14},
  issue = {4},
  pages = {041057},
  numpages = {13},
  year = {2024},
  month = {Dec},
  publisher = {American Physical Society},
  doi = {10.1103/PhysRevX.14.041057},
  url = {https://link.aps.org/doi/10.1103/PhysRevX.14.041057}
}

@article{Smejkal2022a,
author = {{\v{S}}mejkal, Libor and Sinova, Jairo and Jungwirth, Tomas},
doi = {10.1103/PhysRevX.12.031042},
journal = {Phys. Rev. X},
number = {3},
pages = {031042},
title = {Beyond Conventional Ferromagnetism and Antiferromagnetism: A Phase with Nonrelativistic Spin and Crystal Rotation Symmetry},
url = {https://link.aps.org/doi/10.1103/PhysRevX.12.031042},
volume = {12},
year = {2022}
}

@article{Smejkal2022,
author = {{\v{S}}mejkal, Libor and Sinova, Jairo and Jungwirth, Tomas},
doi = {10.1103/PhysRevX.12.040501},
journal = {Phys. Rev. X},
number = {4},
pages = {040501},
title = {Emerging Research Landscape of Altermagnetism},
url = {https://link.aps.org/doi/10.1103/PhysRevX.12.040501},
volume = {12},
year = {2022}
}

@article{PhysRevLett.133.236703,
  title = {Minimal Models and Transport Properties of Unconventional $p$-Wave Magnets},
  author = {Brekke, Bj\o{}rnulf and Sukhachov, Pavlo and Giil, Hans Gl\o{}ckner and Brataas, Arne and Linder, Jacob},
  journal = {Phys. Rev. Lett.},
  volume = {133},
  issue = {23},
  pages = {236703},
  numpages = {9},
  year = {2024},
  month = {Dec},
  publisher = {American Physical Society},
  doi = {10.1103/PhysRevLett.133.236703},
  url = {https://link.aps.org/doi/10.1103/PhysRevLett.133.236703}
}

@article{PhysRevB.102.075430,
  title = {Transport properties of {M}ajorana drumhead surface states in topological nodal-ring superconductors},
  author = {Fu, Pei-Hao and Liu, Jun-Feng and Wu, Jiansheng},
  journal = {Phys. Rev. B},
  volume = {102},
  issue = {7},
  pages = {075430},
  numpages = {8},
  year = {2020},
  month = {Aug},
  publisher = {American Physical Society},
  doi = {10.1103/PhysRevB.102.075430},
  url = {https://link.aps.org/doi/10.1103/PhysRevB.102.075430}
}

@article{Yuri2025Superconducting,
  author  = {Yuri Fukaya and Bo Lu and Keiji Yada and Yukio Tanaka and Jorge Cayao},
  title   = {Superconducting phenomena in systems with unconventional magnets},
  journal = {J. Phys.: Condens. Matter},
  volume = {37},
  pages = {313003},
  year = {2025},
  doi = {10.1088/1361-648X/adf1cf},
  url = {https://doi.org/10.1088/1361-648X/adf1cf}
}

@article{liu2025review,
  author  = {Liu, Zhao and Hu, Hui and Liu, Xia-Ji},
  title   = {{Altermagnetism and superconductivity: a short historical review}},
  journal = {Rep. Prog. Phys.},
  volume  = {89},
  pages   = {094501},
  year    = {2026},
  doi     = {10.1088/1361-6633/ae9e46}
}

@book{Asboth2016Short,
  author    = {Asb{\'o}th, J{\'a}nos K. and Oroszl{\'a}ny, L{\'a}szl{\'o} and P{\'a}lyi, Andr{\'a}s},
  title     = {A Short Course on Topological Insulators: Band Structure and Edge States in One and Two Dimensions},
  publisher = {Springer Cham},
  series    = {Lecture Notes in Physics},
  volume    = {919},
  year      = {2016},
  doi       = {10.1007/978-3-319-25607-8}
}

@article{PhysRevLett.118.076803,
  title = {Novel Topological Phase with a Zero {B}erry Curvature},
  author = {Liu, Feng and Wakabayashi, Katsunori},
  journal = {Phys. Rev. Lett.},
  volume = {118},
  issue = {7},
  pages = {076803},
  numpages = {5},
  year = {2017},
  month = {Feb},
  publisher = {American Physical Society},
  doi = {10.1103/PhysRevLett.118.076803},
  url = {https://link.aps.org/doi/10.1103/PhysRevLett.118.076803}
}

@article{PhysRevB.100.075437,
  title = {{Topological edge states in the Su-Schrieffer-Heeger model}},
  author = {Obana, Daichi and Liu, Feng and Wakabayashi, Katsunori},
  journal = {Phys. Rev. B},
  volume = {100},
  issue = {7},
  pages = {075437},
  numpages = {9},
  year = {2019},
  month = {Aug},
  publisher = {American Physical Society},
  doi = {10.1103/PhysRevB.100.075437},
  url = {https://link.aps.org/doi/10.1103/PhysRevB.100.075437}
}

@article{PhysRevB.106.245109,
  title = {{Electronic and topological properties of extended two-dimensional Su-Schrieffer-Heeger models and realization of flat edge bands}},
  author = {Ma, Hongyu and Zhang, Ze and Fu, Pei-Hao and Wu, Jiansheng and Yu, Xiang-Long},
  journal = {Phys. Rev. B},
  volume = {106},
  issue = {24},
  pages = {245109},
  numpages = {10},
  year = {2022},
  month = {Dec},
  publisher = {American Physical Society},
  doi = {10.1103/PhysRevB.106.245109},
  url = {https://link.aps.org/doi/10.1103/PhysRevB.106.245109}
}

@article{PhysRevLett.120.086603,
  title = {Antichiral Edge States in a Modified {H}aldane Nanoribbon},
  author = {Colom\'es, E. and Franz, M.},
  journal = {Phys. Rev. Lett.},
  volume = {120},
  issue = {8},
  pages = {086603},
  numpages = {5},
  year = {2018},
  month = {Feb},
  publisher = {American Physical Society},
  doi = {10.1103/PhysRevLett.120.086603},
  url = {https://link.aps.org/doi/10.1103/PhysRevLett.120.086603}
}

@article{Armitage2018Weyl,
  author  = {Armitage, N. P. and Mele, E. J. and Vishwanath, Ashvin},
  title   = {{Weyl and Dirac semimetals in three-dimensional solids}},
  journal = {Rev. Mod. Phys.},
  volume  = {90},
  pages   = {015001},
  year    = {2018},
  doi     = {10.1103/RevModPhys.90.015001}
}

@article{Lv2021Experimental,
  author  = {Lv, B. Q. and Qian, T. and Ding, H.},
  title   = {{Experimental perspective on three-dimensional topological semimetals}},
  journal = {Rev. Mod. Phys.},
  volume  = {93},
  pages   = {025002},
  year    = {2021},
  doi     = {10.1103/RevModPhys.93.025002}
}

@article{Bansil2016Colloquium,
  author  = {Bansil, A. and Lin, Hsin and Das, Tanmoy},
  title   = {{Colloquium: Topological band theory}},
  journal = {Rev. Mod. Phys.},
  volume  = {88},
  pages   = {021004},
  year    = {2016},
  doi     = {10.1103/RevModPhys.88.021004}
}

@book{shen2012topological,
  title={{Topological Insulators: Dirac Equation in Condensed Matter}},
  author={Shen, Shun-Qing},
  series = {Springer Series in Solid-State Sciences},
  volume={174},
  year={2012},
  publisher={Springer Berlin, Heidelberg},
  doi = {https://doi.org/10.1007/978-3-642-32858-9}
}

@article{Qi2011Topological,
  author  = {Qi, Xiao-Liang and Zhang, Shou-Cheng},
  title   = {{Topological insulators and superconductors}},
  journal = {Rev. Mod. Phys.},
  volume  = {83},
  pages   = {1057--1110},
  year    = {2011},
  doi     = {10.1103/RevModPhys.83.1057}
}

@article{Hasan2010Colloquium,
  author  = {Hasan, M. Zahid and Kane, Charles L.},
  title   = {{Colloquium: Topological insulators}},
  journal = {Rev. Mod. Phys.},
  volume  = {82},
  pages   = {3045--3067},
  year    = {2010},
  doi     = {10.1103/RevModPhys.82.3045}
}

@article{Song2025Electrical,
  author  = {Song, Qian and Stavri{\'c}, Srdjan and Barone, Paolo and Droghetti, Andrea and Antonenko, Daniil S. and Venderbos, J{\"o}rn W. F. and Occhialini, Connor A. and Ilyas, Batyr and Erge{\c{c}}en, Emre and Gedik, Nuh and Cheong, Sang-Wook and Fernandes, Rafael M. and Picozzi, Silvia and Comin, Riccardo},
  title   = {{Electrical switching of a $p$-wave magnet}},
  journal = {Nature},
  volume  = {642},
  pages   = {64--70},
  year    = {2025},
  doi     = {10.1038/s41586-025-09034-7}
}

@article{Yamada2025Metallic,
  author  = {Yamada, Rinsuke and Birch, Max T. and Baral, Priya R. and Okumura, Shun and Nakano, Ryota and Gao, Shang and Ezawa, Motohiko and Nomoto, Takuya and Masell, Jan and Ishihara, Yuki and Kolincio, Kamil K. and Belopolski, Ilya and Sagayama, Hajime and Nakao, Hironori and Ohishi, Kazuki and Ohhara, Takashi and Kiyanagi, Ryoji and Nakajima, Taro and Tokura, Yoshinori and Arima, Taka-hisa and Motome, Yukitoshi and Hirschmann, Moritz M. and Hirschberger, Max},
  title   = {{A metallic $p$-wave magnet with commensurate spin helix}},
  journal = {Nature},
  volume  = {646},
  pages   = {837--842},
  year    = {2025},
  doi     = {10.1038/s41586-025-09633-4}
}

@article{Zhang2026Suppression,
  author  = {Zhang, Jiuxiang and Sun, Yueyang and Zhou, Honglin and Shi, Jumin and Wu, Di and Gu, Hongze and Mao, Wenjin and Dong, Hengrui and Xu, Yu and Li, Yinghao and Cao, Ziling and Miao, Taimin and Liang, Bo and Cai, Neng and Zhu, Wenpei and Xu, Mingkai and Chen, Jiaqi and Deng, Chunhong and Liu, Bo and Ma, Xun and Liu, Zhengtai and Ye, Mao and Zhang, Shenjin and Wang, Zhimin and Zhang, Fengfeng and Yang, Feng and Peng, Qinjun and Xu, Zuyan and Liu, Guodong and Li, Xintong and Mao, Hanqing and Li, Shiliang and Weng, Hongming and Zhao, Lin and Zhou, X. J.},
  title   = {{Suppression of $p$-Wave Altermagnetism by Localized $4f$ Electrons in CeNiAsO}},
  journal = {arXiv:2606.02422},
  year    = {2026},
  url      = {https://arxiv.org/abs/2606.02422}
}

@book{Datta1997Electronic,
  author    = {Supriyo Datta},
  title     = {Electronic Transport in Mesoscopic Systems},
  series    = {Cambridge Studies in Semiconductor Physics and Microelectronic Engineering},
  publisher = {Cambridge University Press},
  address   = {Cambridge, UK},
  year      = {1997},
  edition   = {Reprinted Edition},
  isbn      = {978-0-521-59943-6},
  doi       = {10.1017/CBO9780511805776}
}

@article{Fu2025All,
  author  = {Pei-Hao Fu and Lv, Qianqian and Xu, Yong and Cayao, Jorge and Liu, Jun‑Feng and Yu, Xiang‑Long},
  title   = {All-electrically controlled spintronics in altermagnetic heterostructures},
  journal = {npj Quantum Mater.},
  volume  = {10},
  pages   = {111},
  year    = {2025},
  doi     = {10.1038/s41535-025-00827-7},
  url     = {https://www.nature.com/articles/s41535-025-00827-7}
}

@article{Po2017Symmetry,
  author  = {Po, Hoi Chun and Vishwanath, Ashvin and Watanabe, Haruki},
  title   = {Symmetry-Based Indicators of Band Topology in the 230 Space Groups},
  journal = {Nat. Commun.},
  volume  = {8},
  pages   = {50},
  year    = {2017},
  doi     = {10.1038/s41467-017-00133-2}
}

@article{Watanabe2018Structure,
  author  = {Watanabe, Haruki and Po, Hoi Chun and Vishwanath, Ashvin},
  title   = {Structure and Topology of Band Structures in the 1651 Magnetic Space Groups},
  journal = {Sci. Adv.},
  volume  = {4},
  number  = {8},
  pages   = {eaat8685},
  year    = {2018},
  doi     = {10.1126/sciadv.aat8685}
}

@article{Elcoro2021Magnetic,
  author  = {Elcoro, Luis and Wieder, Benjamin J. and Song, Zhida and Xu, Yuanfeng and Bradlyn, Barry and Bernevig, B. Andrei},
  title   = {Magnetic Topological Quantum Chemistry},
  journal = {Nat. Commun.},
  volume  = {12},
  pages   = {5965},
  year    = {2021},
  doi     = {10.1038/s41467-021-26241-8}
}

@article{Hayami2019Momentum,
  author  = {Hayami, Satoru and Yanagi, Yuki and Kusunose, Hiroaki},
  title   = {Momentum-Dependent Spin Splitting by Collinear Antiferromagnetic Ordering},
  journal = {J. Phys. Soc. Jpn.},
  volume  = {88},
  number  = {12},
  pages   = {123702},
  year    = {2019},
  doi     = {10.7566/JPSJ.88.123702}
}

@article{Smejkal2020Crystal,
  author  = {{\v{S}}mejkal, Libor and Gonz{\'a}lez-Hern{\'a}ndez, Rafael and Jungwirth, T. and Sinova, J.},
  title   = {Crystal Time-Reversal Symmetry Breaking and Spontaneous {H}all Effect in Collinear Antiferromagnets},
  journal = {Sci. Adv.},
  volume  = {6},
  number  = {23},
  pages   = {eaaz8809},
  year    = {2020},
  doi     = {10.1126/sciadv.aaz8809}
}

@article{Yuan2020Giant,
  author  = {Yuan, Lin-Ding and Wang, Zhi and Luo, Jun-Wei and Rashba, Emmanuel I. and Zunger, Alex},
  title   = {Giant Momentum-Dependent Spin Splitting in Centrosymmetric Low-{Z} Antiferromagnets},
  journal = {Phys. Rev. B},
  volume  = {102},
  number  = {1},
  pages   = {014422},
  year    = {2020},
  doi     = {10.1103/PhysRevB.102.014422}
}

@article{Bradlyn2017Topological,
  author  = {Bradlyn, Barry and Elcoro, L. and Cano, Jennifer and Vergniory, M. G. and Wang, Zhijun and Felser, C. and Aroyo, M. I. and Bernevig, B. Andrei},
  title   = {Topological Quantum Chemistry},
  journal = {Nature},
  volume  = {547},
  number  = {7663},
  pages   = {298--305},
  year    = {2017},
  doi     = {10.1038/nature23268}
}

@article{Chiu2016Classification,
  author  = {Chiu, Ching-Kai and Teo, Jeffrey C. Y. and Schnyder, Andreas P. and Ryu, Shinsei},
  title   = {{Classification of topological quantum matter with symmetries}},
  journal = {Rev. Mod. Phys.},
  volume  = {88},
  pages   = {035005},
  year    = {2016},
  doi     = {10.1103/RevModPhys.88.035005}
}

@article{PhysRevLett.95.146802,
  title = {${Z}_{2}$ Topological Order and the Quantum Spin {H}all Effect},
  author = {Kane, C. L. and Mele, E. J.},
  journal = {Phys. Rev. Lett.},
  volume = {95},
  issue = {14},
  pages = {146802},
  numpages = {4},
  year = {2005},
  month = {Sep},
  publisher = {American Physical Society},
  doi = {10.1103/PhysRevLett.95.146802},
  url = {https://link.aps.org/doi/10.1103/PhysRevLett.95.146802}
}

@article{landau1937theory,
  title={On the theory of phase transitions},
  author={Landau, Lev Davidovich and others},
  journal={Zh. eksp. teor. Fiz},
  volume={7},
  number={19-32},
  pages={926},
  year={1937}
}

@article{Mukherjee2026TypeII,
  author  = {Mukherjee, Amrita and Srivastava, Pritesh and Verma, Rahul and Singh, Bahadur},
  title   = {{Type-II Mirror Chern Insulator in Altermagnets}},
  journal = {arXiv:2608.07374},
  year    = {2026},
  url     = {https://arxiv.org/abs/2608.07374}
}

@article{sato2017topological,
  title={Topological superconductors: a review},
  author={Sato, Masatoshi and Ando, Yoichi},
  journal={Rep. Prog. Phys.},
  volume={80},
  number={7},
  pages={076501},
  year={2017},
  url={https://iopscience.iop.org/article/10.1088/1361-6633/aa6ac7/meta},
  publisher={IOP Publishing}
}

@article{Sato2024Altermagnetic,
  author  = {Sato, Toshihiro and Haddad, Sonia and Fulga, Ion Cosma and Assaad, Fakher F. and van den Brink, Jeroen},
  title   = {{Altermagnetic Anomalous Hall Effect Emerging from Electronic Correlations}},
  journal = {Phys. Rev. Lett.},
  volume  = {133},
  pages   = {086503},
  year    = {2024},
  doi     = {10.1103/PhysRevLett.133.086503}
}

@article{Antonenko2025Mirror,
  author  = {Antonenko, Daniil S. and Fernandes, Rafael M. and Venderbos, J{\"o}rn W. F.},
  title   = {{Mirror Chern Bands and Weyl Nodal Loops in Altermagnets}},
  journal = {Phys. Rev. Lett.},
  volume  = {134},
  pages   = {096703},
  year    = {2025},
  doi     = {10.1103/PhysRevLett.134.096703}
}

@article{Zutic2004Spintronics,
  author  = {{\v{Z}}uti{\'c}, Igor and Fabian, Jaroslav and Das Sarma, S.},
  title   = {{Spintronics: Fundamentals and applications}},
  journal = {Rev. Mod. Phys.},
  volume  = {76},
  pages   = {323--410},
  year    = {2004},
  doi     = {10.1103/RevModPhys.76.323}
}

@article{Ghorashi2024Altermagnetic,
  author  = {Sayed Ali Akbar Ghorashi and Taylor L. Hughes and Jennifer Cano},
  title   = {Altermagnetic Routes to {M}ajorana Modes in Zero Net Magnetization},
  journal = {Phys. Rev. Lett.},
  volume  = {133},
  number  = {10},
  pages   = {106601},
  year    = {2024},
  doi     = {10.1103/PhysRevLett.133.106601}
}

@article{Moodera1999SpinTunneling,
  author  = {Moodera, Jagadeesh S. and Nassar, Joaquim and Mathon, George},
  title   = {{Spin-Tunneling in Ferromagnetic Junctions}},
  journal = {Annu. Rev. Mater. Sci.},
  volume  = {29},
  pages   = {381--432},
  year    = {1999},
  doi     = {10.1146/annurev.matsci.29.1.381}
}

@article{PhysRevLett.90.186602,
  title = {Resonant Inversion of Tunneling Magnetoresistance},
  author = {Tsymbal, E. Y. and Sokolov, A. and Sabirianov, I. F. and Doudin, B.},
  journal = {Phys. Rev. Lett.},
  volume = {90},
  issue = {18},
  pages = {186602},
  numpages = {4},
  year = {2003},
  month = {May},
  publisher = {American Physical Society},
  doi = {10.1103/PhysRevLett.90.186602},
  url = {https://link.aps.org/doi/10.1103/PhysRevLett.90.186602}
}

@article{PhysRevLett.115.016803,
  title = {{Giant Negative Magnetoresistance Driven by Spin-Orbit Coupling at the ${\mathrm{LaAlO}}_{3}/{\mathrm{SrTiO}}_{3}$ Interface}},
  author = {Diez, M. and Monteiro, A. M. R. V. L. and Mattoni, G. and Cobanera, E. and Hyart, T. and Mulazimoglu, E. and Bovenzi, N. and Beenakker, C. W. J. and Caviglia, A. D.},
  journal = {Phys. Rev. Lett.},
  volume = {115},
  issue = {1},
  pages = {016803},
  numpages = {5},
  year = {2015},
  month = {Jul},
  publisher = {American Physical Society},
  doi = {10.1103/PhysRevLett.115.016803},
  url = {https://link.aps.org/doi/10.1103/PhysRevLett.115.016803}
}

@article{PhysRevLett.96.026601,
  title = {Inversion of Magnetoresistance in Magnetic Tunnel Junctions: Effect of Pinhole Nanocontacts},
  author = {Mukhopadhyay, Soumik and Das, I.},
  journal = {Phys. Rev. Lett.},
  volume = {96},
  issue = {2},
  pages = {026601},
  numpages = {4},
  year = {2006},
  month = {Jan},
  publisher = {American Physical Society},
  doi = {10.1103/PhysRevLett.96.026601},
  url = {https://link.aps.org/doi/10.1103/PhysRevLett.96.026601}
}

@article{PhysRevLett.82.616,
  title = {Inversion of Spin Polarization and Tunneling Magnetoresistance in Spin-Dependent Tunneling Junctions},
  author = {Sharma, Manish and Wang, Shan X. and Nickel, Janice H.},
  journal = {Phys. Rev. Lett.},
  volume = {82},
  issue = {3},
  pages = {616--619},
  numpages = {0},
  year = {1999},
  month = {Jan},
  publisher = {American Physical Society},
  doi = {10.1103/PhysRevLett.82.616},
  url = {https://link.aps.org/doi/10.1103/PhysRevLett.82.616}
}

@article{PhysRevLett.82.4288,
  title = {Inverse Tunnel Magnetoresistance in {$\mathrm{Co}/{\mathrm{SrTiO}}_{3}/{\mathrm{La}}_{0.7}{\mathrm{Sr}}_{0.3}{\mathrm{MnO}}_{3}$}: New Ideas on Spin-Polarized Tunneling},
  author = {De Teresa, J. M. and Barth{\'e}l{\'e}my, A. and Fert, A. and Contour, J. P. and Lyonnet, R. and Montaigne, F. and Seneor, P. and Vaur{\`e}s, A.},
  journal = {Phys. Rev. Lett.},
  volume = {82},
  issue = {21},
  pages = {4288--4291},
  numpages = {0},
  year = {1999},
  month = {May},
  publisher = {American Physical Society},
  doi = {10.1103/PhysRevLett.82.4288},
  url = {https://link.aps.org/doi/10.1103/PhysRevLett.82.4288}
}

@article{Ney2003Programmable,
  author  = {Ney, A. and Pampuch, C. and Koch, R. and Ploog, K. H.},
  title   = {{Programmable computing with a single magnetoresistive element}},
  journal = {Nature},
  volume  = {425},
  pages   = {485--487},
  year    = {2003},
  doi     = {10.1038/nature02014}
}

@article{Wolf2001Spintronics,
  author  = {Wolf, S. A. and Awschalom, D. D. and Buhrman, R. A. and Daughton, J. M. and von Moln{\'a}r, S. and Roukes, M. L. and Chtchelkanova, A. Y. and Treger, D. M.},
  title   = {{Spintronics: A Spin-Based Electronics Vision for the Future}},
  journal = {Science},
  volume  = {294},
  pages   = {1488--1495},
  year    = {2001},
  doi     = {10.1126/science.1065389}
}

@article{Moodera2003Quantum,
  author  = {Moodera, Jagadeesh S. and LeClair, Patrick},
  title   = {{A quantum leap}},
  journal = {Nat. Mater.},
  volume  = {2},
  pages   = {707--708},
  year    = {2003},
  doi     = {10.1038/nmat1006}
}

@article{Datta1990Electronic,
  author  = {Datta, Supriyo and Das, Biswajit},
  title   = {{Electronic analog of the electro-optic modulator}},
  journal = {Appl. Phys. Lett.},
  volume  = {56},
  pages   = {665--667},
  year    = {1990},
  doi     = {10.1063/1.102730}
}

@article{Kitaev2001Unpaired,
  author  = {Kitaev, A. Yu.},
  title   = {{Unpaired {M}ajorana fermions in quantum wires}},
  journal = {Phys.-Usp.},
  volume  = {44},
  pages   = {131--136},
  year    = {2001},
  doi     = {10.1070/1063-7869/44/10S/S29}
}

@article{Sigrist1991Phenomenological,
  author  = {Sigrist, Manfred and Ueda, Kazuo},
  title   = {{Phenomenological theory of unconventional superconductivity}},
  journal = {Rev. Mod. Phys.},
  volume  = {63},
  pages   = {239--311},
  year    = {1991},
  doi     = {10.1103/RevModPhys.63.239}
}

@article{Sigrist2005Introduction,
  author  = {Sigrist, Manfred},
  title   = {{Introduction to Unconventional Superconductivity}},
  journal = {AIP Conf. Proc.},
  volume  = {789},
  pages   = {165--243},
  year    = {2005},
  doi     = {10.1063/1.2080350}
}

@article{PhysRevLett.111.056402,
  title = {Time-Reversal-Invariant Topological Superconductivity and {M}ajorana {K}ramers Pairs},
  author = {Zhang, Fan and Kane, C. L. and Mele, E. J.},
  journal = {Phys. Rev. Lett.},
  volume = {111},
  issue = {5},
  pages = {056402},
  numpages = {5},
  year = {2013},
  month = {Aug},
  publisher = {American Physical Society},
  doi = {10.1103/PhysRevLett.111.056402},
  url = {https://link.aps.org/doi/10.1103/PhysRevLett.111.056402}
}

@article{PhysRevLett.119.046801,
  title = {Fractional Spin and {J}osephson Effect in Time-Reversal-Invariant Topological Superconductors},
  author = {Camjayi, Alberto and Arrachea, Liliana and Aligia, Armando and von Oppen, Felix},
  journal = {Phys. Rev. Lett.},
  volume = {119},
  issue = {4},
  pages = {046801},
  numpages = {5},
  year = {2017},
  month = {Jul},
  publisher = {American Physical Society},
  doi = {10.1103/PhysRevLett.119.046801},
  url = {https://link.aps.org/doi/10.1103/PhysRevLett.119.046801}
}

@article{PhysRevLett.117.046804,
  title = {Detection of {M}ajorana {K}ramers Pairs Using a Quantum Point Contact},
  author = {Li, Jian and Pan, Wei and Bernevig, B. Andrei and Lutchyn, Roman M.},
  journal = {Phys. Rev. Lett.},
  volume = {117},
  issue = {4},
  pages = {046804},
  numpages = {6},
  year = {2016},
  month = {Jul},
  publisher = {American Physical Society},
  doi = {10.1103/PhysRevLett.117.046804},
  url = {https://link.aps.org/doi/10.1103/PhysRevLett.117.046804}
}

@article{PhysRevLett.115.237001,
  title = {Proximity-Induced $\ensuremath{\pi}$ {J}osephson Junctions in Topological Insulators and {K}ramers Pairs of {M}ajorana Fermions},
  author = {Schrade, Constantin and Zyuzin, A. A. and Klinovaja, Jelena and Loss, Daniel},
  journal = {Phys. Rev. Lett.},
  volume = {115},
  issue = {23},
  pages = {237001},
  numpages = {5},
  year = {2015},
  month = {Dec},
  publisher = {American Physical Society},
  doi = {10.1103/PhysRevLett.115.237001},
  url = {https://link.aps.org/doi/10.1103/PhysRevLett.115.237001}
}

@article{Blonder1982Transition,
  title        = {Transition from metallic to tunneling regimes in superconducting microconstrictions: Excess current, charge imbalance, and supercurrent conversion},
  author       = {Blonder, G. E. and Tinkham, M. and Klapwijk, T. M.},
  journal      = {Phys. Rev. B},
  volume       = {25},
  number       = {7},
  pages        = {4515--4532},
  year         = {1982},
  doi          = {10.1103/PhysRevB.25.4515},
}

@article{Anantram1996Current,
  title = {Current fluctuations in mesoscopic systems with {A}ndreev scattering},
  author = {Anantram, M. P. and Datta, S.},
  journal = {Phys. Rev. B},
  volume = {53},
  issue = {24},
  pages = {16390--16402},
  numpages = {0},
  year = {1996},
  month = {Jun},
  publisher = {American Physical Society},
  doi = {10.1103/PhysRevB.53.16390},
  url = {https://link.aps.org/doi/10.1103/PhysRevB.53.16390}
}

@article{Zhang2026Odd,
  author  = {Zhang, Fayuan and Li, Huaxun and Cheng, Xingkai and Fan, Yibo and Yin, Yifan and Gao, Yifan and Liu, Zhanfeng and Cui, Shengtao and Yin, Zhouyi and Zhao, Yue and Lin, Junhao and Liu, Zhengtai and Ye, Mao and Huang, Yaobo and Qiao, Shan and Xie, Wu and Miao, Ping and Wu, Hao and Liu, Junwei and Cao, Guanghan and Chen, Chaoyu},
  title   = {{Odd spin symmetry and anisotropy switching in $p$-wave magnet CeNiAsO}},
  journal = {arXiv:2605.28701},
  year    = {2026},
  url     = {https://arxiv.org/abs/2605.28701}
}

@article{Wang2026Tilted,
  author  = {Wang, Zhuo and Liu, Zheng and Zou, Shuo and Li, Hua-Xun and Hu, Jin-Xin and Qiu, Zhuolun and Wang, Ze and Gong, Jiamin and Wei, Lucheng and Luo, Kangjian and Zeng, Hai and Zhang, Meng and Dong, Chao and Xi, Chuanyin and Wang, Junfeng and Fang, Jiakun and Han, Xiaotao and Cao, Guang-Han and Li, Liang and Luo, Yongkang},
  title   = {{Tilted $p$-wave magnet candidate CeNiAsO}},
  journal = {arXiv:2608.19856},
  year    = {2026},
  url     = {https://arxiv.org/abs/2608.19856}
}

@article{wen1990topological,
  title={Topological orders in rigid states},
  author={Wen, Xiao-Gang},
  journal={Int. J. Mod. Phys. B},
  volume={4},
  number={02},
  pages={239--271},
  year={1990},
  publisher={World Scientific}
}

@article{PhysRevLett.49.405,
  title = {Quantized {H}all Conductance in a Two-Dimensional Periodic Potential},
  author = {Thouless, D. J. and Kohmoto, M. and Nightingale, M. P. and den Nijs, M.},
  journal = {Phys. Rev. Lett.},
  volume = {49},
  issue = {6},
  pages = {405--408},
  numpages = {0},
  year = {1982},
  month = {Aug},
  publisher = {American Physical Society},
  doi = {10.1103/PhysRevLett.49.405},
  url = {https://link.aps.org/doi/10.1103/PhysRevLett.49.405}
}

@article{Fu2011Topological,
  title = {Topological Crystalline Insulators},
  author = {Fu, Liang},
  journal = {Phys. Rev. Lett.},
  volume = {106},
  issue = {10},
  pages = {106802},
  numpages = {4},
  year = {2011},
  month = {Mar},
  publisher = {American Physical Society},
  doi = {10.1103/PhysRevLett.106.106802},
  url = {https://link.aps.org/doi/10.1103/PhysRevLett.106.106802}
}

@article{Senthil2015Symmetry,
  author  = {Senthil, T.},
  title   = {Symmetry-Protected Topological Phases of Quantum Matter},
  journal = {Annu. Rev. Condens. Matter Phys.},
  volume  = {6},
  pages   = {299--324},
  year    = {2015},
  doi     = {10.1146/annurev-conmatphys-031214-014740}
}

@article{Chen2012Symmetry,
  author  = {Chen, Xie and Gu, Zheng-Cheng and Liu, Zheng-Xin and Wen, Xiao-Gang},
  title   = {Symmetry-Protected Topological Orders in Interacting Bosonic Systems},
  journal = {Science},
  volume  = {338},
  number  = {6114},
  pages   = {1604--1606},
  year    = {2012},
  doi     = {10.1126/science.1227224}
}

@article{Wen1995Topological,
  author  = {Wen, Xiao-Gang},
  title   = {Topological orders and edge excitations in fractional quantum {Hall} states},
  journal = {Adv. Phys.},
  volume  = {44},
  number  = {5},
  pages   = {405--473},
  year    = {1995},
  doi     = {10.1080/00018739500101566},
  url     = {https://doi.org/10.1080/00018739500101566}
}

@incollection{Landau1965Theory,
  author    = {Landau, L. D.},
  title     = {On the Theory of Phase Transitions},
  editor    = {ter Haar, D.},
  booktitle = {Collected Papers of L. D. Landau},
  publisher = {Pergamon},
  pages     = {193--216},
  year      = {1965},
  isbn      = {978-0-08-010586-4},
  doi       = {10.1016/B978-0-08-010586-4.50034-1},
  url       = {https://doi.org/10.1016/B978-0-08-010586-4.50034-1}
}

@article{zy7s-j86r,
  title = {Unified Symmetry Classification of Magnetic Orders via Spin Space Groups: Prediction of Coplanar Even-Wave Phases},
  author = {Song, Ziyin and Qi, Ziyue and Fang, Chen and Fang, Zhong and Weng, Hongming},
  journal = {Phys. Rev. X},
  volume = {16},
  issue = {3},
  pages = {031038},
  numpages = {12},
  year = {2026},
  month = {Aug},
  publisher = {American Physical Society},
  doi = {10.1103/zy7s-j86r},
  url = {https://link.aps.org/doi/10.1103/zy7s-j86r}
}

@article{LiborSAv,
	author = {Libor \v{S}mejkal  and Rafael Gonz\'{a}lez-Hern\'{a}ndez  and T. Jungwirth  and J. Sinova },
	title = {Crystal time-reversal symmetry breaking and spontaneous {H}all effect in collinear antiferromagnets},
	journal = {Sci. Adv.},
	volume = {6},
	number = {23},
	pages = {eaaz8809},
	year = {2020},
	doi = {10.1126/sciadv.aaz8809},
	URL = {https://www.science.org/doi/abs/10.1126/sciadv.aaz8809},
}

@article{Bai2024,
  author = {Ling Bai and Wanxiang Feng and Siyuan Liu and Libor \v{S}mejkal and Yuriy Mokrousov and Yugui Yao},
  title = {Altermagnetism: Exploring New Frontiers in Magnetism and Spintronics},
  journal = {Adv. Funct. Mater.},
  volume = {34},
  number = {2409327},
  year = {2024},
  doi = {10.1002/adfm.202409327},
  url = {https://doi.org/10.1002/adfm.202409327}
}

@Article{Song2025,
author={Song, Cheng
and Bai, Hua
and Zhou, Zhiyuan
and Han, Lei
and Reichlova, Helena
and Dil, J. Hugo
and Liu, Junwei
and Chen, Xianzhe
and Pan, Feng},
title={Altermagnets as a new class of functional materials},
journal={Nat. Rev. Mater.},
year={2025},
month={Jun},
day={01},
volume={10},
number={6},
pages={473-485},
issn={2058-8437},
doi={10.1038/s41578-025-00779-1},
url={https://doi.org/10.1038/s41578-025-00779-1}
}

@article{Hirohata2023Antiferromagnetic,
  author  = {Hirohata, Atsufumi and Lloyd, David C. and Kubota, Takahide and Seki, Takeshi and Takanashi, Koki and Sukegawa, Hiroaki and Wen, Zhenchao and Mitani, Seiji and Koizumi, Hiroki},
  title   = {{Antiferromagnetic films and their applications}},
  journal = {IEEE Access},
  volume  = {11},
  pages   = {117443--117459},
  year    = {2023},
  doi     = {10.1109/ACCESS.2023.3326448}
}

@article{Brando2016Metallic,
  title = {Metallic quantum ferromagnets},
  author = {Brando, M. and Belitz, D. and Grosche, F. M. and Kirkpatrick, T. R.},
  journal = {Rev. Mod. Phys.},
  volume = {88},
  issue = {2},
  pages = {025006},
  numpages = {71},
  year = {2016},
  month = {May},
  publisher = {American Physical Society},
  doi = {10.1103/RevModPhys.88.025006},
  url = {https://link.aps.org/doi/10.1103/RevModPhys.88.025006}
}

@article{Huang2020Recent,
  author  = {Huang, Pu and Zhang, Peng and Xu, Shaogang and Wang, Huide and Zhang, Xiuwen and Zhang, Han},
  title   = {{Recent advances in two-dimensional ferromagnetism: materials synthesis, physical properties and device applications}},
  journal = {Nanoscale},
  volume  = {12},
  pages   = {2309--2327},
  year    = {2020},
  doi     = {10.1039/C9NR08890C}
}

@article{Feng2022Anomalous,
  author  = {Feng, Zexin and Zhou, Xiaorong and {\v{S}}mejkal, Libor and Wu, Lei and Zhu, Zengwei and Guo, Huixin and Gonz{\'a}lez-Hern{\'a}ndez, Rafael and Wang, Xiaoning and Yan, Han and Qin, Peixin and Zhang, Xin and Wu, Haojiang and Chen, Hongyu and Meng, Ziang and Liu, Li and Xia, Zhengcai and Sinova, Jairo and Jungwirth, Tom{\'a}{\v{s}} and Liu, Zhiqi},
  title   = {An anomalous {Hall} effect in altermagnetic ruthenium dioxide},
  journal = {Nat. Electron.},
  volume  = {5},
  number  = {11},
  pages   = {735--743},
  year    = {2022},
  doi     = {10.1038/s41928-022-00866-z},
  url     = {https://doi.org/10.1038/s41928-022-00866-z}
}

@article{Bai2022Observation,
  author  = {Bai, H. and Han, L. and Feng, X. Y. and Zhou, Y. J. and Su, R. X. and Wang, Q. and Liao, L. Y. and Zhu, W. X. and Chen, X. Z. and Pan, F. and Fan, X. L. and Song, C.},
  title   = {Observation of Spin Splitting Torque in a Collinear Antiferromagnet {RuO$_2$}},
  journal = {Phys. Rev. Lett.},
  volume  = {128},
  number  = {19},
  pages   = {197202},
  year    = {2022},
  doi     = {10.1103/PhysRevLett.128.197202},
  url     = {https://doi.org/10.1103/PhysRevLett.128.197202}
}

@article{Karube2022Observation,
  author  = {Karube, Shutaro and Tanaka, Takahiro and Sugawara, Daichi and Kadoguchi, Naohiro and Kohda, Makoto and Nitta, Junsaku},
  title   = {Observation of Spin-Splitter Torque in Collinear Antiferromagnetic {RuO$_2$}},
  journal = {Phys. Rev. Lett.},
  volume  = {129},
  number  = {13},
  pages   = {137201},
  year    = {2022},
  doi     = {10.1103/PhysRevLett.129.137201},
  url     = {https://doi.org/10.1103/PhysRevLett.129.137201}
}

@article{Gonzalez2021Efficient,
  author  = {Gonz{\'a}lez-Hern{\'a}ndez, Rafael and {\v{S}}mejkal, Libor and V{\'y}born{\'y}, Karel and Yahagi, Yuta and Sinova, Jairo and Jungwirth, Tom{\'a}{\v{s}} and {\v{Z}}elezn{\'y}, Jakub},
  title   = {Efficient Electrical Spin Splitter Based on Nonrelativistic Collinear Antiferromagnetism},
  journal = {Phys. Rev. Lett.},
  volume  = {126},
  number  = {12},
  pages   = {127701},
  year    = {2021},
  doi     = {10.1103/PhysRevLett.126.127701},
  url     = {https://doi.org/10.1103/PhysRevLett.126.127701}
}

@article{Chen2025Spin,
  author  = {Chen, Hongyu and Wang, Zi-An and Qin, Peixin and Meng, Ziang and Zhou, Xiaorong and Wang, Xiaoning and Liu, Li and Zhao, Guojian and Duan, Zhiyuan and Zhang, Tianli and Liu, Jinghua and Shao, Ding-Fu and Jiang, Chengbao and Liu, Zhiqi},
  title   = {Spin-Splitting Magnetoresistance in Altermagnetic {RuO$_2$} Thin Films},
  journal = {Adv. Mater.},
  volume  = {37},
  number  = {34},
  pages   = {2507764},
  year    = {2025},
  doi     = {10.1002/adma.202507764},
  url     = {https://doi.org/10.1002/adma.202507764}
}

@article{luo2026unconventionalmagnetismsymmetryclassification,
      title={Unconventional Magnetism: Symmetry Classification, Hybrid-parity and Unconstrained-parity Classes}, 
      author={Xun-Jiang Luo and Dan Li and Rui-Chun Xiao and Ding-Fu Shao and Lei Li and Mingliang Tian and Yugui Yao},
      year={2026},
      journal={arXiv:2605.21336},
      url={https://arxiv.org/abs/2605.21336}, 
}

@article{dnr2-gv31,
  title = {Hyperspin Altermagnets},
  author = {Ma, Hai-Yang and Li, Yuanchang and Xu, Hu and Zhang, Shengbai and Jia, Jin-Feng},
  journal = {Phys. Rev. Lett.},
  volume = {137},
  issue = {11},
  pages = {116704},
  numpages = {6},
  year = {2026},
  month = {Sep},
  publisher = {American Physical Society},
  doi = {10.1103/dnr2-gv31},
  url = {https://link.aps.org/doi/10.1103/dnr2-gv31}
}

@article{Yuan2026Time,
  author  = {Yuan, Ze-Yong and Liu, Jun-Feng and Fu, Pei-Hao and Wang, Jun},
  title   = {{Time reversal preserved spin valve and spin transistor based on unconventional $p$-wave magnets}},
  journal = {Front. Phys.},
  volume  = {21},
  pages   = {085207},
  year    = {2026},
  doi     = {10.15302/frontphys.2026.085207}
}

@article{fu2026universaltransversediodeeffects,
      title={Universal transverse diode effects in superconducting unconventional magnet hybrids}, 
      author={Pei-Hao Fu and Luca Chirolli and Jorge Cayao},
      year={2026},
      journal={arXiv:2609.12523},
      url={https://arxiv.org/abs/2609.12523}, 
}

@article{fu2026perfectspinnonreciprocitygated,
      title={Perfect spin nonreciprocity in gated superconducting altermagnetic heterostructures}, 
      author={Pei-Hao Fu and Jun-Feng Liu and Luca Chirolli and Jorge Cayao},
      year={2026},
      journal={arXiv:2604.20312},
      url={https://arxiv.org/abs/2604.20312}, 
}

@article{bf1n-sxdl,
  title = {$d$-Wave Flat {F}ermi Surface in Altermagnets Enables Maximum Charge-to-Spin Conversion},
  author = {Lai, Junwen and Yu, Tianye and Liu, Peitao and Liu, Long and Xing, Guozhong and Chen, Xing-Qiu and Sun, Yan},
  journal = {Phys. Rev. Lett.},
  volume = {135},
  issue = {25},
  pages = {256702},
  numpages = {7},
  year = {2025},
  month = {Dec},
  publisher = {American Physical Society},
  doi = {10.1103/bf1n-sxdl},
  url = {https://link.aps.org/doi/10.1103/bf1n-sxdl}
}

@article{Yang2026Altermagnetic,
  author  = {Yang, Xingyue and Fang, Shibo and Yang, Zongmeng and Ho, Pin and Lu, Jing and Ang, Yee Sin},
  title   = {Altermagnetic Flatband-Driven {F}ermi Surface Geometry for Giant Tunneling Magnetoresistance},
  journal = {Adv. Funct. Mater.},
  volume  = {36},
  pages   = {e31921},
  year    = {2026},
  doi     = {10.1002/adfm.202531921}
}

@article{Shen2026Room,
  author  = {Shen, Kaiwen and Hembeck, Nicoly and Campos, Warlley H. and Dong, Jianting and Li, Bin and Li, Yuhang and Wang, Gui and Priessnitz, Jan and Gao, Yifan and Wei, Yingfen and Jiang, Hao and Zhang, Xumeng and Wang, Ming and Zhang, Jia and Shi, Wu and Liu, Qi and {\v{S}}mejkal, Libor and Chen, Xianzhe and Liu, Ming},
  title   = {{Room-temperature ferroelectric $p$-wave magnet}},
  journal = {arXiv:2610.12892},
  year    = {2026},
  url     = {https://arxiv.org/abs/2610.12892}
}

@article{
chen2026altermagnetsenablegateswitchablehelical,
      title={Altermagnets Enable Gate-Switchable Helical and Chiral Topological Transport with Spin-Valley-Momentum-Locked Dual Protection}, 
      author={Xianzhang Chen and Jiayong Zhang and Bowen Hao and Jiahui Qian and Ziye Zhu and Igor Zutic and Zhenyu Zhang and Tong Zhou},
      year={2026},
      journal={arXiv:2603.06487},
      url={https://arxiv.org/abs/2603.06487}, 
}

@article{hadjipaschalis2026collinearaltermagnetism3dchiral,
      title={Collinear altermagnetism for {3D} chiral higher-order topological insulators}, 
      author={Andreas Hadjipaschalis and Jennifer Cano},
      year={2026},
      journal={arXiv:2608.27552},
      url={https://arxiv.org/abs/2608.27552}, 
}

@article{Li2023Majorana,
  author  = {Li, Yu-Xuan and Liu, Cheng-Cheng},
  title   = {Majorana corner modes and tunable patterns in an altermagnet heterostructure},
  journal = {Phys. Rev. B},
  volume  = {108},
  number  = {20},
  pages   = {205410},
  year    = {2023},
  doi     = {10.1103/PhysRevB.108.205410},
  url     = {https://doi.org/10.1103/PhysRevB.108.205410}
}

@article{Li2024Creation,
  author  = {Li, Yu-Xuan and Liu, Yichen and Liu, Cheng-Cheng},
  title   = {Creation and manipulation of higher-order topological states by altermagnets},
  journal = {Phys. Rev. B},
  volume  = {109},
  number  = {20},
  pages   = {L201109},
  year    = {2024},
  doi     = {10.1103/PhysRevB.109.L201109},
  url     = {https://doi.org/10.1103/PhysRevB.109.L201109}
}

@article{Li2024Realizing,
  author  = {Li, Yu-Xuan},
  title   = {Realizing tunable higher-order topological superconductors with altermagnets},
  journal = {Phys. Rev. B},
  volume  = {109},
  number  = {22},
  pages   = {224502},
  year    = {2024},
  doi     = {10.1103/PhysRevB.109.224502},
  url     = {https://doi.org/10.1103/PhysRevB.109.224502}
}

@article{Zhu2024Field,
  author  = {Zhu, Di and Liu, Dongling and Zhuang, Zheng-Yang and Wu, Zhigang and Yan, Zhongbo},
  title   = {Field-sensitive dislocation bound states in two-dimensional $d$-wave altermagnets},
  journal = {Phys. Rev. B},
  volume  = {110},
  number  = {16},
  pages   = {165141},
  year    = {2024},
  doi     = {10.1103/PhysRevB.110.165141},
  url     = {https://doi.org/10.1103/PhysRevB.110.165141}
}

@article{Ezawa2024Detecting,
  author  = {Ezawa, Motohiko},
  title   = {Detecting the {N\'eel} vector of altermagnet by attaching a topological insulator and crystalline valley-edge insulator},
  journal = {Phys. Rev. B},
  volume  = {109},
  number  = {24},
  pages   = {245306},
  year    = {2024},
  doi     = {10.1103/PhysRevB.109.245306},
  url     = {https://doi.org/10.1103/PhysRevB.109.245306}
}

@article{Li2025Altermagnetism,
  author  = {Li, Zhengtian and Li, Zeyu and Qiao, Zhenhua},
  title   = {Altermagnetism-induced topological phase transitions in the {Kane-Mele} model},
  journal = {Phys. Rev. B},
  volume  = {111},
  number  = {15},
  pages   = {155303},
  year    = {2025},
  doi     = {10.1103/PhysRevB.111.155303},
  url     = {https://doi.org/10.1103/PhysRevB.111.155303}
}

@article{Chatterjee2025Interplay,
  author  = {Chatterjee, Pritam and Juri{\v{c}}i{\'c}, Vladimir},
  title   = {Interplay between altermagnetism and topological superconductivity on an unconventional superconducting platform},
  journal = {Phys. Rev. B},
  volume  = {112},
  number  = {5},
  pages   = {054503},
  year    = {2025},
  doi     = {10.1103/4318-ttvf},
  url     = {https://doi.org/10.1103/4318-ttvf}
}

@article{Subhadarshini2025Engineering,
  author  = {Subhadarshini, Minakshi and Mishra, Archana and Saha, Arijit},
  title   = {Engineering a second-order topological superconductor hosting tunable {Majorana} corner modes in a magnet/$d$-wave superconductor hybrid platform},
  journal = {Phys. Rev. B},
  volume  = {112},
  number  = {12},
  pages   = {125426},
  year    = {2025},
  doi     = {10.1103/npn5-g9kp},
  url     = {https://doi.org/10.1103/npn5-g9kp}
}

@article{Mondal2025Distinguishing,
  author  = {Mondal, Debashish and Pal, Amartya and Saha, Arijit and Nag, Tanay},
  title   = {Distinguishing between topological {Majorana} and trivial zero modes via transport and shot noise study in an altermagnet heterostructure},
  journal = {Phys. Rev. B},
  volume  = {111},
  number  = {12},
  pages   = {L121401},
  year    = {2025},
  doi     = {10.1103/PhysRevB.111.L121401},
  url     = {https://doi.org/10.1103/PhysRevB.111.L121401}
}

@article{Hadjipaschalis2025Majoranas,
  author  = {Hadjipaschalis, Andreas and Ghorashi, Sayed Ali Akbar and Cano, Jennifer},
  title   = {Majoranas with a twist: Tunable {Majorana} zero modes in altermagnetic heterostructures},
  journal = {Phys. Rev. B},
  volume  = {112},
  number  = {21},
  pages   = {214430},
  year    = {2025},
  doi     = {10.1103/p79l-rty6},
  url     = {https://doi.org/10.1103/p79l-rty6}
}

@article{Subhadarshini2026Current,
  author  = {Subhadarshini, Minakshi and Pal, Amartya and Saha, Arijit},
  title   = {Current switching behavior mediated via hinge modes in higher-order topological phases using altermagnets},
  journal = {Phys. Rev. B},
  volume  = {113},
  number  = {19},
  pages   = {195421},
  year    = {2026},
  doi     = {10.1103/g1wx-v888},
  url     = {https://doi.org/10.1103/g1wx-v888}
}

@article{Huo2026Altermagnetism,
  author  = {Huo, Xingmin and Zhu, Xingchuan and Li, Chang-An and Feng, Shiping and Zhang, Song-Bo and Yang, Shengyuan A. and Guo, Huaiming},
  title   = {Altermagnetism and its induced higher-order topology on the {Lieb} lattice},
  journal = {Phys. Rev. B},
  volume  = {113},
  number  = {2},
  pages   = {024420},
  year    = {2026},
  doi     = {10.1103/9wcm-pmr2},
  url     = {https://doi.org/10.1103/9wcm-pmr2}
}

@article{linder_odd-frequency_2019,
  title     = {Odd-frequency superconductivity},
  author    = {Linder, Jacob and Balatsky, Alexander V.},
  journal   = {Rev. Mod. Phys.},
  volume    = {91},
  issue     = {4},
  pages     = {045005},
  numpages  = {56},
  year      = {2019},
  month     = {Dec},
  publisher = {American Physical Society},
  doi       = {10.1103/RevModPhys.91.045005},
  url       = {https://link.aps.org/doi/10.1103/RevModPhys.91.045005}
}

@article{JPSJ.81.011013,
  author  = {Tanaka ,Yukio and Sato ,Masatoshi and Nagaosa ,Naoto},
  title   = {Symmetry and Topology in Superconductors - Odd-Frequency Pairing and Edge States},
  journal = {J. Phys. Soc. Jpn.},
  volume  = {81},
  number  = {1},
  pages   = {011013},
  year    = {2012},
  doi     = {10.1143/JPSJ.81.011013},
  url     = {https://doi.org/10.1143/JPSJ.81.011013}
}

@article{Cayao2020,
  author  = {Cayao, Jorge
             and Triola, Christopher
             and Black-Schaffer, Annica M.},
  title   = {Odd-frequency superconducting pairing in one-dimensional systems},
  journal = {Eur. Phys. J.: Spec. Top.},
  year    = {2020},
  month   = {Feb},
  day     = {01},
  volume  = {229},
  number  = {4},
  pages   = {545-575},
  issn    = {1951-6401},
  doi     = {10.1140/epjst/e2019-900168-0},
  url     = {https://doi.org/10.1140/epjst/e2019-900168-0}
}

@article{Fukaya2026Pwave,
  author  = {Fukaya, Yuri and Yada, Keiji and Tanaka, Yukio},
  title   = {$p$-wave superconductivity and {J}osephson current in $p$-wave unconventional magnet/$s$-wave superconductor hybrid systems},
  journal = {Phys. Rev. B},
  volume  = {114},
  number  = {1},
  pages   = {014503},
  year    = {2026},
  doi     = {10.1103/2gh7-y6w5},
  url     = {https://doi.org/10.1103/2gh7-y6w5}
}

@article{Sukhachov2025Coexistence,
  author  = {Sukhachov, Pavlo and Giil, Hans Gl{\o}ckner and Brekke, Bj{\o}rnulf and Linder, Jacob},
  title   = {Coexistence of $p$-wave magnetism and superconductivity},
  journal = {Phys. Rev. B},
  volume  = {111},
  number  = {22},
  pages   = {L220403},
  year    = {2025},
  doi     = {10.1103/PhysRevB.111.L220403},
  url     = {https://doi.org/10.1103/PhysRevB.111.L220403}
}

@article{Soori2025Crossed,
  author  = {Soori, Abhiram},
  title   = {Crossed {A}ndreev reflection in collinear $p$-wave magnet/triplet superconductor junctions},
  journal = {Phys. Rev. B},
  volume  = {111},
  number  = {16},
  pages   = {165413},
  year    = {2025},
  doi     = {10.1103/PhysRevB.111.165413},
  url     = {https://doi.org/10.1103/PhysRevB.111.165413}
}

@article{Pal2026Emergent,
  author  = {Pal, Amartya and Dutta, Paramita and Saha, Arijit},
  title   = {{Emergent superconducting phases in unconventional $p$-wave magnets: Topological superconductivity, Bogoliubov Fermi surfaces and superconducting diode effect}},
  journal = {arXiv:2603.03221},
  year    = {2026},
  url     = {https://arxiv.org/abs/2603.03221}
}

@article{Nagae2025Flat,
  author  = {Nagae, Yutaro and Katayama, Leo and Ikegaya, Satoshi},
  title   = {Flat-band zero-energy states and anomalous proximity effects in $p$-wave magnet--superconductor hybrid systems},
  journal = {Phys. Rev. B},
  volume  = {111},
  number  = {17},
  pages   = {174519},
  year    = {2025},
  doi     = {10.1103/PhysRevB.111.174519},
  url     = {https://doi.org/10.1103/PhysRevB.111.174519}
}

@article{Luo2026Hidden,
  author  = {Luo, Xun-Jiang and Sun, Zi-Ting and Feng, Xilin and Tian, Mingliang and Law, K. T.},
  title   = {Hidden {Z}eeman Field in Odd-Parity Magnets: An Ideal Platform for Topological Superconductivity},
  journal = {Phys. Rev. Lett.},
  volume  = {137},
  number  = {13},
  pages   = {136003},
  year    = {2026},
  doi     = {10.1103/j9m4-386b},
  url     = {https://doi.org/10.1103/j9m4-386b}
}

@article{Das2026Hierarchy,
  author  = {Das, Koushik R. and Saha, Arijit},
  title   = {Hierarchy of topological superconductivity generated via heterostructures of unconventional $p$-wave magnets},
  journal = {arXiv:2609.03907},
  year    = {2026},
  url     = {https://arxiv.org/abs/2609.03907}
}

@article{Khodas2026Nonrelativistic,
  author  = {Khodas, Maxim and {\v{S}}mejkal, Libor and Mazin, I. I.},
  title   = {Nonrelativistic Ising superconductivity in $p$-wave magnets},
  journal = {Phys. Rev. B},
  volume  = {114},
  number  = {8},
  pages   = {L080505},
  year    = {2026},
  doi     = {10.1103/p21c-rtv7},
  url     = {https://doi.org/10.1103/p21c-rtv7}
}

@article{Yang2026Perfect,
  author  = {Yang, Zhe and Niu, Zhi Ping and Liu, Xin},
  title   = {Perfect spin Josephson diode effect in unconventional $p$-wave magnet},
  journal = {Europhys. Lett.},
  volume  = {153},
  number  = {5},
  pages   = {56001},
  year    = {2026},
  doi     = {10.1209/0295-5075/ae488f},
  url     = {https://doi.org/10.1209/0295-5075/ae488f}
}

@article{Sun2025Pseudo,
  author  = {Sun, Zi-Ting and Feng, Xilin and Xie, Ying-Ming and Zhou, Benjamin T. and Hu, Jin-Xin and Law, K. T.},
  title   = {Pseudo-{I}sing superconductivity induced by $p$-wave magnetism},
  journal = {Phys. Rev. B},
  volume  = {112},
  number  = {21},
  pages   = {214504},
  year    = {2025},
  doi     = {10.1103/cm1l-1rsh},
  url     = {https://doi.org/10.1103/cm1l-1rsh}
}

@article{Kokkeler2025Quantum,
  author  = {Kokkeler, Tim and Tokatly, Ilya and Bergeret, F. Sebastian},
  title   = {Quantum transport theory for unconventional magnets: Interplay of altermagnetism and $p$-wave magnetism with superconductivity},
  journal = {SciPost Phys.},
  volume  = {18},
  number  = {6},
  pages   = {178},
  year    = {2025},
  doi     = {10.21468/SciPostPhys.18.6.178},
  url     = {https://doi.org/10.21468/SciPostPhys.18.6.178}
}

@article{Maeda2024Theory,
  author  = {Maeda, Kazuki and Lu, Bo and Yada, Keiji and Tanaka, Yukio},
  title   = {Theory of Tunneling Spectroscopy in Unconventional $p$-Wave Magnet-Superconductor Hybrid Structures},
  journal = {J. Phys. Soc. Jpn.},
  volume  = {93},
  number  = {11},
  pages   = {114703},
  year    = {2024},
  doi     = {10.7566/JPSJ.93.114703},
  url     = {https://doi.org/10.7566/JPSJ.93.114703}
}

@article{Ezawa2024Topological,
  author  = {Ezawa, Motohiko},
  title   = {Topological insulators and superconductors based on $p$-wave magnets: Electrical control and detection of a domain wall},
  journal = {Phys. Rev. B},
  volume  = {110},
  number  = {16},
  pages   = {165429},
  year    = {2024},
  doi     = {10.1103/PhysRevB.110.165429},
  url     = {https://doi.org/10.1103/PhysRevB.110.165429}
}

@article{Kim2026Topological,
  author  = {Kim, Kyoung-Min and Sim, Gibaik and Park, Moon Jip},
  title   = {Topological {I}sing superconductivity in two-dimensional $p$-wave magnet},
  journal = {arXiv:2605.01686},
  year    = {2026},
  url     = {https://arxiv.org/abs/2605.01686}
}

@article{Salehi2025Transverse,
  author  = {Salehi, Morteza},
  title   = {Transverse Spin Supercurrent at $p$-wave Magnetic Josephson Junctions},
  journal = {arXiv:2507.11397},
  year    = {2025},
  url     = {https://arxiv.org/abs/2507.11397}
}

@article{Fukaya2025Tunneling,
  author  = {Fukaya, Yuri and Yada, Keiji and Tanaka, Yukio},
  title   = {Tunneling Conductance in Superconducting Junctions with $p$-wave Unconventional Magnets Breaking Time-reversal Symmetry},
  journal = {J. Supercond. Nov. Magn.},
  volume  = {38},
  number  = {6},
  pages   = {228},
  year    = {2025},
  doi     = {10.1007/s10948-025-07064-w},
  url     = {https://doi.org/10.1007/s10948-025-07064-w}
}

@article{l42w-8qrz,
  title = {Spin-polarized {A}ndreev molecules and anomalous nonlocal Josephson effects in altermagnetic junctions},
  author = {Mondal, Sayan and Cayao, Jorge},
  journal = {Phys. Rev. Res.},
  volume = {8},
  issue = {3},
  pages = {033223},
  numpages = {10},
  year = {2026},
  month = {Aug},
  publisher = {American Physical Society},
  doi = {10.1103/l42w-8qrz},
  url = {https://link.aps.org/doi/10.1103/l42w-8qrz}
}

@article{Schnyder2015Topological,
  author  = {Schnyder, Andreas P. and Brydon, Philip M. R.},
  title   = {Topological surface states in nodal superconductors},
  journal = {J. Phys.: Condens. Matter},
  volume  = {27},
  number  = {24},
  pages   = {243201},
  year    = {2015},
  doi     = {10.1088/0953-8984/27/24/243201},
  url     = {https://doi.org/10.1088/0953-8984/27/24/243201}
}

@article{Zhang2013Time,
  author  = {Zhang, Fan and Kane, C. L. and Mele, E. J.},
  title   = {Time-Reversal-Invariant Topological Superconductivity and {Majorana} {Kramers} Pairs},
  journal = {Phys. Rev. Lett.},
  volume  = {111},
  number  = {5},
  pages   = {056402},
  year    = {2013},
  doi     = {10.1103/PhysRevLett.111.056402},
  url     = {https://doi.org/10.1103/PhysRevLett.111.056402}
}

@article{Cheng2026Evidence,
  author  = {Cheng, Erjian and Yang, Yixing and Gao, Yifan and Priessnitz, Jan and Hao, Yiqing and Liu, Jieyi and Lou, Rui and Fedorov, Alexander and Yao, Mengyu and Prots, Yuri and Chen, Houke and Koban, Ralf and Shi, Xuemin and Chan, Ying-Ting and Burkhardt, Ulrich and Goodge, Berit H. and Schnelle, Walter and Hasse, Vicky and Ansari, Jaafar and Lu, Zhuocheng and Bencok, Peter and van der Laan, Gerrit and Hashimoto, Makoto and Lu, Donghui and Osiecki, Jacek and Liu, Zhanfeng and Cui, Shengtao and S{\'a}nchez-Barriga, Jaime and Rader, Oliver and Chen, Yulin and Wang, Hua and Zang, Jiadong and Noohinejad, Leila and Wu, Weida and {\v{S}}mejkal, Libor and Liu, Junwei and Liu, Zhongkai and Felser, Claudia},
  title   = {Evidence for $p$-wave magnetism in electronic band structure of metallic {EuSi}},
  journal = {Nature},
  volume  = {659},
  number  = {8142},
  pages   = {947--954},
  year    = {2026},
  doi     = {10.1038/s41586-026-11295-9},
  url     = {https://doi.org/10.1038/s41586-026-11295-9}
}

@article{PhysRevB.104.L020501,
  title = {Distinguishing trivial and topological zero-energy states in long nanowire junctions},
  author = {Cayao, Jorge and Black-Schaffer, Annica M.},
  journal = {Phys. Rev. B},
  volume = {104},
  issue = {2},
  pages = {L020501},
  numpages = {6},
  year = {2021},
  month = {Jul},
  publisher = {American Physical Society},
  doi = {10.1103/PhysRevB.104.L020501},
  url = {https://link.aps.org/doi/10.1103/PhysRevB.104.L020501}
}

@article{PhysRevB.91.024514,
  title = {{SNS} junctions in nanowires with spin-orbit coupling: Role of confinement and helicity on the subgap spectrum},
  author = {Cayao, Jorge and Prada, Elsa and San-Jose, Pablo and Aguado, Ram{\'o}n},
  journal = {Phys. Rev. B},
  volume = {91},
  issue = {2},
  pages = {024514},
  numpages = {15},
  year = {2015},
  month = {Jan},
  publisher = {American Physical Society},
  doi = {10.1103/PhysRevB.91.024514},
  url = {https://link.aps.org/doi/10.1103/PhysRevB.91.024514}
}

@article{SanJose2013Multiple,
  author  = {San-Jose, Pablo and Cayao, Jorge and Prada, Elsa and Aguado, Ram{\'o}n},
  title   = {{Multiple Andreev reflection and critical current in topological superconducting nanowire junctions}},
  journal = {New J. Phys.},
  volume  = {15},
  pages   = {075019},
  year    = {2013},
  doi     = {10.1088/1367-2630/15/7/075019}
}

@article{PhysRevB.55.5266,
  title = {Closed-form solutions to surface {G}reen's functions},
  author = {Umerski, A.},
  journal = {Phys. Rev. B},
  volume = {55},
  issue = {8},
  pages = {5266--5275},
  numpages = {0},
  year = {1997},
  month = {Feb},
  publisher = {American Physical Society},
  doi = {10.1103/PhysRevB.55.5266},
  url = {https://link.aps.org/doi/10.1103/PhysRevB.55.5266}
}

@article{PhysRevB.54.7366,
  title = {Hamiltonian approach to the transport properties of superconducting quantum point contacts},
  author = {Cuevas, J. C. and Mart{\'{\i}}n-Rodero, A. and Yeyati, A. Levy},
  journal = {Phys. Rev. B},
  volume = {54},
  issue = {10},
  pages = {7366--7379},
  numpages = {0},
  year = {1996},
  month = {Sep},
  publisher = {American Physical Society},
  doi = {10.1103/PhysRevB.54.7366},
  url = {https://link.aps.org/doi/10.1103/PhysRevB.54.7366}
}

@article{PhysRevB.111.L020507,
  title = {Implementation of a transverse {C}ooper-pair rectifier using an {N-S} junction},
  author = {Fu, Pei-Hao and Xu, Yong and Liu, Jun-Feng and Lee, Ching Hua and Ang, Yee Sin},
  journal = {Phys. Rev. B},
  volume = {111},
  issue = {2},
  pages = {L020507},
  numpages = {8},
  year = {2025},
  month = {Jan},
  publisher = {American Physical Society},
  doi = {10.1103/PhysRevB.111.L020507},
  url = {https://link.aps.org/doi/10.1103/PhysRevB.111.L020507}
}

@article{LopezSancho1985Highly,
  author  = {L{\'o}pez Sancho, M. P. and L{\'o}pez Sancho, J. M. and Rubio, J.},
  title   = {{Highly convergent schemes for the calculation of bulk and surface Green functions}},
  journal = {J. Phys. F: Met. Phys.},
  volume  = {15},
  pages   = {851--858},
  year    = {1985},
  doi     = {10.1088/0305-4608/15/4/009}
}

@article{Anantram2008Modeling,
  author  = {Anantram, M. P. and Lundstrom, M. S. and Nikonov, D. E.},
  title   = {{Modeling of Nanoscale Devices}},
  journal = {Proc. IEEE},
  volume  = {96},
  pages   = {1511--1550},
  year    = {2008},
  doi     = {10.1109/JPROC.2008.927355}
}

@article{Hirohata2020Review,
  author  = {A. Hirohata and K. Yamada and Y. Nakatani and L. Prejbeanu and B. Di{\'e}ny and P. Pirro and B. Hillebrands},
  title   = {Review on spintronics: Principles and device applications},
  journal = {J. Magn. Magn. Mater.},
  volume  = {509},
  pages   = {166711},
  year    = {2020},
  doi     = {10.1016/j.jmmm.2020.166711}
}

@article{DalDin2024Antiferromagnetic,
  author  = {A. Dal Din and O. J. Amin and P. Wadley and K. W. Edmonds},
  title   = {Antiferromagnetic spintronics and beyond},
  journal = {npj Spintronics},
  volume  = {2},
  pages   = {25},
  year    = {2024},
  doi     = {10.1038/s44306-024-00029-0}
}

@article{PhysRevB.92.035153,
  title = {Superconductivity in {W}eyl metals},
  author = {Bednik, G. and Zyuzin, A. A. and Burkov, A. A.},
  journal = {Phys. Rev. B},
  volume = {92},
  issue = {3},
  pages = {035153},
  numpages = {9},
  year = {2015},
  month = {Jul},
  publisher = {American Physical Society},
  doi = {10.1103/PhysRevB.92.035153},
  url = {https://link.aps.org/doi/10.1103/PhysRevB.92.035153}
}

@article{PhysRevLett.113.046401,
  title = {Dirac and {W}eyl Superconductors in Three Dimensions},
  author = {Yang, Shengyuan A. and Pan, Hui and Zhang, Fan},
  journal = {Phys. Rev. Lett.},
  volume = {113},
  issue = {4},
  pages = {046401},
  numpages = {5},
  year = {2014},
  month = {Jul},
  publisher = {American Physical Society},
  doi = {10.1103/PhysRevLett.113.046401},
  url = {https://link.aps.org/doi/10.1103/PhysRevLett.113.046401}
}

@article{PhysRevB.86.220506,
  title = {Splitting of the zero-bias conductance peak as smoking gun evidence for the existence of the {M}ajorana mode in a superconductor-semiconductor nanowire},
  author = {Das Sarma, S. and Sau, Jay D. and Stanescu, Tudor D.},
  journal = {Phys. Rev. B},
  volume = {86},
  issue = {22},
  pages = {220506(R)},
  numpages = {5},
  year = {2012},
  month = {Dec},
  publisher = {American Physical Society},
  doi = {10.1103/PhysRevB.86.220506},
  url = {https://link.aps.org/doi/10.1103/PhysRevB.86.220506}
}

@article{PhysRevLett.101.120403,
  title = {Splitting of a {C}ooper Pair by a Pair of {M}ajorana Bound States},
  author = {Nilsson, Johan and Akhmerov, A. R. and Beenakker, C. W. J.},
  journal = {Phys. Rev. Lett.},
  volume = {101},
  issue = {12},
  pages = {120403},
  numpages = {4},
  year = {2008},
  month = {Sep},
  publisher = {American Physical Society},
  doi = {10.1103/PhysRevLett.101.120403},
  url = {https://link.aps.org/doi/10.1103/PhysRevLett.101.120403}
}

@article{PhysRevB.88.060504,
  title = {Majorana flat bands and unidirectional {M}ajorana edge states in gapless topological superconductors},
  author = {Wong, Chris L. M. and Liu, Jie and Law, K. T. and Lee, Patrick A.},
  journal = {Phys. Rev. B},
  volume = {88},
  issue = {6},
  pages = {060504(R)},
  numpages = {5},
  year = {2013},
  month = {Aug},
  publisher = {American Physical Society},
  doi = {10.1103/PhysRevB.88.060504},
  url = {https://link.aps.org/doi/10.1103/PhysRevB.88.060504}
}

@article{PhysRevB.95.134507,
  title = {{Majorana flat bands, chiral Majorana edge states, and unidirectional Majorana edge states in noncentrosymmetric superconductors}},
  author = {Daido, Akito and Yanase, Youichi},
  journal = {Phys. Rev. B},
  volume = {95},
  issue = {13},
  pages = {134507},
  numpages = {11},
  year = {2017},
  month = {Apr},
  publisher = {American Physical Society},
  doi = {10.1103/PhysRevB.95.134507},
  url = {https://link.aps.org/doi/10.1103/PhysRevB.95.134507}
}

@article{PhysRevB.94.054519,
  title = {Paramagnetically induced gapful topological superconductors},
  author = {Daido, Akito and Yanase, Youichi},
  journal = {Phys. Rev. B},
  volume = {94},
  issue = {5},
  pages = {054519},
  numpages = {20},
  year = {2016},
  month = {Aug},
  publisher = {American Physical Society},
  doi = {10.1103/PhysRevB.94.054519},
  url = {https://link.aps.org/doi/10.1103/PhysRevB.94.054519}
}

@article{PhysRevB.83.224511,
  title = {{Topology of Andreev bound states with flat dispersion}},
  author = {Sato, Masatoshi and Tanaka, Yukio and Yada, Keiji and Yokoyama, Takehito},
  journal = {Phys. Rev. B},
  volume = {83},
  issue = {22},
  pages = {224511},
  numpages = {22},
  year = {2011},
  month = {Jun},
  publisher = {American Physical Society},
  doi = {10.1103/PhysRevB.83.224511},
  url = {https://link.aps.org/doi/10.1103/PhysRevB.83.224511}
}

@article{PhysRevResearch.4.L022051,
  title = {{Flat-band Majorana bound states in topological Josephson junctions}},
  author = {Oshima, Daisuke and Ikegaya, Satoshi and Schnyder, Andreas P. and Tanaka, Yukio},
  journal = {Phys. Rev. Res.},
  volume = {4},
  issue = {2},
  pages = {L022051},
  numpages = {9},
  year = {2022},
  month = {May},
  publisher = {American Physical Society},
  doi = {10.1103/PhysRevResearch.4.L022051},
  url = {https://link.aps.org/doi/10.1103/PhysRevResearch.4.L022051}
}

@article{hdrv-l7kl,
  title = {{$p$-wave magnetism and gate-tunable Edelstein response in van der Waals heterostructures}},
  author = {Kim, Hanbyul and Bark, Chan Bin and Pak, Seik and Sim, GiBaik and Park, Moon Jip},
  journal = {Phys. Rev. B},
  volume = {114},
  issue = {7},
  pages = {074427},
  numpages = {8},
  year = {2026},
  month = {Aug},
  publisher = {American Physical Society},
  doi = {10.1103/hdrv-l7kl},
  url = {https://link.aps.org/doi/10.1103/hdrv-l7kl}
}

@article{PhysRevB.110.205114,
  title = {{Impurity-induced Friedel oscillations in altermagnets and $p$-wave magnets}},
  author = {Sukhachov, Pavlo and Linder, Jacob},
  journal = {Phys. Rev. B},
  volume = {110},
  issue = {20},
  pages = {205114},
  numpages = {16},
  year = {2024},
  month = {Nov},
  publisher = {American Physical Society},
  doi = {10.1103/PhysRevB.110.205114},
  url = {https://link.aps.org/doi/10.1103/PhysRevB.110.205114}
}

@article{vsqp-719z,
  title = {{$p$-wave magnet driven field-free Josephson diode effect}},
  author = {Sharma, Lovy and Ghimire, Bimal and Thakurathi, Manisha},
  journal = {Phys. Rev. B},
  volume = {114},
  issue = {20},
  pages = {204510},
  numpages = {14},
  year = {2026},
  month = {Oct},
  publisher = {American Physical Society},
  doi = {10.1103/vsqp-719z},
  url = {https://link.aps.org/doi/10.1103/vsqp-719z}
}

@article{bai2026timereversaloddtransportoddparitymagnets,
      title={Time-reversal-odd Transport in Odd-Parity Magnets}, 
      author={Ling Bai and Si Li and Libor {\v{S}}mejkal and Yugui Yao and Wanxiang Feng},
      year={2026},
      journal={arXiv:2609.25919},
      url={https://arxiv.org/abs/2609.25919}, 
}

@article
{luo2026symmetryconditionmechanismanomalous,
      title={Symmetry Condition and Mechanism for the Anomalous {H}all Effect in Odd-Parity Magnets}, 
      author={Xun-Jiang Luo and Su-Qi Zhang and Yi-Dong Liu and Yong-Ting Shi and Ding-Fu Shao and Mingliang Tian},
      year={2026},
      journal={arXiv:2610.16247},
      url={https://arxiv.org/abs/2610.16247}, 
}

@article
{liu2026nonrelativisticspinorbitcouplingeffectsoddparity,
      title={Nonrelativistic Spin-Orbit-Coupling Effects in Odd-Parity Coplanar Magnets}, 
      author={Dongling Liu and Zheng-Yang Zhuang and Di Zhu and Zhigang Wu and Zhongbo Yan},
      year={2026},
      journal={arXiv:2606.23806},
      url={https://arxiv.org/abs/2606.23806}, 
}

@article{Gobel2026Exact,
  author  = {G{\"o}bel, B{\"o}rge and Saunderson, Tom G. and Opfermann, Freia and Schimpf, Lennart and {\c{S}}a{\c{s}}{\i}o{\u{g}}lu, Ersoy and Lounis, Samir},
  title   = {{Exact theory of chirality-dependent $p$-wave magnetism and Edelstein effect in spin spirals}},
  journal = {arXiv:2607.20094},
  year    = {2026},
  url     = {https://arxiv.org/abs/2607.20094}
}

@article{priessnitz2026ferroelectricpwavemagnets,
      title={Ferroelectric $p$-wave magnets}, 
      author={Jan Priessnitz and Anna Birk Hellenes and Riccardo Comin and Libor {\v{S}}mejkal},
      year={2026},
      journal = {arXiv:2603.19107},
      url={https://arxiv.org/abs/2603.19107}, 
}

@article{twhh-gfyc,
  title = {Tunneling spin {H}all effect induced by unconventional $p$-wave magnetism},
  author = {Zeng, W.},
  journal = {Phys. Rev. B},
  volume = {112},
  issue = {14},
  pages = {144516},
  numpages = {10},
  year = {2025},
  month = {Oct},
  publisher = {American Physical Society},
  doi = {10.1103/twhh-gfyc},
  url = {https://link.aps.org/doi/10.1103/twhh-gfyc}
}

@article{Chakraborty2025Highly,
  author  = {Chakraborty, Atasi and Birk Hellenes, Anna and Jaeschke-Ubiergo, Rodrigo and Jungwirth, Tom{\'a}s and {\v{S}}mejkal, Libor and Sinova, Jairo},
  title   = {{Highly efficient non-relativistic Edelstein effect in nodal $p$-wave magnets}},
  journal = {Nat. Commun.},
  volume  = {16},
  pages   = {7270},
  year    = {2025},
  doi     = {10.1038/s41467-025-62516-0}
}

@article{Sivianes2025Optical,
  author  = {Sivianes, Javier and Santos, Flaviano Jos{\'e} dos and Iba{\~n}ez-Azpiroz, Julen},
  title   = {{Optical Signatures of Spin Symmetries in Unconventional Magnets}},
  journal = {Phys. Rev. Lett.},
  volume  = {134},
  pages   = {196907},
  year    = {2025},
  doi     = {10.1103/PhysRevLett.134.196907}
}

@article{Ma2021Multifunctional,
  author  = {Ma, Hai-Yang and Hu, Mengli and Li, Nana and Liu, Jianpeng and Yao, Wang and Jia, Jin-Feng and Liu, Junwei},
  title   = {{Multifunctional antiferromagnetic materials with giant piezomagnetism and noncollinear spin current}},
  journal = {Nat. Commun.},
  volume  = {12},
  pages   = {2846},
  year    = {2021},
  doi     = {10.1038/s41467-021-23127-7}
}

@Article{fu2025light,
	title={{Light-induced {F}loquet spin-triplet Cooper pairs in unconventional magnets}},
	author={Pei-Hao Fu and Sayan Mondal and Jun-Feng Liu and Jorge Cayao},
	journal={SciPost Phys.},
	volume={20},
	pages={059},
	year={2026},
	publisher={SciPost},
	doi={10.21468/SciPostPhys.20.2.059},
	url={https://scipost.org/10.21468/SciPostPhys.20.2.059},
}

@article{fu2025floquet,
	title = {Floquet Engineering Spin Triplet States in Unconventional Magnets},
	author = {Fu, Pei-Hao and Mondal, Sayan and Liu, Jun-Feng and Tanaka, Yukio and Cayao, Jorge},
	journal = {Phys. Rev. Lett.},
	volume = {136},
	issue = {6},
	pages = {066703},
	numpages = {11},
	year = {2026},
	month = {Feb},
	publisher = {American Physical Society},
	doi = {10.1103/lkf9-jgv6},
	url = {https://link.aps.org/doi/10.1103/lkf9-jgv6}
}

\end{document}